\documentclass[a4paper,12pt]{article}

\pdfoutput=1
\usepackage{jheppub_X} 
\usepackage{hyperref}
\usepackage{lineno}
\usepackage{xcolor}
\usepackage{setspace}
\usepackage{subcaption}
\usepackage{float}
\usepackage{mathtools}
\usepackage{calc}
\usepackage{physics}
\usepackage{slashed}
\usepackage[normalem]{ulem}
\usepackage{soul}
\usepackage{bbold}

\usepackage{slashed}
\usepackage{array,booktabs}
\usepackage{multirow}
\renewcommand{\arraystretch}{1.2}
\usepackage{nicefrac}
\usepackage{dsfont}

\usepackage[compat=1.1.0]{tikz-feynman}

\usepackage{cleveref}
\crefname{table}{Table}{Tables}
\crefname{equation}{Eq.}{Eqs.}
\crefname{appendix}{App.}{Apps.}
\crefname{section}{Sec.}{Secs.}
\crefname{figure}{Fig.}{Figs.}

\DeclareUnicodeCharacter{2212}{\ensuremath{-}}
\DeclareUnicodeCharacter{2032}{\ensuremath{^{\prime}}}
\usepackage[utf8]{inputenc}
\usepackage{newunicodechar}
\makeatletter
\g@addto@macro\bfseries{\boldmath}
\makeatother

\definecolor{goodgreen}{rgb}{0,.6,0.4}

\usepackage{pgf}

\newcommand{\tp}{\mathsf{T}}

\newcommand{\rinv}{r_{\text{inv}}}

\newcommand{\s}{\hspace{0.8pt}}

\preprint{CALT-TH-2026-038}

\title{Theory Space of Semi-visible Jets}

\affiliation[a]{Walter Burke Institute for Theoretical Physics, California Institute of Technology, \\ Pasadena, CA 91125, USA}
\affiliation[b]{Institute for Fundamental Science, 
University of Oregon, Eugene, OR 97403, USA}
\affiliation[c]{Theoretical Physics Group, Lawrence Berkeley National Laboratory, Berkeley, CA 94720, USA}
\affiliation[d]{Leinweber Institute for Theoretical Physics, Department of Physics, University of California,
Berkeley, CA 94720, USA}

\author[a]{Austin~Batz,}
\author[b]{Timothy~Cohen,}
\author[c,d]{Giulio~Dainelli,}
\author[c,d]{Simon~Knapen\s}

\emailAdd{abatz@caltech.edu, tcohen@uoregon.edu, gadainelli@berkeley.edu, smknapen@lbl.gov}

\abstract{
We systematically survey the models that result in semi-visible jet signatures. Many semi-visible jet benchmarks assume light dark pions whose dominant Standard Model decay mode is to quarks and gluons, yielding signatures that are especially difficult to find at the LHC. 
We show that this ``worst case'' scenario requires non-trivial top-down model-building and derive the minimum dark pion mass that is necessary for prompt decays, given different portal interactions (typically $\sim 3$ to 10\,GeV). 
We also show how dark flavor symmetries restrict the attainable invisible fraction $r_\text{inv}$. 
We argue that the simplest model with light and prompt dark pions involves decays to dark photons through a chiral anomaly in the dark sector. This motivates prioritizing a search strategy that capitalizes on the resulting lepton-enriched signature by including muon multiplicity as an additional handle. 
}
\begin{document}

\graphicspath{{figs/}}

\maketitle
\flushbottom

\clearpage
\setcounter{page}{3}
\section{Introduction}
The 
expectation that there is
new physics beyond the Standard Model (SM) motivates the broad search program being pursued at
the Large Hadron Collider (LHC). 
Thus far, there has been remarkable consistency with the predictions of the SM. This in turn has inspired the community to search out self-consistent new physics scenarios that could evade detection in the absence of a dedicated search program. One such approach is the dark sector paradigm.
These are models that add a new dark sector of particles that are connected to the SM via a portal.

Dark sector theories provide a broad platform to develop concrete models that can yield hard-to-find signatures. In particular, our focus here will be on models with a confining force in a dark sector, see Ref.~\cite{Asadi:2026mip} for a recent review. In these scenarios,
a hidden non-Abelian gauge sector becomes strongly coupled in the infrared (IR), thereby causing the elementary dark quarks and dark gluons to bind into composite dark hadrons. 
This idea is the foundation of the original Hidden Valley proposal, where it was first argued that such sectors could be accessed at the LHC and produce a parton shower in the dark sector. Such ``dark showers'' can generate a rich range of signatures that could evade traditional searches~\cite{Strassler:2006im,Han:2007ae}. 

A broad class of dark shower signatures has been identified~\cite{Albouy:2022cin}, among which are emerging jets~\cite{Schwaller:2015gea}, soft unclustered energy patterns (SUEP)~\cite{Harnik:2008ax,Knapen:2016hky}, and (the focus of this paper) semi-visible jets~\cite{Cohen:2015toa,Cohen:2017pzm}.
Semi-visible jets are the signature that results when some dark hadrons are collider-stable (and may be dark matter candidates), while the rest
decay promptly within the detector. 
This is in contrast to the emerging jet scenario, where the dark hadron couplings to the decay portal are chosen so that the decays are displaced.\footnote{It is fully consistent to mix the two classes of signatures, see Refs.~\cite{Carrasco:2025bct, Forsyth:2026dmy}.}
In the case of semi-visible jets, the lack of displaced decays within the detector precludes using long-lived particle signatures as an experimental handle.

The original semi-visible jet proposal was that all dark hadron decays went to SM QCD final states. The resulting signature is a jet of QCD hadrons that are aligned with invisible particles. This leads to the intuition that the characteristic feature of these models is that missing transverse energy (MET) tends to be more closely aligned with a jet than in typical QCD events. If this is truly the strongest distinguishing feature against the QCD backgrounds that are dominated by jet energy mismeasurement, then such a signature would be extremely difficult to isolate. This is especially true if the production mode is nonresonant and the dark hadrons are light. 
This is a ``worst-case scenario'' for dark showers, as triggering on observables involving $p_T$ may be highly inefficient, backgrounds are extremely large in offline analysis, and the robustness of substructure predictions is difficult to determine when the dark hadron masses are near the QCD scale. From a bottom-up perspective, this scenario would seem generic, as the only requirements are light dark hadrons, a decay portal that is strong enough to facilitate prompt decays and prefers SM quarks and/or gluons rather than leptons, and a production mechanism.

Dedicated searches now cover resonant and nonresonant hadronic semi-visible jets~\cite{CMS:2021dzg,ATLAS:2023swa,ATLAS:2025kuz,CMS:2026jur}, as well as resonantly produced lepton- and tau-enriched semi-visible jets~\cite{CMS:2026ivr}. Emerging-jet searches have tested several production and dark-flavor benchmarks~\cite{CMS:2018bvr,CMS:2024gxp,ATLAS:2025bsz,ATLAS:2025lfx}. SUEP searches now probe hadronic and muon-rich signatures, using both associated-production channels and data-scouting techniques~\cite{CMS:2024nca,CMS:2026jia,CMS:2026vok,ATLAS:2026fso}. Complementary discrimination is available from jet substructure and dedicated dark-jet taggers~\cite{Park:2017rfb,Cohen:2020afv,Kar:2020bws,Bernreuther:2020vhm,Faucett:2022zie}, while observables based on the Lund jet plane can reduce sensitivity to uncertain dark hadronization~\cite{Cohen:2023mya}. Event-level variables can combine anomalous jet tags with missing-momentum information~\cite{Beauchesne:2021qrw}, and recent studies investigate the extent to which Lund-plane information can distinguish underlying dark gauge groups~\cite{Li:2026jop}. Signal-agnostic strategies have also been developed for semi-visible jets~\cite{Canelli:2021aps,Favaro:2023xdl}, including nonresonant searches using background extrapolation~\cite{Bai:2023yyy}.

\subsection{Executive Summary}
The main goal of this paper is to scrutinize the signature driven semi-visible jet narrative from a top-down perspective by surveying the simplest self-consistent ultraviolet (UV) completions that could yield prompt dark hadron decays. This provides one perspective on how to better prioritize benchmarks models for semi-visible jets. 
Much of the literature on semi-visible jets treats the light-QCD-only worst-case scenario as a canonical benchmark, as simple bottom-up phenomenological benchmarks are convenient from a signal-driven perspective. However, simple-looking IR models can sometimes require baroque model building in the UV. This is why a top-down perspective can provide additional guidance as to which benchmarks are truly simple, as well as point to complementary constraints and observables. 
For example, generic UV completions are often constrained by measurements of flavor-changing neutral currents (FCNCs), dijet/dilepton resonances, or electroweak precision tests (EWPTs). We discuss the complexity of models that evade these complementary constraints for parameter space that produces semi-visible jet signals.

We will articulate the tradeoffs between dark sector mass, dark pion promptness, and UV complexity, pointing out additional experimental handles that arise in various cases.
We focus on the case where decays of the dark vector mesons to other dark hadrons are kinematically open, and we find that UV theories with $\mathcal{O}(1)\,$GeV-scale dark pions and all SM-hadronic semi-visible jets tend to require several heavy mediators with non-generic coupling structures or fine tuning. By contrast, minimal theories tend to give rise to features that differ from the multi-jet processes in the SM, such as lepton enrichment, $B$- or $D$-hadron enrichment, displaced decays, or large numbers of invisible particles. We also apply general group-theoretic arguments for counting the number of stable dark pions, which influences the amount of MET predicted by a given model.

A key reason that these conclusions are robust is the steep dependence of the dark
pion decay rate on the dark sector mass scale. The effective couplings of the dark pions to
the SM arise from higher-dimensional operators suppressed by the scale of the heavy
mediators, explaining why it is generic that the partial width scales as a high power of the dark pion mass scale.
Even large changes in the couplings or mediator masses therefore shift the minimum
mass that is required for prompt decays by only an $\mathcal{O}(1)$ factor, so the lower bounds on
the dark pion mass $m_{\pi_D}$ that we derive are largely insensitive to the precise choice of benchmark
parameters.

To make the comparison between portals meaningful, we hold every UV completion to
the same set of rules: 
\begin{itemize}
  \item Only renormalizable operators appear in the UV Lagrangian.
  \item There are no unexplained flavor textures, so that flavor-changing neutral
    currents are suppressed due to (accidental) symmetries rather than by tuning parameters.
  \item All gauge anomalies cancel.
  \item No couplings develop Landau poles below $10$\,TeV. (In some cases, we require no Landau poles below the Planck scale.)
  \item All existing experimental bounds are satisfied. 
  \item No fine tuned parameters.
\end{itemize}
Within these rules, prompt decays of GeV-scale dark pions are achievable, but
the cost in model-building complexity grows as the dark pion mass decreases. 

\begin{figure}
    \centering
    \resizebox{\linewidth}{!}{\input{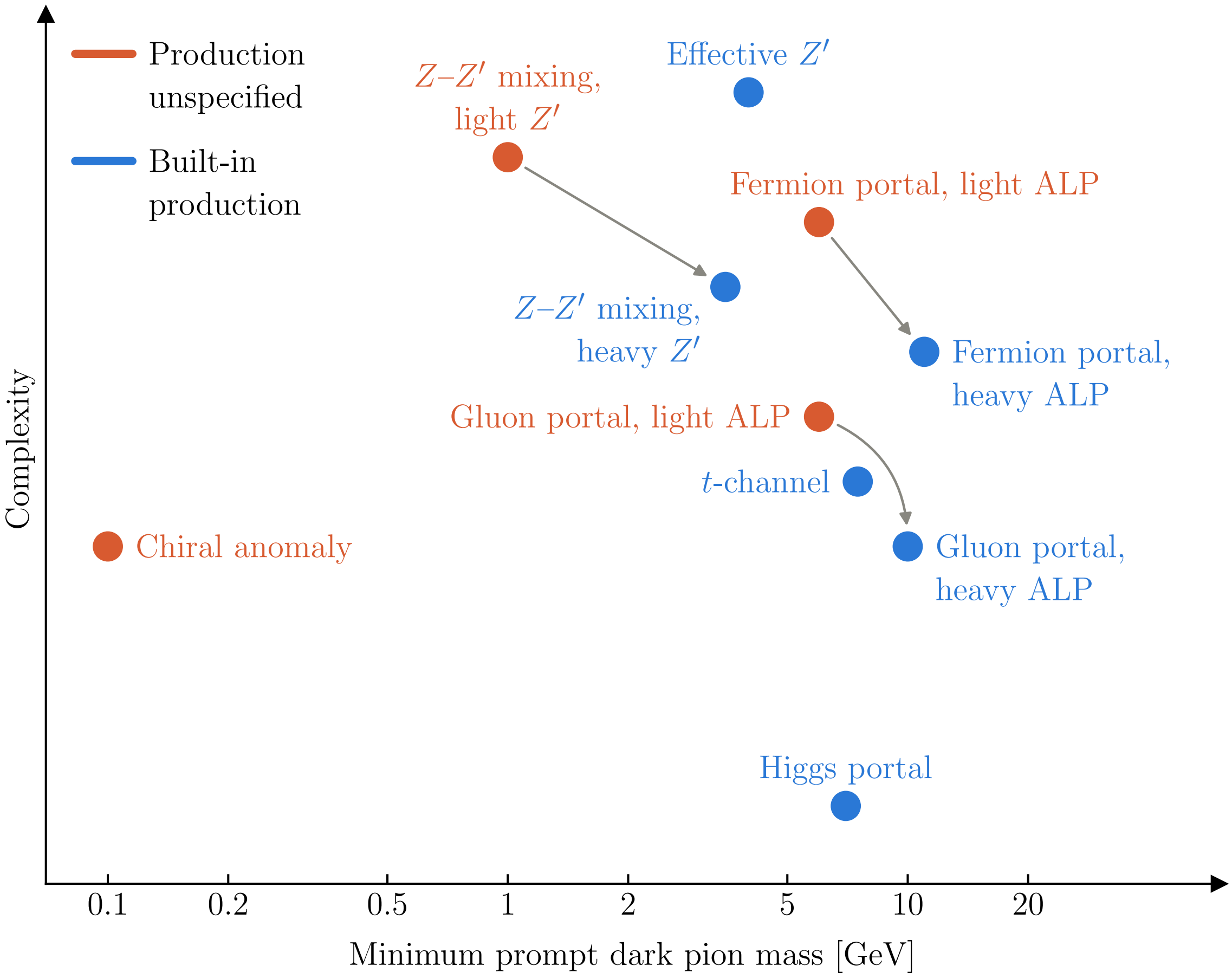}}
    \caption{Minimum prompt dark pion mass and our opinion of the relative complexity of the UV portal that facilitates the decay.
    Each point corresponds to a model considered in \cref{sec:scalarmediators} or \cref{sec:vectormediators}. Blue points have a built-in production mechanism, while for the orange points an additional mediator needs to be added for this purpose. The arrows indicate that two points are realized by the same model but with a different choice of the mediator mass.
    For example, for the $Z$--$Z'$ mass mixing and axion-like particle (ALP) portals, choosing a lighter mediator can lead to decay of a lighter dark pion, at the expense of needing an additional production portal. The chiral anomaly portal admits prompt dark pions far below the 1\,GeV mass range.}
    \label{fig:complexity}
\end{figure}

The models we consider and our judgment of their relative complexity required to achieve prompt dark pion decays based on the below analysis are shown in \cref{fig:complexity}. Several features informed our ranking:
\begin{itemize}
    \item The number of mediators or other ingredients, particularly if multiple degenerate copies of fields are required to satisfy the minimal flavor violation ansatz.
    \item Colored particles just outside the reach of current constraints.
    \item Large couplings with Landau poles just beyond LHC energy scales.
    \item Small parameter space to avoid electroweak precision constraints.
    
    \item A separate mechanism needed to produce the dark shower. 
    \item Special structure of dark sector parameters, such as preferential couplings of the mediator to the dark sector or chiral dark quarks.
\end{itemize}
A noteworthy case is where the dark pions decay via a chiral anomaly to light dark photons that kinetically mix with the SM photon. This model has only modest complexity and admits promptly decaying dark pions with sub-GeV masses. It also necessarily leads to lepton-rich final states that can be exploited in searches.

Throughout, we focus on the dark pions, as they tend to be the  lightest dark hadron species. We assume the dark vector meson mass satisfies $m_{\rho_D} > 2m_{\pi_D}$ so that they decay to pairs of dark pions and inherit their visibility. We also take the dark quark masses to be close enough to each other that cascade decays among the dark pion species are kinematically closed, so that each $\pi_D$ either decays directly to SM final states or is collider-stable. We also omit the case where the dominant decay mode of the dark pions is to photons, a case that has been studied separately~\cite{Cazzaniga:2024mmv}, as we are interested in final states that resemble QCD jets, up to enhanced lepton multiplicity.\footnote{
Related jet signatures can arise in dark sectors without light quarks, where the lightest dark hadrons are glueballs~\cite{Juknevich:2009ji,Juknevich:2009gg,Curtin:2022tou,Batz:2023zef}. Confining theories with electroweak-charged constituents also provide examples of stable composites and distinctive dark meson decays~\cite{Kilic:2009mi,Kribs:2018oad,Kribs:2018ilo,Antipin:2015xia,Asadi:2025vfr}. Their spectra and couplings differ from the models considered here. This broader model space is outside the scope of this paper.}

\section{Flavor Symmetries and Dark Pion Stability}
\label{sec:model}
In this section, we explore the interplay of dark quark sector flavor symmetries and the potential stability of the resulting dark pions. We will use the fact that flavor symmetries can imply a conserved quantum number that results in some number of stable particles. Modeling the dark pions using a Goldstone boson effective field theory (EFT) will allow us to make the connection between the UV flavor assumption and the dark sector phenomenology precise.

The coexistence of stable and unstable dark mesons, and its implications for cosmology and collider signatures, has been studied in explicit portal models and classifications of dark-pion multiplets~\cite{Beauchesne:2018myj,Beauchesne:2019ato,Cheng:2021kjg}. These studies provide context for the relation between flavor symmetry and the spectrum. Below, we give the counting argument explicitly for the symmetry and decay-portal assumptions used in this work.

\subsection{The Dark Sector}
\label{sec:setup}
We begin by defining the class of theories we will study in this paper. We consider a dark sector with $N_f$ flavors of dark quarks $q_D$ in the fundamental representation of a dark confining SU$(N_c)$ gauge theory. The dark sector Lagrangian is
\begin{equation}\label{eq:Lagdefinition}
    \mathcal{L}_{\rm dark} = -\frac{1}{4} G_D^{\mu\nu\,a} G_{D\,\mu\nu}^{a} + \theta_D \frac{\alpha_D}{8\pi} G_D^{\mu\nu\,a} \widetilde{G}_{D\,\mu\nu}^{a} + \bar{q}_D (i\slashed{D} -m_q)q_D\,,
\end{equation}
where $G_D^{\mu\nu\,a}$ is the dark gluon field strength tensor, $\theta_D$ is a $CP$-violating phase, $\alpha_D$ is the dark sector strong coupling, $m_q$ is the dark quark Dirac mass matrix, and we have suppressed the dark quark flavor indices for brevity. We will sometimes be interested in the scenario where some of the dark quarks are chiral, in which case the associated components of the $m_q$ matrix must vanish.  

The Lagrangian in \cref{eq:Lagdefinition} has an $\text{SU}(N_f)\times \text{SU}(N_f)$ flavor symmetry, which is explicitly broken by the $m_q$ mass matrix.
The SU$(N_c)$ interaction becomes non-perturbative at the dark sector confinement scale $\Lambda_D$. We assume this leads to a nonzero fermion bilinear condensate that breaks $\text{SU}(N_f)\times \text{SU}(N_f)$ to its diagonal SU$(N_f)$ subgroup.
In analogy with the SM, we assume the low-energy EFT contains dark hadrons, including pseudo-Goldstone boson dark pions $\pi_D$ and vector mesons $\rho_D$ in the adjoint representation of the unbroken SU$(N_f)$. It is convenient to express the dark pions using the non-linear representation
\begin{align}
\Sigma = \exp\left(\frac{2i}{f_{\pi_D}} \Pi\right)\qquad \text{with}\qquad \Pi\equiv\pi_D^a T^a, \qquad \Tr(T^a T^b)=\frac{1}{2}\delta^{ab}\,,
\end{align}
where $f_{\pi_D}$ is the dark pion decay constant, and $T^a\in \mathfrak{su}(N_f)$ are generators of the flavor symmetry algebra. Their dynamics are governed by the chiral Lagrangian with quark-mass spurions~\cite{Gasser:1983yg}
\begin{align}\label{eq:chirallag}
    \mathcal{L} &\supset \frac{f_{\pi_D}^2}{4}
    \,\text{Tr}|D_\mu \Sigma|^2 + \frac{f_{\pi_D}^2 B}{2} \mathrm{Tr}\big[m_q\s\Sigma^\dagger+\Sigma\s m_q^\dagger\big],
\end{align}
where $B\equiv -\langle \bar q_D q_D\rangle/f^2_{\pi_D}$ is an incalculable parameter of the order of the dark sector confinement scale.
Upon expanding $\Sigma$, the second term is responsible for the pion masses
\begin{equation}
   \mathcal{L} \supset -\mathrm{Tr}\big[M^2\s\Pi^2\big],
   \label{Leading order mass}
\end{equation}
where $M^2 = B (m_q+m_q^\dagger)$. Without loss of generality, we work in the basis where $M^2$ is a real diagonal matrix.

We are interested in breaking the flavor symmetry such that any number of dark pions may decay. In particular, all eigenvalues of the $m_q$ matrix are allowed to be distinct unless stated otherwise.
In other words, the $m_q$ matrix may maximally break $\text{SU}(N_f)$ to $\text{U}(1)^{N_f-1}$.
Even in this case, under \cref{Leading order mass}, all $\pi_D$ with off-diagonal generators can be grouped in pairs that are mass degenerate. (The analogue in the SM would be the $\pi^+\pi^-$, $K^+K^-$, and $K^0\bar K^0$ pairings.) 
In general, these mass degeneracies can, however, be lifted radiatively by the interactions that connect the dark sector with the SM, as we will see in \cref{sec:accidentalsyms}.
This means that all $\pi_D$ can have distinct masses, and cascade decays among the $\pi_D$ are possible.
This, however, somewhat unnecessarily complicates the dynamics in the dark sector for a qualitatively similar phenomenology.
We will therefore make the simplifying assumption that the difference between the eigenvalues of $m_q$ is always sufficiently small for us to treat all $\pi_D$ as approximately degenerate: we will refer to this common scale as $m_{\pi_D}$. We similarly will use  $m_{\rho_D}$ to denote the common mass scale for the vector mesons.

Furthermore, we will assume that $m_{\rho_D} > 2\s m_{\pi_D}$ such that the $\rho_D \to \pi_D \pi_D$ decays are open and prompt. 
The alternative scenario, covered in part in Ref.~\cite{Knapen:2021eip}, is of interest as well: 
it is generally more straightforward to promptly decay the $\rho_D$ to the SM, e.g.~by mixing it with the SM photon.  
For that particular decay portal, the $\pi_D$ would all be stable, leading to semi-visible jets with large amounts of missing energy.
For a broader survey of possible dark-pion, vector, and scalar mass hierarchies, see Ref.~\cite{Alfano:2025non}.
We will leave this generalization for future studies. 

\subsection{Flavor Symmetries and \texorpdfstring{$\rinv$}{r-invisible}\label{sec:flavorargument}}

We seek to understand in full generality under what conditions a dark pion can be protected by an unbroken symmetry and therefore be absolutely stable, without the need to invoke accidentally small or vanishing couplings. 
The candidate symmetries are unbroken subsets of the SU$(N_f)$ flavor symmetries, as well as  the discrete symmetries of spacetime parity $P$, charge conjugation $C$ (or a restricted notion of $C$ that acts only on the dark sector), and their combined action ($CP$). 
The consequence for phenomenology is that this changes the invisible fraction of dark hadrons produced within a semi-visible jet, which is often quantified using ``$r$-invisible''~\cite{Cohen:2015toa}
\begin{equation}
    \rinv \equiv \left\langle\frac{\text{stable multiplicity}}{\text{total multiplicity}} \right\rangle.
\end{equation}
This quantity serves as part of a ``simplified parametrization'' 
that roughly corresponds (in the theory idealization) to the fraction of collider-stable light dark hadrons and (in experimental reality) to effects on distributions of variables related to missing energy.\footnote{In principle, different models can have non-trivial correlations among the properties of the particles produced by the dark parton shower. Relating these correlations to the multiplicity-based $\rinv$ requires implementing the model in a simulation that includes parton showering and fragmentation, for example \textsc{Pythia}~\cite{Carloni:2010tw, Carloni:2011kk, Bierlich:2022pfr} or \textsf{Herwig}~\cite{Bahr:2008pv, Kulkarni:2024okx}.  
The relation between dark-pion spectra and invisible fractions has been explored phenomenologically~\cite{Beauchesne:2019ato}. Event-level inference of $\rinv$ in a specified production and shower model is studied in Ref.~\cite{Li:2026rfq}, which does not establish equality between energy-weighted and multiplicity-based fractions.}
In this section, we determine the allowed numbers of stable pion species for a given $N_f$. Our reasoning in this section applies to $\pi_D$ that are \emph{exactly} stable, while we extend the argument in \cref{sec:accidentalsyms} to cases where some of the $\pi_D$ are accidentally long-lived and thus \emph{effectively} stable on the scale of the detectors.\footnote{Under the assumption that gravity breaks all global symmetries, this ``exact'' stability is generically threatened by Planck-suppressed operators, which may be relevant in a cosmological context. However, there may be an underlying UV origin for a symmetry that forbids such operators.}

For the $\pi_D$ to decay to the SM, there must be a portal that connects both sectors. We assume for simplicity that there is only one such operator
\begin{equation}\label{eq:decay_portal}
    \mathcal{L}\supset i\,\mathrm{Tr}[\lambda\,\Pi] \mathcal{O}_{\text{decay}} +\text{h.c.}\,,
\end{equation}
where $\mathcal{O}_{\text{decay}}$ is a to-be-specified SU$(N_f)$-singlet Hermitian operator that facilitates dark pion decay. Once the Hermitian conjugate is included, the flavor-breaking spurion $\lambda$ is anti-Hermitian and can therefore be decomposed as $\lambda\equiv i \lambda^a T^a$.
In the basis where $M^2$ is diagonal, each $T^a$ generator in this decomposition corresponds to a $\pi_D^a$ mass eigenstate.

We can count the number of unstable $\pi^a_D$ as follows. The residual, unbroken flavor symmetry consists of the subset of SU$(N_f)$ generators that commute with $M^2$ and $\lambda$ 
\begin{equation}
    S =\{T^a : \big[T^a,M^2\big]=\big[T^a,\lambda\big]=0 \}.
\end{equation}
The unstable pions are singlets under the unbroken flavor symmetry and correspond to the generators that commute with all elements of $S$:
\begin{equation}
    S' =\{T^a : \big[T^a,X\big]=0 \quad\forall\, X \in S \}.
\end{equation}
The double commutant theorem  states that this set corresponds to the algebra generated by $M^2$ and  $i\lambda$, which we denote by $S'=\langle M^2,i\lambda\rangle_\text{alg}$.  
Both $M^2$ and $i\lambda$ are Hermitian matrices, but are not traceless. Therefore, $\langle M^2,i\lambda\rangle_\text{alg}$ has to be a subalgebra of $\mathfrak{u}(N_f)$, and the number of unstable pions is the dimension of this algebra minus 1, to accommodate the flavor-singlet $\eta_D'$: 
\begin{equation}\label{eq:fancytheorem}
    N_{\text{decay}} = \text{dim}\langle M^2,i\lambda\rangle_\text{alg} -1.
\end{equation}
For example, if $M^2$ and $\lambda$ can be diagonalized simultaneously, $\langle M^2,i\lambda\rangle_\text{alg}$ is then just the set of diagonal generators of the flavor group, and the number of unstable pions is $N_f-1$. This case corresponds to a common benchmark where flavor-diagonal species are unstable while flavor off-diagonal species are stable.

More generally, the relation in \cref{eq:fancytheorem} implies that the problem of determining the number of potentially unstable dark pions has been reduced to finding all subalgebras of $\mathfrak{u}(N_f)$ and counting their dimensions. For each such case, there then exists a choice of $M^2$ and $\lambda$ that realizes it. 
For $\mathfrak{u}(N_f)$, the subalgebras are the sets of all Hermitian block-diagonal matrices. The dimension of such a subalgebra is $\sum_k d_k^2$, where $d_k$ is the dimension of the block labeled with $k$. 

 For example, we can analyze the case of an SU(5) flavor symmetry. 
An example subalgebra of $\mathfrak{u}(5)$ is spanned by the matrices of the form 
\begin{equation}\label{eq:matrixexample1}
    \begin{pmatrix}
    A_{2\times 2} & &\\
    &B_{2\times2}&\\
    &&c\\
    \end{pmatrix},
\end{equation}
where $A$ and $B$ are $2\times 2$ Hermitian matrices, and $c$ is a real number. These matrices form a subalgebra of dimension $2^2+2^2+1=9$, for a total of $8$ unstable pions.
If two or more blocks have the same dimension, the algebra can be further restricted by imposing a discrete symmetry between these blocks. In the example above, this would imply (assuming a discrete symmetry fixes $A=B$)
\begin{equation}\label{eq:example2}
    \begin{pmatrix}
    A_{2\times 2} & &\\
    &A_{2\times2}&\\
    &&c\\
    \end{pmatrix},
\end{equation}
which has dimension $2^2+1=5$, for $4$ unstable pions. 

\begin{figure}[t]
    \centering

    \begin{minipage}[t]{0.38\linewidth}
        \centering
        \vspace{1.5em}
        \renewcommand{\arraystretch}{1.15}
        \begin{tabular}{c|p{0.67\linewidth}}
            $N_f$ &
            \centering $N_{\text{decay}}$\arraybackslash \\\hline
            2 & 0, 1, \textbf{2}, 3 \\
            3 & 0, 1, 2, \textbf{3}, 4, \textbf{5}, 8 \\
            4 & 0, 1, 2, 3, 4, 5, \textbf{6}, 7, 9, 15 \\
            5 & 0, 1, 2, 3, 4, 5, 6, \textbf{7}, 8, 9,
                10, 12, \textbf{14}, 16, 24
        \end{tabular}
    \end{minipage}\hfill
    \begin{minipage}[t]{0.58\linewidth}
        \centering
        \vspace{0pt}
        \includegraphics[width=\linewidth]{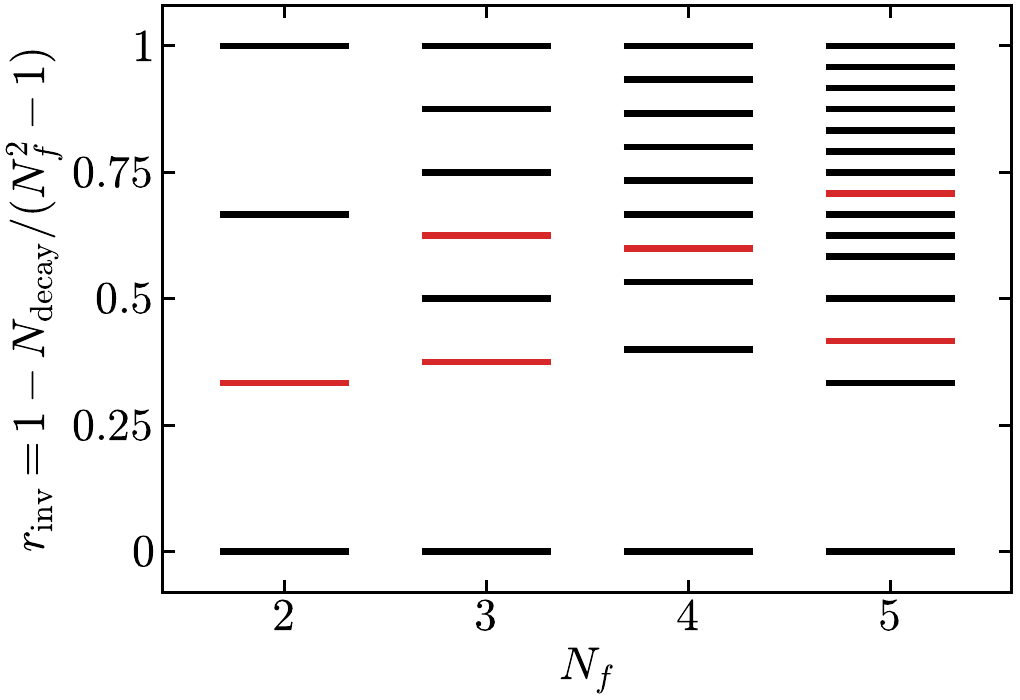}
    \end{minipage}

    \caption{
    \textbf{Left:} Possible numbers of unstable pions as a function of $N_f$.
    \textbf{Right:} Possible values of $\rinv$ approximated as the fraction of stable dark-pion species corresponding to the table entries. Boldface
    table entries and red lines require an additional unbroken charge
    conjugation symmetry, as explained in \cref{sec:discretesym}.}
    \label{fig:ndecay-rinv}
\end{figure}

In general, the number of unstable pions is therefore given by the set
\begin{equation}\label{eq:flavorcounting}
N_{\text{decay}}\in\Big\{-1+\sum_k d_k^2: \forall d_k,m_k\in\mathbb{N} \text{ that satisfy } \sum_k d_km_k=N_f\Big\},
\end{equation}
where $m_k$ is the multiplicity of a particular block. The example in \cref{eq:example2} has $m_1=2$. 
As another example, we apply \cref{eq:flavorcounting} to $N_f=3$. We first need to find all possible integer partitions of $3$, 
\begin{equation}
\{3\},\, \{2,1\},\, \{1,1,1\},\,%
\end{equation}
corresponding to the possible sizes of different blocks. The $\{1,1,1\}$ case corresponds to a diagonal matrix, which can have all distinct entries, two degenerate, or all degenerate.
Applying \cref{eq:flavorcounting} to this set gives
\begin{equation}
N_{\text{decay}}\in\{8,4,2,1,0\}\,.    
\end{equation}
The cases $N_{\text{decay}}=8$ and $N_{\text{decay}}=0$ arise if all or none of the flavor symmetries are broken, respectively. $N_{\text{decay}}=4$ occurs if there is one unbroken U$(1)$ flavor symmetry (e.g.~if strangeness were unbroken in the SM, the four kaons would be stable, with the remaining four mesons unstable).
For $N_{\text{decay}}=2$, the U$(1)^3$ residual flavor symmetry is unbroken and only mesons with diagonal generators can decay.
Finally, $N_{\text{decay}}=1$ is realized if, in addition to the U$(1)^3$ symmetry, there is also a $\mathbb{Z}_2: q_1\leftrightarrow q_2$ symmetry, which stabilizes one of the diagonal mesons.  
If we apply \cref{eq:flavorcounting} to the five lowest values of $N_f$, we arrive at the allowed $N_{\text{decay}}$ shown in the table in \cref{fig:ndecay-rinv}. 
Additional values of $N_{\text{decay}}$ can be unlocked by using discrete symmetries (boldfaced values in \cref{fig:ndecay-rinv}), which we cover in the next section. Approximating $\rinv$ by the fraction of stable dark-pion species gives the values shown in \cref{fig:ndecay-rinv}.

One may wonder why all this machinery is needed in the first place. In particular, one may be tempted to simply go to the mass basis and decompose $\lambda=\lambda^aT^a$, where $T^a$ are the generators associated with the physical $\pi_D^a$. In this basis, it now seems sufficient to just set some of the $\lambda^a$ to zero, and that choice would correspond to the number of stable pions, thereby allowing for an arbitrary number of unstable pions. 
The issue with this approach is that it is basis-dependent, and therefore not protected by a symmetry. In other words, the smallness of the $\lambda^a$ would be ``accidental,'' effectively amounting to fine tuning the parameters in the UV theory. 
Moreover, since there may not be a symmetry protecting the $\pi^a_D$ in this case, one expects the decay may still occur at higher orders in chiral perturbation theory. 
For example, with $N_f=3$, the $\pi_D^8(\pi_D^3)^3$ interaction appears in the chiral Lagrangian from expanding \cref{eq:chirallag}, with $\pi_D^3$ and $\pi_D^8$ the two pions with diagonal generators.  Therefore, if we were to set the couplings to be $\lambda^8=0$ and $\lambda^3\neq 0$, the $\pi_D^8$ could still decay through three off-shell $\pi_D^3$ due to the aforementioned higher-dimensional operator.

\subsection{Discrete Symmetries\label{sec:discretesym}}

Next, we consider the discrete symmetries of charge conjugation ($C$), parity ($P$), and their combination ($CP$). When applied to the dark sector, they may supply further selection rules on the $\pi_D$ decays, in addition to the  possible unbroken flavor symmetries discussed in the previous section. All $\pi_D$ are odd under parity, so that requiring that $P$ be conserved therefore only implies that $\mathcal{O}_{\text{decay}}$ must be odd under $P$. It does not distinguish the $\pi_D$ from one another and therefore does not modify $\rinv$.

Since we are interested in prompt decays of dark pions for relatively low $m_{\pi_D}$, we will restrict our choice of $\mathcal{O}_{\text{decay}}$ to a set of relevant or marginal bilinear operators in the effective theory below the weak scale, as summarized in \cref{tab:discretesym}. 
We consider operators that facilitate direct decays to pairs of SM quarks, gluons, or photons. For low $m_{\pi_D}$, the former two map onto a range of final states containing SM hadrons. The corresponding branching ratios and lifetimes will be considered in \cref{sec:EFT}. As explained in the introduction, we also include the operators that facilitate decays to a light dark photon mediator ($A'$). This allows for much faster $\pi_D$ decays, which means that models with lower $m_{\pi_D}$ can have promptly decaying dark pions. The decay modes and lifetimes associated with this scenario are discussed in \cref{sec:anomaly}.

First, we consider a restricted notion of charge conjugation $C$ that acts only on the dark sector. The $\Pi$ transforms as 
\begin{equation}\label{eq:defineC}
    C : \Pi \to \Pi^\tp
\end{equation}
in the $\pi^a_D$ mass basis.
All $\frac{1}{2}(N_f^2+N_f-2)$ real $T^a$ generators are therefore $C$-even, while the $\frac{1}{2}N_f(N_f-1)$ imaginary $T^a$ are $C$-odd.
We can either demand that this discrete symmetry act trivially on the SM sector, or identify it with our regular notion of charge conjugation, under which all operators in \cref{tab:discretesym} are even. 
Either way, the coupling $\lambda$ can be thought of as a spurion that may or may not break $C$ as defined in \cref{eq:defineC}. Concretely, $C$ is preserved if $\lambda^\tp=\lambda$ in the mass basis for the $\pi_D$. 
This means that all $C$-odd $\pi_D$, with imaginary generators, are stable.
In other words, preserving $C$ in the dark sector supplies an additional selection rule, on top of those provided by the unbroken flavor symmetries. For example, we can consider $N_f=2$ with the decay portal
\begin{equation}\label{eq:Coddexample}
\mathcal{L}\supset  iy^{ij} \bar q_{D}^i \gamma_5 q_{D}^j \mathcal{O}_{\text{decay}}\,,
\end{equation}
with $y^{ij}$ real and symmetric in the basis where the quark masses are taken diagonal and real, and $\mathcal{O}_{\text{decay}}$ a $C$-even operator. 
This portal breaks $P$ but preserves $C$, and therefore allows the real $\pi_D^{1,3}$ to decay while protecting the imaginary $\pi_D^2$. 

The action of $CP$, on the other hand, is 
\begin{equation}
    CP : \Pi \to -\Pi^\tp,
\end{equation}
implying that the real generators are odd and the imaginary generators are even.
If $CP$ is preserved by the dark sector quark mass matrix and the decay portal, this will imply yet another selection rule. If $\mathcal{O}_{\text{decay}}$ is odd under $CP$, it is equivalent to the selection rule we already found for $C$.
However, if $\mathcal{O}_{\text{decay}}$ is even under $CP$, the $\pi_D^a$ with real generators are protected and those with imaginary generators are allowed to decay. 
In such a scenario, both $C$ and $P$ must be broken, but in such a manner that $CP$ is not.
Sticking with our earlier $N_f=2$ example, we can instead use the decay portal
\begin{equation}\label{eq:CPoddexample}
\mathcal{L}\supset \bar q_{D}^1 P_L q_{D}^2 \mathcal{O}_{\text{decay}}+\text{h.c.}\,,
\end{equation}
again in the basis where the quark masses are taken real, with $\mathcal{O}_{\text{decay}}$ a $C$-even and $P$-even operator (e.g.~$H^\dagger H$ or $GG$). This portal now breaks both $C$ and $P$, but preserves $CP$. The $\pi_D^2$ with the imaginary generator can decay while the $\pi_D^{1,3}$ are stable. 

This means that we must generalize \cref{eq:flavorcounting} by separately counting the real and imaginary generators of each subalgebra of the unbroken flavor group 
\begin{subequations}
\begin{align}
N_{\text{decay}}^{\text{fl}}&\in\Big\{-1+\sum_k d_k^2: \forall d_k,m_k\in\mathbb{N} \text{ that satisfy } \sum_k d_km_k=N_f\Big\}\\
N_{\text{decay}}^{\text{fl}+C}&\in\Big\{-1+\sum_k \frac{d_k^2+d_k}{2}: \forall d_k,m_k\in\mathbb{N} \text{ that satisfy } \sum_k d_km_k=N_f\Big\}\label{eq:selectC}\\
N_{\text{decay}}^{\text{fl}+CP}&\in\Big\{\sum_k \frac{d_k^2-d_k}{2}: \forall d_k,m_k\in\mathbb{N} \text{ that satisfy } \sum_k d_km_k=N_f\Big\}\label{eq:selectCP}\\
N_{\text{decay}}&\in N_{\text{decay}}^{\text{fl}}\cup N_{\text{decay}}^{\text{fl}+C}\cup N_{\text{decay}}^{\text{fl}+CP}\,,
\end{align}
\end{subequations}
where $N_{\text{decay}}^{\text{fl}}$ enumerates the possibilities if only flavor symmetries are imposed, while $N_{\text{decay}}^{\text{fl}+C}$ ($N_{\text{decay}}^{\text{fl}+CP}$) covers the cases in which a flavor symmetry and the unbroken $C$ ($CP$) parity are present.
\cref{eq:selectCP} assumes $\mathcal{O}_{\text{decay}}$ is even under $CP$. If $\mathcal{O}_{\text{decay}}$ is odd under $CP$, one finds $N_{\text{decay}}^{\text{fl}+CP}=N_{\text{decay}}^{\text{fl}+C}$, as discussed above. However, one can show that even in the former case $N_{\text{decay}}^{\text{fl}+CP}\subset N_{\text{decay}}^{\text{fl}+C}$, and, as such, the $CP$ selection rule does not change the implications for $\rinv$, regardless of whether $\mathcal{O}_{\text{decay}}$ is odd or even under $CP$. 
We therefore do not consider this case any further.

The elements that are in $N_{\text{decay}}^{\text{fl}+C}$ but not in $N_{\text{decay}}^{\text{fl}}$ are labeled in boldface in \cref{fig:ndecay-rinv}.
The space of possibilities is essentially dense if fewer than half of the $\pi_D$ are required to decay. If more than half of the $\pi_D$ are unstable, however, we observe gaps that can only be filled by taking large $N_f$. For example, $\rinv=0.1$ would require $N_f\geq 19$.
The $C$-selection rule adds a few model points that would not be available with only flavor symmetries.

\begin{table}
\centering
\renewcommand{\arraystretch}{1.25}
\begin{tabular}{llcc}
\hline
Final state & $\mathcal{O}_{\text{decay}}$ & $P$ & $C$  \\
\hline
$gg,\ \gamma\gamma$ & $G\tilde G,\,F\tilde F$\ \ & $-$   & $+$\\
                    & $GG,\,FF$\ \                & $+$ & $+$ \\
$f\bar f$           & $\bar f i\gamma_5 f$\ \      & $-$ & $+$ \\
                    & $\bar f f$\ \                & $+$ & $+$ \\
$A'A'$              & $F'\tilde F'$\ \ & $-$ & $+$ \\
                    & $A'_\mu A'^\mu$\ \          & $+$ & $+$ \\
\hline
\end{tabular}
\caption{Decay operators considered here. The second column contains the operators that will project onto the state with the $P$ and $C$ quantum numbers listed in the third and fourth columns. In \cref{sec:higgsportal}, we also consider a decay portal through $H^\dagger H$. After electroweak symmetry breaking and integrating out the Higgs radial mode, this maps onto the  $gg$, $\gamma\gamma$, and $f\bar{f}$ final states in the table above. \label{tab:discretesym} }
\end{table}

If $CP$ is violated in the dark sector, the decay portal may communicate it at tree level to the SM sector.
In such models, one has to ensure that stringent bounds on e.g.~the neutron electric dipole moment are not violated. In other words, some values in \cref{fig:ndecay-rinv} may not be phenomenologically viable in all models.
General statements about this are not possible without specifying the full UV theory, and we therefore will comment on this subtlety case by case. 

\subsection{Accidentally Long-Lived Pions\label{sec:accidentalsyms}}

Before we advance to specific models, we briefly investigate the possibility that some $\pi_D^a$ are \emph{effectively} stable, in the sense that the leading contribution to their decay width vanishes, even though there is no exact symmetry preventing the decay.
It is always possible for this to occur for particular parameter choices in specific models, and it does not seem viable or useful to attempt to classify all possibilities.
However, we can and should study if and when this behavior is \emph{generic} to a particular setup.
The reason one may expect this is that the low-energy pion effective theory has some accidental symmetries that appear to forbid certain $\pi_D^a$ decays at leading order, even though their decay is otherwise allowed by the unbroken flavor symmetry.

In the generalized Gell-Mann basis, the $T^a$ with off-diagonal entries come in pairs, with one real and the other imaginary. 
If the matrix $M^2$ as defined in \cref{Leading order mass} is the only source of dark pion masses, then these pairs are exactly degenerate mass eigenstates. 
If there are no other quantum numbers distinguishing them, then there is always one linear combination of those generators parallel to $\lambda$ that decays and another orthogonal to $\lambda$ that appears stable.
This feature corresponds to a set of accidental $\mathbb{Z}_2$ symmetries in the theory of free pions plus the leading-order interaction portal. 
These $\mathbb{Z}_2$ symmetries are, however, not respected by the interaction terms in the chiral Lagrangian.

For example, if we restore the $\Sigma$ field in the \cref{eq:decay_portal} portal operator, one can check that these decays can still occur through three off-shell $\pi_D^a$ and multiple insertions of the \cref{eq:decay_portal} operator.
Such a decay would be extremely slow.
However, the UV completion will generically also induce other operators that contribute to the dark pion mass matrix, such as
\begin{equation} \label{eq:higherOrderMass}
    \mathcal{L}_{\rm mass} \supset - \mathrm{Tr} 
    \left[ 
    \Sigma \,\lambda' \,\Sigma\, \lambda'
    \right] + \text{h.c.}\,.
\end{equation}
Here, $\lambda'$ is a flavor spurion induced by the UV dynamics that may or may not be linearly independent of $\lambda$, depending on the details of the model.\footnote{Other possible operators are e.g.~$ (\mathrm{Tr}\big[\lambda' \Sigma\big])^2$ or $\mathrm{Tr}\big[\lambda' \Sigma\big]\mathrm{Tr}\big[\lambda'^\dagger \Sigma^\dagger\big]$, which could each have their own flavor-breaking spurion.
}
This class of operators could, for example, descend from four-fermion operators of the form $\bar q_{D}^iq_{D}^j\bar q_{D}^kq_{D}^\ell$ etc., that are generically present after integrating out a heavy mediator particle.

Contributions from operators such as \cref{eq:higherOrderMass} will 
fully lift the accidental mass degeneracies that were inherent to \cref{Leading order mass} alone. 
They will also induce mixing terms between the linear combinations that were parallel with and orthogonal to $\lambda$. Since both these mass splittings and mass-mixing terms are expected to be $\mathcal{O}(\lambda'^2)$, the mixing angles between both linear combinations should generically be $\mathcal{O}(1)$.
This means that the decay of the na\"ively orthogonal linear combination is expected to be unsuppressed.

Cosmological requirements can impose additional upper bounds on dark-hadron lifetimes for specified spectra and thermal histories~\cite{Li:2019ulz}. These conditional bounds are distinct from the collider-stability classification here and do not impose a universal prompt-decay requirement on our approximately degenerate pion spectrum.

\subsection{Effective Operators for Dark Pion Decay }
\label{sec:EFT}

Before moving on to concrete models, we discuss how the operators in \cref{tab:discretesym} map onto concrete particle final states. This is very well known already, and this short section merely serves to define our conventions, collect relevant references, and reproduce some results from the literature we will need in \cref{sec:scalarmediators,sec:vectormediators}.

As explained above, the $\pi_D$ is a Goldstone boson of the broken chiral symmetry in the dark sector. It is therefore well motivated for its interactions to be invariant under a shift symmetry as well.
The lowest-dimension, shift-symmetric portals to the SM are
\begin{equation}\label{eq:effoperators}
    \mathcal{L}_{\rm EFT} \supset \frac{1}{2}\frac{C_{\pi ff}}{f_{\pi_D}}\partial^\mu\pi_D\sum_{f}\bar f \gamma_\mu\gamma_5 f + \frac{\alpha_s}{8\pi}\frac{C_{\pi GG}}{f_{\pi_D}}\pi_D  G^{a\mu\nu}\widetilde{G}^a_{\mu\nu}\,,
\end{equation}
where $f$ are the SM quarks and $G$ is the gluon field strength. We evaluate the SM strong coupling $\alpha_s$ at the scale $m_{\pi_D}$. To avoid flavor-changing neutral currents from the UV completion that yields \cref{eq:effoperators}, we have assumed that all SM quarks couple with the same $C_{\pi ff}$ (more on this in \cref{sec:effectiveZp}).
The $C_{\pi ff}$ and $C_{\pi GG}$ are dimensionless Wilson coefficients that specify the strength of the interaction.  Their magnitudes are \textit{not} fully arbitrary. Rather, in concrete models, they are predicted in terms of ultraviolet parameters, which in turn are bounded by experimental and theoretical constraints. In practice, this will mean $C_{\pi ff}, C_{\pi 
GG}\ll1$, as they are suppressed by some power of the ratio of $f_{\pi_D}$ to the UV scale, as well as by couplings and potentially by loop factors.

\begin{figure}
    \centering
    \includegraphics[width=0.95\linewidth]{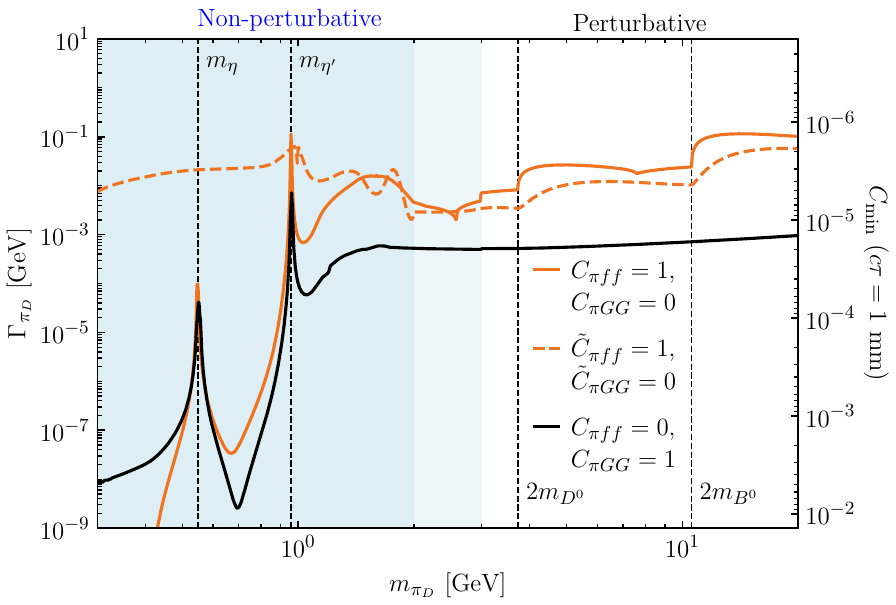}
    \caption{
    Decay rates of dark pions with different decay portal operators, defined in \cref{eq:effoperators,eq:EFT CP even operators} assuming $f_\pi=m_\pi$. Rates for $CP$-odd operators with $m_{\pi_D}\leq3\,$GeV are taken from Ref.~\cite{DallaValleGarcia:2023xhh} (flavor-singlet coupling to fermions) and Ref.~\cite{Balkin:2025enj} (coupling to gluons) and extended with the perturbative decay rate for  $m_{\pi_D}>3\,$GeV. The $CP$-even $\tilde{C}_{\pi ff}=1$ values are taken from Ref.~\cite{Gieseke:2025gfq} (see also Ref.~\cite{Winkler:2018qyg}) for $m_{\pi_D}\leq2\,$GeV, and the perturbative NLO calculation is used for  $m_{\pi_D}>2\,$GeV. The right-hand axis shows the required value of the nonzero Wilson coefficient to achieve $c\tau=1\,$mm.
    }
    \label{fig: dark pion decay rate Wilson coeff fixed}
\end{figure}

We now list the branching ratios and lifetimes of $\pi_D$ as a function of the $C_{\pi ff}$ and $C_{\pi GG}$. In the next sections, we will then calculate the predicted values for these coefficients in concrete models.
In the first term of \cref{eq:effoperators}, we can use integration by parts and 
\begin{align}
\frac{1}{2}\partial_\mu
    \left(
        \bar{f} \gamma^\mu \gamma_5 \, f
    \right)
=   i \, m_f \bar{f} \gamma_5 \, f - \frac{\alpha N_{\rm QCD}}{4\pi} \, Q_f^2 \, F_{\mu\nu} \widetilde{F}^{\mu\nu} - \frac{\alpha_s}{8\pi} G^a_{\mu\nu} \widetilde{G}^{a\mu\nu}
    , \label{eq:fermionDivergence}
\end{align}
where  $Q_f$ is the electric charge of fermion $f$, $N_{\rm QCD}=3$ is the number of QCD colors, $\alpha$ is the electromagnetic coupling, $\alpha_s$ is the QCD coupling, $F^{\mu\nu}$ ($\widetilde{F}^{\mu\nu}$) is the electromagnetic (dual) field strength tensor, and $G^{\mu\nu}$ ($\widetilde{G}^{\mu\nu}$) is the (dual) field strength tensor for QCD. 

The $C_{\pi GG}$ term in \cref{eq:effoperators} comes from effective couplings of some mediator to SM gluons, while the couplings to gluons and photons in \cref{eq:fermionDivergence} arise from the axial anomaly~\cite{Adler:1969gk,Bell:1969ts}. In particular, couplings of $\pi_D$ to axial fermion currents imply underlying couplings to gauge bosons. For $m_{\pi_D}\gtrsim 3$ GeV, the partial width to light hadrons due to the effective gluon couplings is 
\begin{align}
\Gamma(\pi_{D}\to \text{hadrons}) =&
  \frac{\alpha_s(m_{\pi_D})^2}{32\pi^3}\frac{m_{\pi_D}^3}{f_{\pi_D}^2}
  \left[1+\frac{83}{4}\frac{\alpha_s(m_{\pi_D})}{\pi}\right] \notag \\
  &\times\left|C_{\pi GG}+C_{\pi ff}\sum_q
  \left[1-\frac12A^A_{1/2}(\tau_q)\right]\right|^2 ,
\label{eq:widthGG}
\end{align}
with
\begin{subequations}
\begin{align}
\tau_q &\equiv \frac{m_{\pi_D}^2}{4m_q^2}\,,\\[3pt] 
A^A_{1/2}(\tau)&=2\,\tau^{-1}f(\tau)\,, \\[4pt]
f(\tau) &=
\begin{cases}
\arcsin^2\!\sqrt{\tau}\,, & \tau\le 1,\\[6pt]
-\dfrac14\left[\ln\dfrac{1+\sqrt{1-\tau^{-1}}}{1-\sqrt{1-\tau^{-1}}}-i\pi\right]^2, & \tau>1,
\end{cases}
\end{align}
\end{subequations}
at next-to-leading order in $\alpha_s$~\cite{Spira:1995rr}, where the loop factor comes from the first term in \cref{eq:fermionDivergence} and the loop contribution decouples for heavy quarks, as expected.    
The partial width to heavy flavors is 
\begin{equation}
    \Gamma(\pi_{D}\to f \bar{f}) = 
        \frac{3}{8\pi} 
        \frac{|C_{\pi ff}|^2}{f_{\pi_D}^2}\overline m_f(m_{\pi_D})^2 \, m_{\pi_D}\, \sqrt{1-\frac{4m_f^2}{m_{\pi_D}^2}}\,, \label{eq:widthff} 
\end{equation}
where $\overline{m}_f$ is the running $\overline{\rm{MS}}$ quark mass.
For  $m_{\pi_D}\lesssim 3\,\text{GeV}$, one needs to match onto the SM chiral perturbation theory and/or attempt to extract estimates of the exclusive branching ratios from measurements~\cite{DallaValleGarcia:2023xhh,Balkin:2025enj}. The result of this procedure is plotted in \cref{fig: dark pion decay rate Wilson coeff fixed}.
In the above formulas, we have neglected the contributions of the form \cref{eq:widthff} for light quarks, but we emphasize that these are included in the numerical evaluation that gives \cref{fig: dark pion decay rate Wilson coeff fixed}. Such light-quark contributions are negligible with respect to the decay rate to gluons.
The width for $\pi_D\to\gamma\gamma$ due to the anomalous coupling in \cref{eq:fermionDivergence} is always negligible. 
The decay rates to light hadrons and to $c\bar{c}$ are roughly comparable (with the former representing a $\sim30\%$ of the total decay rate). The dip around $m_{\pi_D}\sim 7.5\, \mathrm{GeV}$ is an artifact of using a perturbative computation. We have assumed couplings to all SM quark species in this subsection, but some portals can favor either up-type or down-type quarks if the UV mediators couple to a right-handed flavor multiplet.

For completeness, we also consider the case where the effective operators simultaneously break $P$ and $CP$, for example through a nonzero $\theta_D$. In this scenario, the dark sector hadrons do not have definite parity, and the $\pi_D$ can then also have couplings of the form 
\begin{equation}
        \mathcal{L}_\text{EFT} \supset \frac{\tilde C_{\pi ff}}{f_{\pi_D}}\pi_D\sum_{f} m_f \bar f  f + \frac{\alpha_s}{8\pi}\frac{\tilde C_{\pi GG}}{f_{\pi_D}}\pi_D  G^{\mu\nu\, a}G^a_{\mu\nu}\,.
        \label{eq:EFT CP even operators}
\end{equation}
The $m_f$ factor in the first term is motivated by minimal flavor violation (MFV), in which the Standard Model Yukawa matrices are the only spurions that break the Standard Model flavor symmetries~\cite{Chivukula:1987py,DAmbrosio:2002vsn}. 
The $\tilde C_{\pi GG}$ coupling has similar phenomenological consequences to those of $C_{\pi GG}$, and we will therefore not consider it any further. 

\subsection{Summary}

The number of unstable $\pi_{D}$ one can construct for a given $N_f$ is directly related to the set of integer partitions of $N_f$ through \cref{eq:flavorcounting}.
Further imposing $C$ conservation can render some additional $\pi_D$ stable, somewhat expanding the range of possibilities. Imposing $CP$ instead also renders some pions stable, but the corresponding $N_{\text{decay}}$ can always be achieved by preserving $C$ and a suitable flavor symmetry as well. 

\cref{fig:ndecay-rinv} reveals that for $\rinv\geq 0.5$, the allowed values for $\rinv$ are essentially dense in steps of $\frac{1}{N_f^2-1}$.
For $\rinv< 0.5$, the allowed $\rinv$ are more sparsely distributed, and one needs to go to very high values of $N_f$ to approach a continuous distribution. In particular, for $\rinv>0$, we can derive the lower bound 
\begin{equation}
   \rinv\geq \frac{2}{N_f+1} \quad \mathrm{for}\quad N_f\geq 4.
\end{equation}
Small values of $\rinv$ therefore require large values of $N_f$. This can lead to additional model-building challenges, e.g.~low-energy Landau poles, as well as challenges in simulating parton showers near the conformal window~\cite{Kulkarni:2025rsl}.

It is always possible that, in concrete realizations with specific parameter choices, some unstable pions could be accidentally long-lived.
However, we find no evidence that this is \emph{generically} the case, as long as higher-order terms in the chiral Lagrangian are accounted for.
For the flavor-universal operators in \cref{tab:discretesym}, one typically expects partial decay widths that depend on the masses of the final-state fermions. This can lead to drops in lifetime whenever a mass threshold is crossed, see \cref{fig: dark pion decay rate Wilson coeff fixed}. 

\section{Scalar Mediators \label{sec:scalarmediators}}

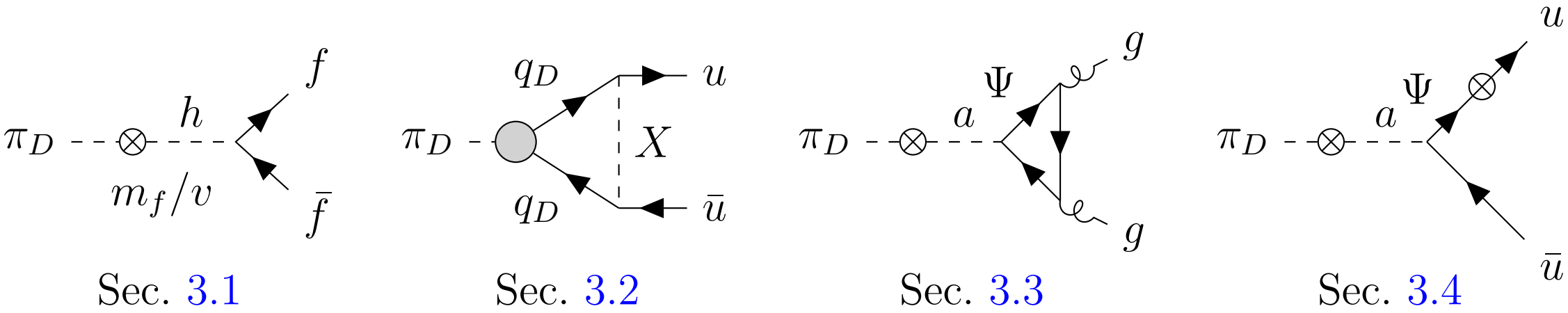
\begin{figure}
    \centering

\tikzset{
  mixing/.style={draw, circle, fill=white, inner sep=0pt, minimum size=7pt,
    path picture={\draw (path picture bounding box.south west) -- (path picture bounding box.north east)
                        (path picture bounding box.north west) -- (path picture bounding box.south east);}},
  dark/.style={black},
  meson/.style={draw, circle, fill=gray!35, inner sep=0pt, minimum size=11pt},
}

\begin{tikzpicture}[baseline=(m.base), scale=0.7]
\begin{feynman}
  \vertex (i) at (0,0) {\(\pi_D\)};
  \vertex[mixing] (m) at (1.4,0) {};
  \vertex (v) at (2.8,0);
  \vertex (f1) at (3.9, 1.0) {\(f\)};
  \vertex (f2) at (3.9,-1.0) {\(\bar f\)};
  \diagram*{
    (i) -- [scalar, dashed, dark] (m) -- [scalar, edge label=\(h\)] (v),
    (f2) -- [fermion] (v) -- [fermion] (f1),
  };
\end{feynman}
\node[anchor=north east, xshift=-2pt, yshift=-4pt] at (v) {\(m_f/v\)};
\node at (1.9,-2.0) {\cref{sec:higgsportal}};
\end{tikzpicture}
\hfill
\begin{tikzpicture}[baseline=(b.base), scale=0.7]
\begin{feynman}
  \vertex (i) at (0,0) {\(\pi_D\)};
  \vertex[meson] (b) at (1.2,0) {};
  \vertex (v1) at (2.6, 0.9);
  \vertex (v2) at (2.6,-0.9);
  \vertex (u1) at (3.9, 0.9) {\(u\)};
  \vertex (u2) at (3.9,-0.9) {\(\bar u\)};
  \diagram*{
    (i) -- [scalar, dashed, dark] (b),
    (b) -- [fermion, dark, edge label=\textcolor{black}{\(q_D\)}] (v1) -- [fermion] (u1),
    (u2) -- [fermion] (v2) -- [fermion, dark, edge label=\textcolor{black}{\(q_D\)}] (b),
    (v1) -- [scalar, edge label=\(X\)] (v2),
  };
\end{feynman}
\node at (1.9,-2.0) {\cref{sec:tchannel}};
\end{tikzpicture}
\hfill
\begin{tikzpicture}[baseline=(m.base), scale=0.7]
\begin{feynman}
  \vertex (i) at (0,0) {\(\pi_D\)};
  \vertex[mixing] (m) at (1.2,0) {};
  \vertex (v) at (2.4,0);
  \vertex (l1) at (3.2, 0.8);
  \vertex (l2) at (3.2,-0.8);
  \vertex (g1) at (4.2, 1.3) {\(g\)};
  \vertex (g2) at (4.2,-1.3) {\(g\)};
  \diagram*{
    (i) -- [scalar, dashed, dark] (m) -- [scalar, edge label=\(a\)] (v),
    (v) -- [fermion, edge label=\(\Psi\)] (l1) -- [fermion] (l2) -- [fermion] (v),
    (l1) -- [gluon] (g1),
    (l2) -- [gluon] (g2),
  };
\end{feynman}
\node at (2.0,-2.0) {\cref{sec: Effective gluon coupling}};
\end{tikzpicture}
\hfill
\begin{tikzpicture}[baseline=(m.base), scale=0.7]
\begin{feynman}
  \vertex (i) at (0,0) {\(\pi_D\)};
  \vertex[mixing] (m) at (1.2,0) {};
  \vertex (v) at (2.5,0);
  \vertex[mixing] (x1) at (3.25, 0.75) {};
  \vertex (f1) at (4.2, 1.7) {\(u\)};
  \vertex (f2) at (4.2,-1.7) {\(\bar u\)};
  \diagram*{
    (i) -- [scalar, dashed, dark] (m) -- [scalar, edge label=\(a\)] (v),
    (v) -- [fermion, edge label=\(\Psi\)] (x1) -- [fermion] (f1),
    (f2) -- [fermion] (v),
  };
\end{feynman}
\node at (2.0,-2.0) {\cref{sec:schannelfermion}};
\end{tikzpicture}
    \caption{Overview of the scalar mediator models considered.}
    \label{fig:scalarmediatordiagrams}
\end{figure}

In this section we present four benchmark models featuring a scalar mediator, with increasing complexity. 
We start with the standard Higgs portal in \cref{sec:higgsportal}, which either requires fine tuning or fairly heavy $\pi_D$. We consider $t$-channel mediators in \cref{sec:tchannel} and two $s$-channel mediators in \cref{sec: Effective gluon coupling} and \cref{sec:schannelfermion}.
The decay channels for each of these models are shown schematically in 
\cref{fig:scalarmediatordiagrams}.

\subsection{Higgs Portal\label{sec:higgsportal}}
The simplest decay portal is a single real scalar $\phi$ with mass $m_\phi$ and interactions
\begin{equation}\label{eq:higgsportaldefinition}
    \mathcal{L}\supset - A\s\phi H^\dagger H-\phi(y^{ij}  \bar q_{D}^{\,i}P_Rq_{D}^{\,j}+\mathrm{h.c.})\,,
\end{equation}
where $H$ is the SM Higgs doublet, $A$ is a scalar trilinear coupling, and $y^{ij}$ are a set of Yukawa couplings between $\phi$ and the dark quarks. This so-called Higgs portal provides a minimal connection between the SM and a hidden sector~\cite{Patt:2006fw}, and Higgs-portal couplings of dark pions have been studied in explicit UV completions~\cite{Cheng:2021kjg}. Exotic Higgs decays were also proposed as a production mechanism for Hidden Valley sectors~\cite{Strassler:2006ri}.

To derive the coupling of $\phi$ with the dark pions, we can substitute $m_q \to m_q+y\phi$ in \cref{eq:chirallag}, which yields 
\begin{equation}
\mathcal{L}\supset  f_{\pi_D} B \phi\mathrm{Tr}\left[i(y^\dagger -y)\Pi\right]\,.
\end{equation}
Below the electroweak scale and upon integrating out $\phi$, this operator mixes the $\pi^a_D$ with the SM Higgs radial mode
\begin{equation}
    \mathcal{L}\supset - \mu_a^2\s h\s \pi_{D}^a\,,
\end{equation}
with
\begin{equation}
    \mu_a^2 = \frac{ v_H f_{\pi_D} B A }{m_\phi^2} \mathrm{Tr}\left[i(y^\dagger -y)T^a\right]\,,
\end{equation}
and $v_H=246$ GeV is the SM Higgs vacuum expectation value.
For $m_{\pi_D}\ll m_h$, the $\pi_D^a$--$h$ mixing angles are  
\begin{equation}
\sin\theta_a \simeq \frac{\mu_a^2}{m_h^2}= \frac{ v_H f_{\pi_D} B A }{m_\phi^2 m_h^2} \mathrm{Tr}\left[i(y^\dagger-y)T^a\right].\label{eq:higgsmixingangle}
\end{equation}

We will now show the parameter space of the theory with minimal tuning. Note that $\sin\theta_a$ is bounded from above, which in turn provides a lower bound on the $\pi_D^a$ lifetime. 
The scalar field $\phi$ develops a vacuum expectation value induced by the trilinear coupling in \cref{eq:higgsportaldefinition}
\begin{equation}
    \langle\phi\rangle = \frac{A\s v_H^2}{2m_\phi^2}\,.
    \label{eq:delta_w}
\end{equation}
This vev contributes to the dark sector quark masses. To avoid tuning, we therefore require
\begin{equation}
    \mathrm{Max}\,|y^{ij}|\,\langle\phi\rangle < m_q
    \quad\Rightarrow\quad
    A < \frac{2m_\phi^2\, m_q}{\mathrm{Max}\,|y^{ij}|\,v_H^2}\,,
    \label{eq:A_bound}
\end{equation}
where $\mathrm{Max}\,|y^{ij}|$ is the maximum of the absolute values of the entries in the $y$ matrix.
Substituting this into \cref{eq:higgsmixingangle}, we obtain 
\begin{equation}\label{eq:sinalpha_intermediate}
    \sin\theta_a < \frac{2 B f_{\pi_D}\,m_q\;\mathrm{Tr}[i(y^\dagger-y)\,T^a]}{\mathrm{Max}\,|y^{ij}|\,v_H\,m_h^2}\,.
\end{equation}
We can simplify this further by using  $m_{\pi_D}^2 \simeq 2 B m_q$ and introducing the parameter
\begin{equation}
    \xi_a \equiv \frac{\mathrm{Tr}[i(y^\dagger-y)T^a]}{\mathrm{Max}|y^{ij}|}
\end{equation}
to arrive at
\begin{equation}\label{eq:higgsmixanglebound}
    \sin\theta_a \lesssim \xi_a\frac{f_{\pi_D}\,m_{\pi_D}^2}{\,v_H\,m_h^2}.
\end{equation}
Aside from the $\xi_a$, all dependence on the portal parameters has dropped out from \cref{eq:higgsmixanglebound}, providing a bound that is controlled entirely by the dark pion mass, the dark pion decay constant, and the SM electroweak scale. 
In particular, this bound does not depend on $m_\phi$, which may seem counterintuitive at first. However, in the $m_\phi \to \infty$ limit, there is a stronger bound, which is found by replacing \cref{eq:A_bound} with the  perturbativity bound $A\lesssim 4\pi\s m_\phi$. When plugged into \cref{eq:sinalpha_intermediate}, this constraint does drive $\sin\theta_a\to0$ for $m_\phi\to\infty$, as expected.
Here, we assume we are in the intermediate regime where $\phi$ is heavy enough to be integrated out but light enough that \cref{eq:A_bound} still provides the most relevant bound on $A$. 
This is the case if $m_\phi\lesssim 2\pi |y^{ij}|v_H^2/m_q$, which can be in the 10 to 100 TeV range for the parameter space of interest to us. However, $\phi$ is allowed to be lighter than this and may double as the mediator that produces the dark quarks and initiates the dark shower if $|y^{ij}|\sim \mathcal{O}(1)$.

The decay width of the $\pi_D^a$ is
\begin{equation}
    \Gamma(\pi^a_D \to \mathrm{SM}) = \sin^2\theta_a\cdot\Gamma_h^\mathrm{SM}(m_{\pi^a_D}),
    \label{eq:pi_width}
\end{equation}
with $\Gamma_h^\mathrm{SM}(m_{\pi^a_D})$ the decay width of the SM Higgs after setting $m_h=m_{\pi^a_D}$.
We take the function $\Gamma_h^\mathrm{SM}(m_{\pi^a_D})$  from Ref.~\cite{Gershtein:2020mwi}, which  relied primarily on Refs.~\cite{Spira:1997dg,Winkler:2018qyg}. (See Ref.~\cite{Gieseke:2025gfq} for a recent, qualitatively similar result.)
Na\"ively, one may enhance $\sin\theta_a$ by taking $f_{\pi_D}\gg m_{\pi_D}$. Na\"ive dimensional analysis suggests a dark confinement scale of order $\Lambda_D\sim4\pi f_{\pi_D}$. At a fixed production scale, increasing $f_{\pi_D}$ therefore shortens the shower phase of the fragmentation process and tends to reduce the dark-hadron multiplicity. We adopt $f_{\pi_D}\sim m_{\pi_D}$ as a benchmark for the lifetime estimates below. Combining \cref{eq:higgsmixanglebound} and \cref{eq:pi_width}, this leads to an approximate scaling of $c\tau\sim m_{\pi_D}^{-7}$.

\begin{figure}
    \centering
\includegraphics[width=0.75\linewidth]{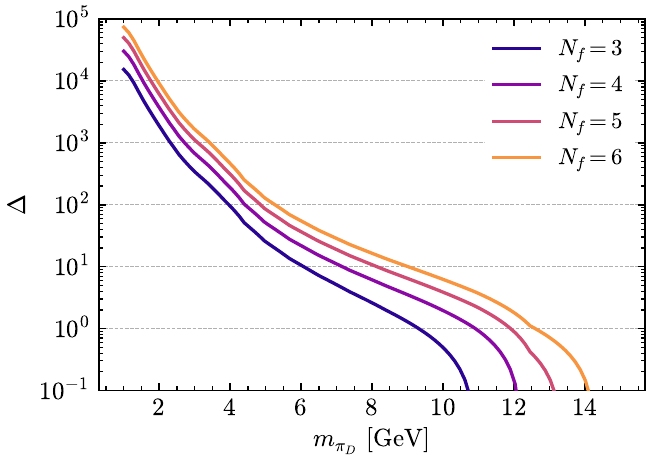}
    \caption{Estimate of the minimum required fine tuning in the Higgs portal model, defined as  $\Delta \equiv \left|\mathrm{Max}\,|y^{ij}|\,\langle\phi\rangle-m_q\right|/m_q$, assuming that all $\pi_D^a$ are required to decay promptly. }
    \label{fig:tuninghiggs}
\end{figure}

To obtain an approximate bound on $m_{\pi_D}$, we need to estimate the $\xi_a$. Such an estimate depends on the number of $\pi_D^a$ that are assumed to be stable, and here we specialize to the case where all $\pi^a_D$ are required to decay promptly. This then amounts to bounding the smallest of all $\xi_a$
\begin{equation}
    \tilde \xi = \mathrm{Min}_a [\xi_a]\,,
\end{equation}
which would correspond to the longest-lived $\pi_D^a$.
One can show that the most stringent bound is $\tilde\xi\leq \sqrt{2}$.
However, the choices of $y$ that saturate this bound are highly non-generic, which one could consider a form of fine tuning. 
Instead, we estimate what would be a \emph{generic} expectation for $\tilde\xi$ with a sample of random matrices. For this purpose, we draw the real and imaginary parts of $y^{ij}$ from a standard normal distribution and evaluate $\tilde\xi$. Taking the median and 90$^\text{th}$ percentile of the resulting distribution, we obtain the following dependence on $N_f$
\begin{subequations}
\begin{align}
  \tilde\xi_{\rm med} &\simeq \frac{0.40}{N_f^2} + \frac{1.6}{N_f^4}\,, \label{eq:xi_med}\\
  \tilde\xi_{90}      &\simeq \frac{1.37}{N_f^2} + \frac{3.7}{N_f^4}\,, \label{eq:xi_90}
\end{align}
\end{subequations}
both of which are substantially smaller than the absolute bound of $\tilde\xi \leq \sqrt{2}$.

Next, we estimate the minimum possible $m_{\pi_D}$ as a function of the fine tuning needed in \cref{eq:A_bound}, for which we use the $\tilde\xi_{90}$ and set $m_{\pi_D}=f_{\pi_D}$. 
The result is shown in \cref{fig:tuninghiggs}.
We see that GeV-scale $m_{\pi_D}$ would require a very large amount of fine tuning, effectively disfavoring a prompt dark shower. If we insist on a generic choice of parameters, we find $m_{\pi_D}\gtrsim 7$ GeV for $N_f=3$, and slightly higher $m_{\pi_D}$ as $N_f$ is increased. 
A qualitatively similar bound was found earlier for a Higgs portal model with scalar quarks instead of fermionic quarks~\cite{Knapen:2021eip}.  
The control over hadronization for a theory of scalar quarks is, however, much more limited than in the case we consider here, and existing simulation frameworks are not equipped to handle the scalar case. 

Before concluding, a few more phenomenological comments are in order. First, since the decay occurs through mixing with the SM Higgs, the branching ratios will be hierarchical in the masses of the SM fermions. This implies a bottom-rich dark shower for $m_{\pi_D}\gtrsim 2 m_B$ and a $\tau$/charm-rich dark shower otherwise. Related heavy-flavor and tau-enriched dark-shower phenomenology is discussed in Refs.~\cite{Strassler:2008fv,Beauchesne:2018myj,Kar:2022hxn,Beauchesne:2022phk}. Higgs-initiated dark-QCD showers have also motivated dedicated substructure studies~\cite{Lu:2023gjk}, including gluon-rich dark-jet scenarios~\cite{Chen:2025btv}.

Second, the anti-Hermitian component of $y$ breaks $P$ in the dark sector, which is needed to mix the $P$-odd $\pi_D^a$ with the $P$-even $\phi$. 
Depending on the structure of $y$ relative to $m_q$, this interaction may also break $CP$.
The $\phi H^\dagger H$ operator, however, does not communicate this to the SM to a degree that is phenomenologically relevant.

Third, integrating out $\phi$ at tree level also generates operators of the schematic form
\begin{equation}
    \frac{1}{2 m_\phi^2} (\bar q_{D} y q_{D})(\bar q_{D} y q_{D}) +\mathrm{h.c.}\,,
\end{equation}
which maps onto  
\begin{equation}
\mathcal{L}\supset \Big(a \mathrm{Tr}\left[\Sigma^\dagger y\right]^2+b\mathrm{Tr}\left[\Sigma^\dagger y\Sigma^\dagger y\right]\Big) +\mathrm{h.c.}
\label{eq: 4 fermi match chiral}
\end{equation}
in the chiral Lagrangian, with $a$ and $b$ non-perturbative coefficients. 
These operators are responsible for breaking the residual accidental symmetries we described in \cref{sec:accidentalsyms}.

\subsection{\texorpdfstring{$t$}{t}-channel Portal}
\label{sec:tchannel}
Next, we consider a set of heavy scalar mediators $X$ with mass $M_X$ that connect the dark quarks $q_D$ to SM quarks via 
\begin{equation}\label{eq:tchannelportal}
    \mathcal{L}_{\rm Yuk} \supset - y^{\alpha ij} \, \bar q_D^{\,\alpha}\, X^{i} \, P_R u^j +\text{h.c.}\,,
\end{equation}
where $y^{\alpha ij}$ is a Yukawa coupling, $X^i$ a set of heavy scalar mediator particles, and $u^j$ the SM up-type quarks. $P_R$ projects the quarks to their right-handed component, the electroweak singlet.
The SM gauge representation of the scalar mediators $X^{i}$ is the conjugate of that of the ${u}^j$ and its dark gauge group representation is the same as $q_D^\alpha$. 
Here, $i$ and $j$ are SM flavor indices, and $\alpha$ is a dark sector flavor index.
In general, this operator generates strongly constrained $\Delta F=2$ flavor processes in the SM quark sector~\cite{Bensalem:2021qtj}. One way to suppress these effects is to require that \cref{eq:tchannelportal} introduce no new breaking of the SM flavor symmetries, following the minimal-flavor-violation organizing principle~\cite{DAmbrosio:2002vsn}.
This implies that we can write the interaction as
\begin{equation}\label{eq:tchannelportaldiagonal}
    \mathcal{L}_{\rm Yuk} \supset - y^{\alpha} \, \bar q_D^{\,\alpha}\, X^{i} \, P_R u^i+\text{h.c.}\,.
\end{equation}
The price we pay for this convenient arrangement is that there must be three mass-degenerate $X$ particles, one for each generation in the SM.\footnote{With a single $X$ mediator, flavor constraints favor restricted textures or alignments of the portal couplings~\cite{Agrawal:2014aoa,Renner:2018fhh,Carmona:2024tkg,Bensalem:2021qtj}. Such structures may arise from UV flavor dynamics. The flavor-triplet mediator construction used here instead supplies a sufficient flavor-symmetric realization.}
We can always rephase the $q_D$ to ensure the $y^{\alpha}$ are real. The Yukawa operator in \cref{eq:tchannelportaldiagonal} therefore preserves $CP$ but breaks $C$.
Similar operators can be written for the SU(2)$_L$ doublet and down-type singlet quarks, with qualitatively similar phenomenology.
This type of mediator is a canonical benchmark for emerging jets~\cite{Schwaller:2015gea,Renner:2018fhh,Mies:2020mzw,Carrasco:2023loy,Carmona:2024tkg}, but it has also been considered in the context of semi-visible jets~\cite{Cohen:2017pzm,Beauchesne:2017yhh,Kar:2020bws,Mies:2020mzw,Kar:2022hxn,Carmona:2024tkg}. The portal is leptophobic by construction, so if the dark hadrons can decay promptly, the semi-visible jets may closely resemble a QCD jet.

\begin{figure}[t]
    \centering

    \begin{minipage}[t]{0.38\linewidth}
        \centering
        \vspace{3.5em}
        \renewcommand{\arraystretch}{1.15}
    \begin{tabular}{c|l}
        $N_f$ &$N_{\text{decay}}$ \\\hline
         2& 1, 2\\
         3& 2, 3, 5\\
         4& 3, 4, 6, 9\\
         5& 4, 5, 7, 10, 14
    \end{tabular}
    \end{minipage}\hfill
    \begin{minipage}[t]{0.58\linewidth}
        \centering
        \vspace{0pt}
        \includegraphics[width=\linewidth]{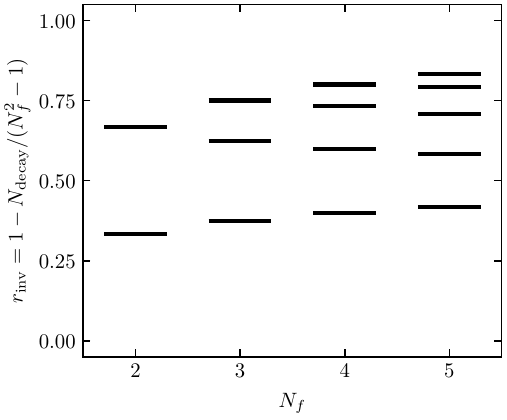}
    \end{minipage}

    \caption{
    \textbf{Left:} Possible numbers of unstable pions as a function of $N_f$ for the $t$-channel model.
    \textbf{Right:} Possible values of $\rinv$, as in \cref{fig:ndecay-rinv}.}
    \label{fig:rinvtchannel}
\end{figure}

Integrating out the mediators, this portal generates the effective operator 
\begin{equation}
    \mathcal{L}\supset \frac{y^\alpha y^{\beta}}{M_X^2} (\bar q_D^{\,\alpha} P_R u^i )(\bar u^i  P_L q_D^\beta  ) = -\frac{y^\alpha y^{\beta}}{2M_X^2} (\bar{q}_D^{\,\beta} \gamma_\mu P_L q_D^\alpha) (\bar{u}^{i} \gamma^\mu P_R u^i)\,,
\end{equation}
using the Fierz identity. Matching the axial part of the $q_D$ current onto the dark sector chiral Lagrangian, this operator generates
\begin{equation}
    \mathcal{L}\supset \frac{\hat y^a f_{\pi_D}}{8 M_X^2} \partial_\mu \pi^a_D \,\bar{u}^i\,\gamma^\mu \gamma_5 u^i\,,\label{eq:tchannelMatched}
\end{equation}
where we dropped the vector component of the fermion current, as it vanishes upon integration by parts.
The effective couplings $\hat y^a$ are the projections of the $y^\alpha y^{\beta}$ onto the $T^a$ generators ($y^\alpha y^{\beta}\equiv \hat y^a (T^a)^{\alpha\beta}$).
Since $CP$ is conserved and the axial current on the SM side is $CP$ odd, all $\hat y^a$ corresponding to $CP$-even $\pi^a_D$ must vanish. This corresponds to the counting in \cref{eq:selectC}.
However, since the $y^\alpha y^{\beta}$ matrix has rank 1, it can have at most one non-trivial block with zeros elsewhere.
This restricts the argument in \cref{eq:selectC} further to
\begin{align}
    N_{\text{decay}}&\in\Big\{-1+ \frac{d(d+1)}{2} +(N_f-d): \forall d\leq N_f\Big\}\,.
\end{align}
The resulting values of $N_{\text{decay}}$ are much more restricted and are shown in \cref{fig:rinvtchannel}.

Next, we estimate the minimum achievable lifetime of the $\pi_D^a$ that are unstable. 
We can match \cref{eq:tchannelMatched} to the general operators defined in \cref{eq:effoperators}, except that \cref{eq:effoperators} considered all quarks, not just the up-type ones. For $2\s m_B>m_{\pi_D}>2\s m_D$, the decay rate is dominated by the coupling to charm quarks, and the analysis in \cref{sec:EFT} applies directly. In this region, we require
\begin{equation}
    C_{\pi ff}\gtrsim 4\times 10^{-6}
\end{equation}
for the proper decay length $c\tau$ of the $\pi_D$ to remain smaller than 1\,mm (see \cref{fig: dark pion decay rate Wilson coeff fixed}). 
Using \cref{eq:tchannelMatched}, we find
\begin{equation}
    C_{\pi ff} = \frac{\hat y^a}{4} \left(\frac{f_{\pi_D}}{M_X}\right)^2,
\end{equation}
leading to $c\tau\sim m_{\pi_D}^{-3}$ power-law scaling given the assumption $f_{\pi_D}\sim m_{\pi_D}$.
ATLAS has already set a bound of $\hat y^a/M_X^2\lesssim 1/(2\,\text{TeV})^2$, over the whole range of $\rinv$~\cite{ATLAS:2023swa}. Combining these and taking $f_{\pi_D}\sim m_{\pi_D}$, we find
\begin{equation}
    m_{\pi_D}\gtrsim 7.5\,\text{GeV}
\end{equation}
as the condition for promptly decaying $\pi_D$.

In summary, the ${\pi_D}$ in the $t$-channel model can decay promptly to all hadronic final states if their mass is larger than roughly 7.5\,GeV. There are, however, a number of handles that can help to separate the signature from regular QCD jets: 
\begin{enumerate}
    \item The colored mediator $X$ can either be pair-produced $gg\to XX$ or produced in association with a jet $gq\to q X$~\cite{Kar:2026yzj}. 
The latter requires $\mathcal{O}(1)$ Yukawa couplings, but this is precisely what is needed to maintain prompt decays.
\item The final states are very rich in heavy flavor. This corresponds to a charm-rich signal for the example we choose, but a bottom-rich signal is also plausible if the dark pions are sufficiently heavy and one modifies \cref{eq:tchannelportal} to include the down-type quarks. 
\item Finally, as shown in \cref{fig:rinvtchannel}, small and large values of $\rinv$ are disfavored. This implies that the most challenging signatures to distinguish from the SM background are also difficult to obtain from this UV model.
\end{enumerate}

\subsection{\texorpdfstring{$s$}{s}-channel Gluon Portal}
\label{sec: Effective gluon coupling}
In the previous section, we introduced a set of mediators that facilitated decay by $t$-channel exchange and were charged under both the SM and dark sector gauge groups. 
Alternatively, we can consider an SM-singlet mediator and route the decay through the $s$-channel.
To accomplish this, we consider a pseudoscalar mediator $a$ with mass $m_a$ that couples to the dark sector quarks and a set of vector-like colored fermions $\Psi$, with multiplicity $N_\Psi$ and mass $M_\Psi$. If we take $\Psi$ in the same gauge representation as one of the SM quarks, a tiny mixing suffices to make them decay before the onset of Big Bang Nucleosynthesis, without introducing a problematic amount of flavor violation. Here, we assume that this mixing is too small to contribute to the $\pi_D$ decay. The alternative case is covered in \cref{sec:schannelfermion}. 

The Lagrangian defining the model is
\begin{equation}
    \mathcal{L}\supset -\frac{1}{2} m_a^2 a^2-iy_D a \,\bar q _D \gamma_5 q_D-iy_\Psi a \bar \Psi \gamma_5 \Psi\,.
    \label{eq: gluon portal lagrangian}
\end{equation}
The flavor indices in the dark sector are left implicit, but it should be understood that the $y_D$ coupling can be chosen to break all or some flavor symmetries in the dark sector, following the discussion in \cref{sec:model}.
After integrating out $\Psi$, we find
\begin{equation}
\mathcal{L}\supset -i y_D \s a\s  \bar q_{D}\gamma_5 q_{D}  - \frac{\alpha_s N_\Psi}{8\pi}\frac{y_\Psi }{M_\Psi}a\s G^a_{\mu \nu}\tilde G^{a\mu \nu}-\frac{1}{2}m_a^2 a^2\,,
\end{equation}
which provides an effective coupling of $a$ to gluons. The above operators can be matched to the chiral Lagrangian to analyze the mass mixing of the pions with the pseudoscalar. Assuming that all the pion masses are approximately degenerate, we obtain the mass terms 
\begin{equation}
    \mathcal{L}\supset -\frac{1}{2}m_a^2 a^2-\sum_a\frac{1}{2}m_{\pi_D}^2 (\pi_{D}^a)^2-\frac{m_{\pi_D}^2}{m_q}f_{\pi_D} \sum_a \Tr\left(y^H_{D}T^a\right) \pi_{D}^a \s a\,,
\end{equation} 
where $y^H_{D}=(y_D+y_D^\dagger)/2$.
For this mass matrix to be positive definite (i.e.~free of tachyons), its determinant has to be positive, which means that
\begin{equation}
    m_a^2 m_{\pi_D}^{2(N_f^2-1)}- \left(\frac{m_{\pi_D}^2 f_{\pi_D}}{m_q}\right)^{2} m_{\pi_D}^{2(N_f^2-2)} \frac{1}{2}\left[\Tr{(y^H_D)^2}-\frac{1}{N_f}\Tr{y^H_D}^2\right]\geq 0,
\end{equation}
which tells us
\begin{equation}
    m_a\geq m_{\pi_D} \frac{f_{\pi_D}}{m_q} \sqrt{\frac{1}{2}\Tr{(y^H_D)^2}-\frac{1}{2N_f}\Tr{y^H_D}^2},
    \label{eq: tachyon bound on pseudoscalar mass}
\end{equation}
where we used the completeness relation of SU$(N_f)$ generators to obtain the first inequality. This relation naturally establishes a hierarchy between $m_{\pi_D}$ and $m_a$ while we are in the regime of validity of the chiral Lagrangian, i.e.~$f_{\pi_D}>m_q$.
If $a$ also has a scalar coupling in addition to the pseudoscalar coupling, it would contribute a tadpole for $a$ to the above quadratic Lagrangian. In that case, the bound we derive becomes a tuning on the quark mass exactly as in \cref{eq:A_bound}, instead of being given by vacuum stability. 

Returning to the UV Lagrangian and integrating out $a$, assuming $M_\Psi\gg m_a$, one obtains the effective operator
\begin{equation}
\mathcal{L}\supset - \frac{\alpha_s N_\Psi}{8\pi} \frac{y_\Psi}{M_\Psi}\frac{f_{\pi_D}^2 B}{2 (m_a^2-m_{\pi_D}^2)} \mathrm{Tr}[i \,y_D \Sigma^\dagger] G^{a\mu\nu}\tilde G^a_{\mu\nu} + \text{h.c.}\,.
\end{equation}
The Wilson coefficient then takes the form
\begin{equation}\label{eq:Cgg_gluonportal}
    C_{\pi GG}=N_\Psi y_\Psi\frac{ f_{\pi_D}^2 B}{(m_a^2-m_{\pi_D}^2)M_\Psi}\mathrm{Tr}[(y_D+y_D^\dagger) T^a]\,.
\end{equation}
We take $M_\Psi=2\,\mathrm{TeV}$ as a representative benchmark and maximize the decay rate over the remaining parameters. The applicable direct-search constraints depend on many details. For example, long-lived charged-particle searches~\cite{ATLAS:2025fdm,CMS:2024nhn} and prompt vector-like quark searches~\cite{ATLAS:2024xdc,ATLAS:2024zlo} probe different regimes. Their applicability must, of course, be checked in detail for the chosen UV parameters. 

To maximize the decay rate, we take $m_a$ as small as possible and $y_\Psi y_D$ as large as possible. This creates a tension, as the quantum corrections to $m_a$ generated by $\Psi$ loops are given by
\begin{equation}
    \delta m_a^2\simeq y_\Psi^2\frac{3 N_\Psi M_\Psi^2}{4 \pi^2}\,.
\end{equation}
To avoid fine tuning or cancellations between the tree-level $m_a^2$ and $\delta m_a^2$, we will take $\delta m_a^2$ as a lower bound on $m_a^2$.
This immediately points to an issue: the same loop diagram we just computed is quadratically divergent, so $m_a$ receives quantum corrections from all UV physics that is coupled to $a$, which leads to a hierarchy problem for $m_a$ analogous to that of the SM Higgs mass.

Na\"ively taking $y_\Psi$ and $y_D$ to be as large as possible will lead to Landau poles at some low scale, which we could take as low as 10\,TeV to be above the LHC scale. The new physics encountered before the Landau poles will thus give an even larger contribution to $\delta m_a^2$, suppressing the decay rate further.
The other possibility we consider is to place these Landau poles in the deep UV (above the Planck mass $M_{\text{Pl}}=2.4 \times 10^{18}\,\rm GeV$) and assume that some other mechanism solves our hierarchy problem, e.g.~supersymmetry at the scale $M_\Psi$.

Taking the Landau poles above the Planck scale turns out to be the most convenient choice to maximize the decay rate in this model, which gives
\begin{equation}\label{eq:Cgg_gluonportal_bound}
    C_{\pi GG}\lesssim \frac{8\pi^2}{3} \frac{f_{\pi_D}^2B}{M_\Psi^3} \frac{c_a}{y_\Psi} \qquad\text{with}\qquad c_a=\Tr{y_D^H T^a}\,,
\end{equation}
resulting in a $c\tau\sim m_{\pi_D}^{-7}$ power law.
The inequality in \cref{eq:Cgg_gluonportal_bound} assumes that $\delta m_a^2$ is an irreducible contribution to the pseudoscalar mass. We then see that the decay rate will be proportional to $(y_D/y_\Psi)^2$ as long as $m_a>m_{\pi_D}$. This means that we expect the decay rate to be maximally prompt when $m_a\sim m_{\pi_D}$, but we have to take $m_a\gtrsim 5 m_{\pi_D}$ to avoid the tachyonic instability in \cref{eq: tachyon bound on pseudoscalar mass}. It can be seen that $y_\Psi$ is technically natural, so there is no problem making it arbitrarily small. In particular, we will need $y_\Psi\sim 10^{-2}$ to make the pseudoscalar light enough. 

\begin{figure}
    \centering
    \includegraphics[width=0.5\linewidth]{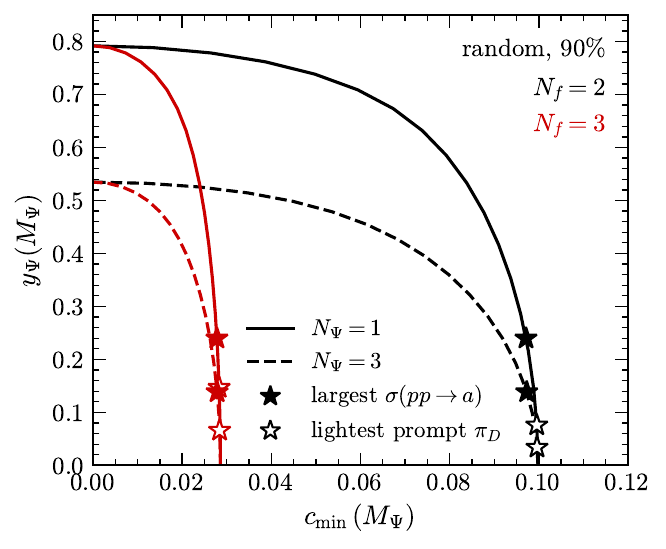}
    \caption{The region of the plot below and to the left of the different curves represents the allowed parameter space of $y_\Psi$ against $c_{\text{min}}$ for which the theory does not run into any Landau pole below $M_{\text{Pl}}$. The different colors and line styles represent different values of $N_f$ and $N_\Psi$, respectively, while the stars represent, for each choice, the two benchmarks that maximize the decay rate (white star) and the production cross section (black star).}
    \label{fig:y_Psi c_min}
\end{figure}

Let us then try to understand what the bound on the Landau pole implies for the decay rate.
For a matrix $y_D$, the running takes the form
\begin{subequations}
\begin{align}
    16\pi^2 \frac{\text{d} y_D}{\text{d}t} &= 3\, y_D y_D^\dagger y_D
    + y_D \left[ 2 N_c \operatorname{Tr}\!\big(y_D^\dagger y_D\big) + 6 N_\Psi y_\Psi^2
    - 6\, C_F(N_c)\, g_D^2 \right] , \\[6pt]
  16\pi^2 \frac{\text{d} y_\Psi}{\text{d}t} &= y_\Psi \left[ \left(6 N_\Psi + 3\right) y_\Psi^2
    + 2 N_c \operatorname{Tr}\!\big(y_D^\dagger y_D\big) - 8\, g_3^2 \right] 
    \,.
\end{align}
\end{subequations}
For small $y_\Psi$ and $N_c\gtrsim 3$, the running is dominated by $\text{Tr}\{y_D y_D^\dagger\}$, and thus the condition of no Landau pole below $M_{\text{Pl}}$ on $y_D$ can be recast as a limit on $\Tr{y_D^2}$:
\begin{equation}
    \operatorname{Tr}\!\big(y_D^\dagger y_D\big)\Big|_{M_\Psi}
    < \frac{8\pi^2}{\ln\!\left(M_{\text{Pl}}/M_\Psi\right) \left( 2 N_c + 3/p \right)}\,,
\end{equation}
where $p=\frac{\Tr{y_D^\dagger y_D}^2}{\Tr{(y_D^\dagger y_D)^2}}\sim N_f/2$.\footnote{The relation $p=\Tr(y_Dy_D^\dagger)^2/\Tr((y_D y_D^\dagger)^2)\sim N_f/2$ holds for large $N_f$ and relies on the cancellation of terms with random phases inside the traces.} 
In order to estimate the size of the smallest $c_a$ that is fixed by this condition, we generate a set of random matrices in which both the real and the imaginary parts have a Gaussian distribution around zero. We define
\begin{equation}
   \tilde\xi=\frac{c_\text{min}}{\sqrt{\Tr(y_Dy_D^\dagger)}}\qquad\text{with}\qquad c_\text{min}=\min_a\big\{\Tr(y^H_D T^a)\big\}\,.
\end{equation}
The coefficient $\tilde \xi$ scales as $1/N_f^3$:~one power of $1/N_f$ comes from the bound on $\Tr{y_D^2}\sim N_f^2 c_\text{average}^2$, and the remaining $1/N_f^2$ suppression with respect to the average value is due to the random distribution of the phases of the matrix as in \cref{sec:higgsportal}. For our ensemble, the mean value of $\tilde \xi$ can be computed analytically:
\begin{equation}
    \langle \tilde\xi\rangle =\frac{\sqrt{\pi/2}}{2N_f^3}\,
\left[ 1 + \frac{1}{8N_f^2} + \frac{\pi/2 + 1/128}{N_f^4} + \mathcal{O}\!\left(N_f^{-6}\right) \right]\,.
\end{equation}
In order to make a conservative estimate, we allow for a $10\%$ fine tuning and take the $90$th percentile value $\tilde\xi_{90}$, which gives
\begin{align}
    C_{\pi GG}&\lesssim \frac{8\pi^2}{3} \frac{f_{\pi_D}^2B}{M_\Psi^3} \frac{\tilde\xi_{90}}{y_\Psi} \sqrt{\Tr(y_D y_D^\dagger)}\notag\\[4pt]
    &\lesssim \frac{8\pi^2}{3} \frac{f_{\pi_D}^2B}{M_\Psi^3} \frac{\tilde\xi_{90}}{y_\Psi} \sqrt{\frac{8\pi^2}{\ln\!\left(M_{\text{Pl}}/M_\Psi\right) \left( 2 N_c + 3/p \right)}}\,.
\end{align}
This estimate is valid as long as $y_\Psi$ is small. When $y_\Psi$ becomes large, we must evaluate the RG flow of the coupled system of differential equations.
For our ensembles of $N_f=2$ and $N_f=3$ matrices, we plot the value of $y_\Psi$ and the corresponding $90\%$ value of $c_{\text{min}}$ in \cref{fig:y_Psi c_min}.

\begin{figure}
    \centering
    \includegraphics[width=0.495\linewidth]{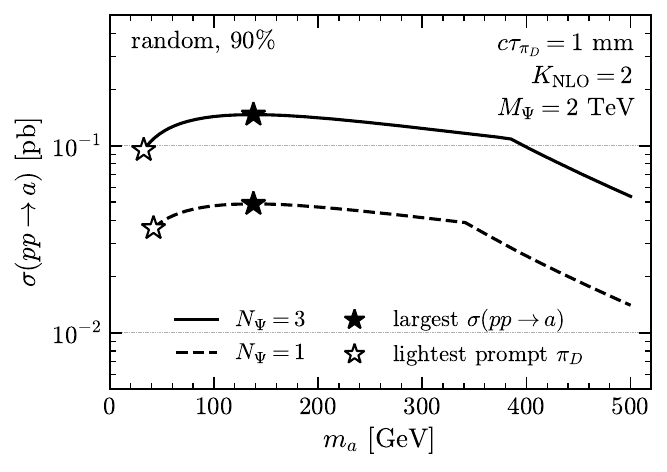}
    \includegraphics[width=0.49\linewidth]{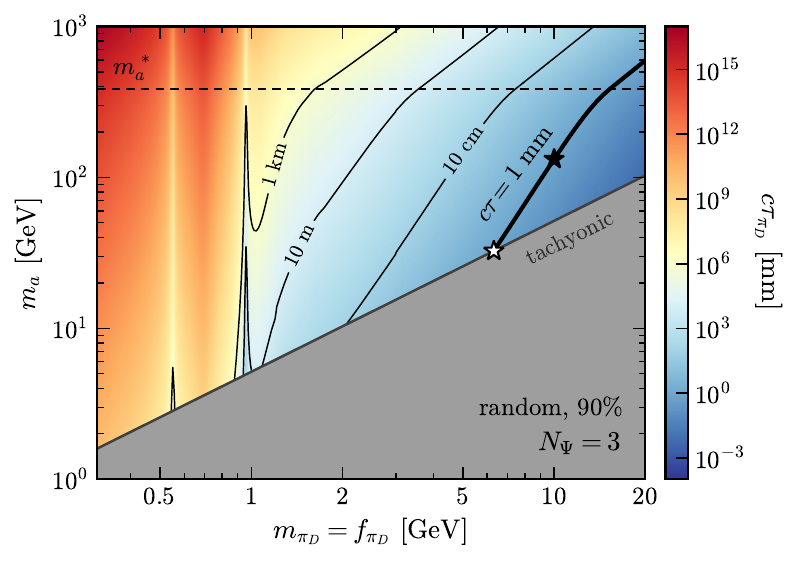}
    \caption{\textbf{Left:} Gluon-fusion cross section of $a$ at the 13 TeV LHC, for the models that lie along the $c\tau=1\,\rm mm$ line. The cross section initially increases because $y_\Psi$ is proportional to $m_a$. This increase is partially compensated by the decrease in the gluon PDF, giving rise to a very wide maximum in which the production cross section is comparable across a wide range of masses. When $y_\Psi$ is saturated to the Landau pole, the cross section decreases sharply.
    \textbf{Right:} Proper lifetime contours of the longest-lived pion as a function of $m_{\pi_D}$ and $m_a$ for $N_\Psi=3$ and $N_f=2$. The decay coefficient $c_{\text{min}}$ is chosen as the 90$\%$ value from \cref{fig:y_Psi c_min}. The shaded region corresponds to the region where the theory would develop a tachyonic instability (\cref{eq: tachyon bound on pseudoscalar mass}). The dashed line instead represents the minimum value of the pseudoscalar mass $m_a^*$ for which the Yukawa coupling can reach its perturbative limit, without any fine tuning. Above it, we have to start adding a tree-level mass to $m_a$ to keep $y_\Psi$ perturbative. The stars correspond to the benchmark models shown to maximize the decay rate (white star) and the production cross section (black star).}
    \label{fig:alpschannelproduction}
\end{figure}

The decay rate is shown in \cref{fig:alpschannelproduction}, and we find that it can be prompt for $m_{\pi_D}\gtrsim 6 \, \rm GeV$.
For small $y_\Psi$, the light $a$ decays into a small number of dark hadrons.
If a significant fraction of the $\pi_D$ remain invisible, it is plausible that monojet searches may have some constraining power.
In this scenario, however, the $a$ production cross section is only $\sim 95 \,\rm fb$ (for $N_\Psi=3$, see \cref{fig:alpschannelproduction}), as taking $y_\Psi$ to be small to make $a$ light reduces the coupling to gluons.
The production cross section can thus be increased at the price of increasing $m_a$ and lowering the decay rate. For example, a benchmark with $m_a=132 \, \rm GeV$, which corresponds to a cross section of $\sim 150 \,\rm fb$, is unconstrained by dijet searches~\cite{ATLAS:2025okg}. This benchmark is shown with a black star in \cref{fig:alpschannelproduction}. From the same plot, we can read off that, for this benchmark, we expect $m_{\pi_D}\gtrsim 10$\,GeV if the pions are to decay promptly. At the same time, the greater $m_a$ makes it possible to have a signature that looks more like a dark shower.

Another completely different approach to make $m_a$ light would have been to shield it from all quantum corrections via a shift symmetry, by having $a$ come from the phase of some complex scalar field. However, this turns out to be counterproductive: the vev of this complex scalar will have to provide a mass both to the light pions and to the heavy $\Psi$, and the separation of their scales makes the $y_D$ Yukawa very small and suppresses the decay rate. In short, it changes the requirement from a small $y_\Psi$  to a small $y_D$.

Finally, integrating out $a$ gives the 4-dark fermion effective operator of the schematic form
\begin{equation}
y_{D}^{ij}y_{D}^{k\ell*} (\bar{q}_{D}^{\,i} \gamma_5 q_{D}^j)(\bar{q}_{D}^k \gamma_5 q_{D}^\ell)^\dagger\,,
\end{equation}
whose matching onto the chiral Lagrangian is the same as in \cref{eq: 4 fermi match chiral}. This lifts the accidental symmetries discussed in \cref{sec:accidentalsyms}.
If there is $CP$ violation in the dark sector, the pseudoscalar $a$ is expected to acquire a vev due to the chiral condensate, or equivalently due to the $\theta_D$ angle of the confining group. Its coupling to SM gluons therefore induces an effective contribution to the SM $\bar \theta$
\begin{equation}
    \mathcal{L}\supset \frac{\alpha_s}{8 \pi}\left(-\frac{N_\Psi y_\Psi}{M_\Psi}\langle a \rangle +\bar\theta\s\right) G^{\mu \nu\,a}\tilde G^a_{\mu\nu}\,.
\end{equation}
This contribution spoils all the solutions to the strong $CP$ problem in which $\bar \theta\simeq 0$  because of a UV symmetry (inducing an additional contribution to the $CP$-violating angle that can be estimated as $\theta_{\rm eff}\sim y_\Psi \frac{\Lambda_D^2}{M_\Psi m_a}\sim10^{-6}$), unless we also include the dark sector in these UV completions. 
An axion solution to the strong $CP$ problem remains nonetheless viable, as it automatically cancels this tadpole. 
In addition, $CP$ violation in the dark sector could contribute to higher-dimensional, $CP$-violating operators on the SM side.
The leakage to the SM happens because of the trilinear pseudoscalar coupling induced by a phase $\delta$,\footnote{Think, for example, of the heavy axion mass pinning it at some $\theta_D\neq 0$. The dark gauge group then generates a potential $\sim\Lambda_D^4 \cos(y_D a/m_q+\theta_D)$. The linear term in $a$ is zero at the minimum of the combined potential, so the first $CP$-violating term is $\sim \Lambda_D^4y_D^3\sin{\theta_D} a^3/m_q^3$.}  which generates the $\sim \frac{\Lambda_D^4\sin \delta \,y_\Psi^3 y_D^3}{ M_\Psi^3 m_q^3 m_a^6} (G\tilde G)^3$ operator in the IR theory. This operator is dimension 12, so we expect it to be subleading. However, it can create other lower-dimensional operators at loop level. In particular, the lowest-dimensional contribution to the neutron electric dipole moment that is not set to zero by an axion solution will be the Weinberg operator $\sim \frac{1}{256 \pi^4}\frac{\Lambda_D^4\sin \delta\, y_\Psi^3 y_D^3}{ M_\Psi^3 m_q^3} f_{abc} G^a G^b \tilde G^c$~\cite{Weinberg:1989dx}. For a low scale $\Lambda_D$ and taking $\Psi$ heavy enough to avoid the LHC bounds, the contribution from the Weinberg operator is subleading with respect to the neutron electric dipole moment induced by the CKM phase~\cite{Weinberg:1989dx, Demir:2002gg}.

\subsection{\texorpdfstring{$s$}{s}-channel Fermion Portal \label{sec:schannelfermion}}

We consider the same model as in the previous section, but we replace the $a \bar\Psi\gamma_5\Psi$ coupling with a mixed Yukawa coupling of the form $a \bar u P
_L\Psi$. We also add a mass mixing term for the same operator. The model is defined by 
\begin{equation}\label{eq:fermionschanneldef}
    \mathcal{L}\supset -iy^{\alpha\beta}_D a \bar q _{D}^\alpha \gamma_5 q_{D}^\beta -\left[(i y_\Psi a+\mu)\bar u^i P_L\Psi^i+\mathrm{h.c.}\right]- \hat M_\Psi \bar \Psi^i \Psi^i\,.
\end{equation}
As in \cref{sec:tchannel}, we assume $\Psi$ to be in a triplet of the SM flavor group with index $i$, such that the terms proportional to $\bar u^i P_L\Psi^i$ do not contribute additional flavor spurions. The coupling $y_D$ does carry dark sector flavor indices $\alpha,\beta$, which may break the dark flavor group as discussed in \cref{sec:model}.
For simplicity, we assume that $CP$ is not violated in the dark sector, as it tends to contribute at one loop to $CP$-violating four-fermion operators in the SM.
Since $a$ is $CP$-odd, this means that the values of $\rinv$ are restricted to \cref{eq:selectC}.
To lighten the notation, we will suppress the flavor indices going forward, and carry out the calculation for the $u$-quark and its corresponding $\Psi$ field. The expressions for the $c$- and $t$-quarks can be obtained by substitution.

The mass terms for the $(u,\Psi)$ fermions are 
\begin{align}
\mathcal{L}\supset\; &  -\begin{pmatrix}\bar u\\\bar\Psi\end{pmatrix}^\tp\mathcal{M}P_R
  \begin{pmatrix}u\\ \Psi\end{pmatrix}+\text{h.c.}\,, 
\end{align}
with 
\begin{equation}
\mathcal{M}=\begin{pmatrix}\hat m_u & 0\\ \mu & \hat M_\Psi\end{pmatrix},
\end{equation}
with $\hat m_u \equiv y_u v_H/\sqrt{2}$.
Next, we move to the mass basis by rotating
$(u_L,\Psi_L)^\tp\to R(\theta_L)(u_L,\Psi_L)^\tp$ and
$(u_R,\Psi_R)^\tp\to R(\theta_R)(u_R,\Psi_R)^\tp$, where
$R(\theta)$ is a rotation matrix. In the remainder of this section, $u$ and
$\Psi$ denote the mass eigenstates, with masses $m_u$ and $M_\Psi$. 
The mixing angles satisfy
\begin{equation}\label{eq:DiracAngles}
  \tan2\theta_L=\frac{2\hat m_u\mu}{\mu^2+\hat M_\Psi^2-\hat m_u^{2}}\qquad\text{and}\qquad
  \tan2\theta_R=\frac{2\mu\hat M_\Psi}{\hat M_\Psi^2-\mu^2-\hat m_u^{2}}\,,
\end{equation}
so that
\begin{align}
\frac{\tan\theta_L}{\tan\theta_R}=\frac{m_u}{M_\Psi}\ll 1\,.
\end{align}
Once in the mass basis, we perform a field redefinition on the $u$ to write the interactions as
\begin{equation}\label{eq:fermionschannelMassbasis}
    \mathcal{L}\supset -iy_D a \,\bar q _D \gamma_5 q_D - \frac{1}{2}\frac{\kappa_u}{M_\Psi}\partial^\mu a  \bar u \gamma_\mu\gamma_5 u\,,
\end{equation}
where $\kappa_u \equiv y_\Psi \cos\theta_L \sin\theta_R  \simeq y_\Psi \mu/M_\Psi$.
Matching this onto the dark sector chiral Lagrangian yields
\begin{subequations}
\begin{align}
    C_{\pi ff} &= -\frac{y_\Psi \cos\theta_L \sin\theta_R}{M_\Psi}\frac{2B f^2_{\pi_D}\mathrm{Tr}(y_DT^a)}{m_a^2}\label{eq:schanfermionCpiff}\\[4pt]
    C_{\pi GG} &\simeq C_{\pi ff} \frac{m_{\pi_D}^2}{4 M_\Psi^2}\,,
\end{align}
\end{subequations}
where the value for $C_{\pi GG}$ is generated at one loop and is very suppressed. This portal then also has a $c\tau\sim m_{\pi_D}^{-5}$ power law.
One can see the latter result by bringing $a$ into $\mathcal{M}$ and observing that $\partial_a \log\det \mathcal{M}(a)=0$. In other words, the contributions from the quarks and $\Psi$ fields to the coefficient of the $\tilde G G$ operator cancel. \cref{eq:schanfermionCpiff} is flavor universal, up to a subleading quark mass dependence through the mixing angles (see \cref{eq:DiracAngles}).

We bound the values of $M_\Psi$, $y_\Psi$, and $y_D$ as in \cref{sec: Effective gluon coupling}. It thus remains for us to estimate the maximal allowed value of the combination $\cos\theta_L \sin\theta_R\simeq \mu /M_\Psi$. To understand whether this is compatible with experiment, we consider the effects of the mixing of the $\Psi$ with the SM quarks on already well-measured quantities. In particular, this mixing generates corrections to the SM $h$, $W$, and $Z$ couplings to the quarks of the form
\begin{align}
  \mathcal{L}\supset\;&-\cos^2\theta_L\,\frac{m_u}{v_H}\,h\,\bar uu
  -\frac{g}{\sqrt2}\cos\theta_L\Big[W^+_\mu\,
  \bar u\gamma^\mu P_Ld+\text{h.c.}\Big]
  \nonumber\\[4pt]
  & -\frac{g}{c_W}Z_\mu\,\left[ \frac{1}{2}\cos^2\theta_L \bar u\gamma^\mu P_L u -\frac{2}{3}\sin^2\theta_W \bar u  \gamma^\mu u \right]\,,
\end{align}
where $\theta_W$ is the Weinberg angle.
The deviations in the measurements of the SM couplings are independent of $\theta_R$ and are all suppressed by various powers of $\sin\theta_L$. The most stringent bound among these electroweak precision constraints is from the contribution of the $\Psi$ associated with the top quark to the electroweak $T$ parameter~\cite{Lavoura:1992np,Aguilar-Saavedra:2013qpa}
\begin{equation}
    \Delta T \simeq T_{t} \left[\sin^2\theta_L\left(2\log\left(\frac{M_\Psi^2}{m_t^2}\right)-2\right)+\sin^4\theta_L \frac{M_\Psi^2}{m_t^2}\right] \,,
\end{equation}
where $T_t\equiv\frac{N_{\rm QCD}m_t^2}{16\pi s_W^2c_W^2m_Z^2}\simeq1.20$ is the contribution of the SM top quark. With the experimental bound given by the $T$-only fit $\Delta T\lesssim 0.047$~\cite{Fischer:2026bka}, we find $\sin\theta_L\lesssim 0.068$. This in turn implies $\cos\theta_L \sin\theta_R\lesssim 0.62$. 

\begin{figure}
    \centering
    \includegraphics[width=1\linewidth]{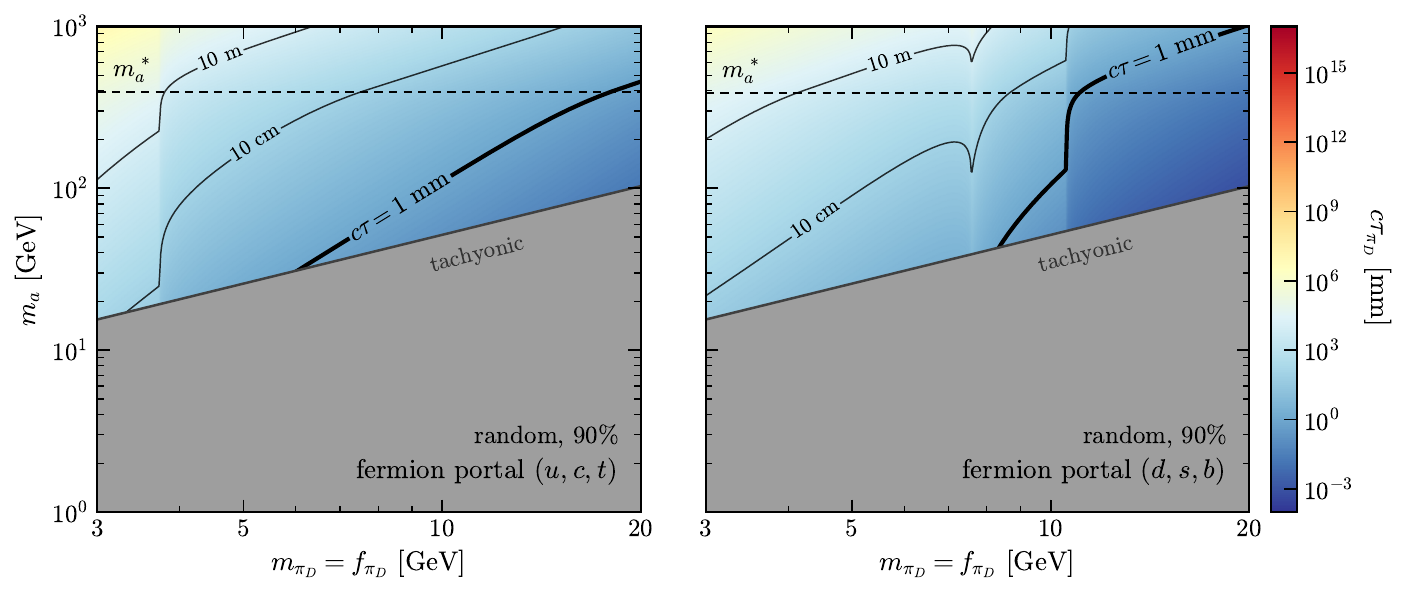}
    \caption{Contour plots of the lifetime of pions in the $m_{\pi_D}$--$m_a$ plane for the fermion portal with $N_f=2$ and $N_c=3$. As in the previous section, the plotted lifetime is the $90\%$ value of the lifetime of the longest-lived pion in our ensemble. As before, above the dashed line $y_\Psi$ is bounded by the Landau pole and not by $m_a$. The dip at $7.5\,\rm GeV$ is an artifact of using a perturbative computation in this region.}
    \label{fig:ctau_ALP_fermions}
\end{figure}

For this model, we repeat the procedure in the previous section and compute the values of $y_\Psi$ and $y_D$ for which the model has a Landau pole above the Planck mass. Exactly as before, this sets a limit on the 90$\%$ value of the lifetime of the longest-lived pion. The results for the lifetime of the pions are shown in \cref{fig:ctau_ALP_fermions}, where the minimum mass is $m_{\pi_D}\gtrsim 6\, \rm GeV$ when the decay to $c\bar{c}$ is allowed.

Finally, we note that our earlier field redefinition also introduces the operator
\begin{align}
  \mathcal{L}\supset\;
  -\frac{g}{\sqrt2}\cos\theta_L\Big[\frac{i\kappa_u }{2M_\Psi} a W^+_\mu\,
  \bar u\gamma^\mu P_Ld+\text{h.c.}\Big].
\end{align}
This allows for an interesting production mode of an $a$-initiated shower in association with a $W$ boson, which can be useful as a trigger. We leave such an exploration for future work. The other main production mechanism will be gluon fusion from light quark, as a $G\tilde{G}$ operator from the light quarks is contained inside $C_{\pi ff}$. We expect the production cross section for this channel to be similar to that of the previous section.

\section{Vector Mediators}
\label{sec:vectormediators}

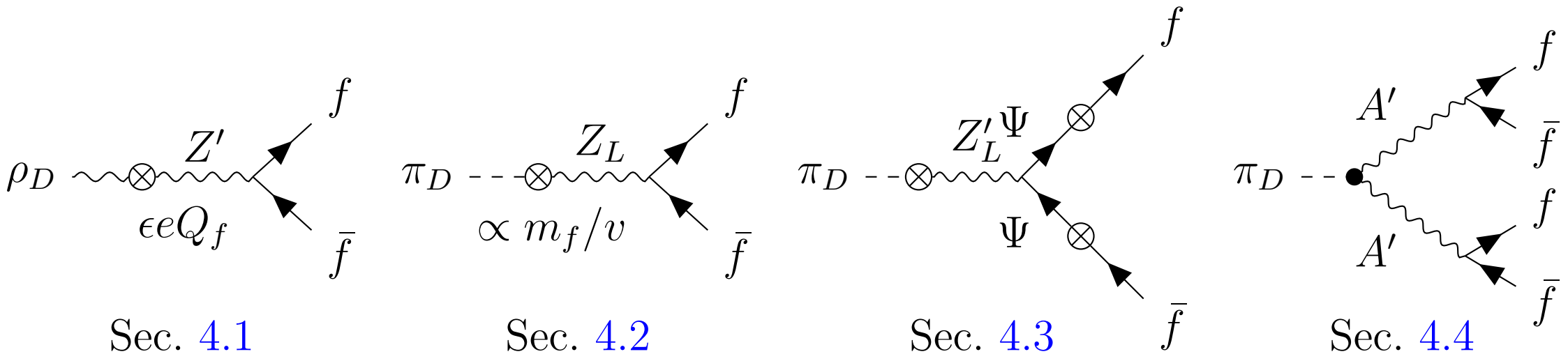
\begin{figure}[h]
\centering

\tikzset{
  mixing/.style={draw, circle, fill=white, inner sep=0pt, minimum size=7pt,
    path picture={\draw (path picture bounding box.south west) -- (path picture bounding box.north east)
                        (path picture bounding box.north west) -- (path picture bounding box.south east);}},
  dark/.style={black},
}

\begin{tikzpicture}[baseline=(m.base), scale=0.75]
\begin{feynman}
  \vertex (i) at (0,0) {\(\rho_D\)};
  \vertex[mixing] (m) at (1.4,0) {};
  \vertex (v) at (2.8,0);
  \vertex (f1) at (3.9, 1.0) {\(f\)};
  \vertex (f2) at (3.9,-1.0) {\(\bar f\)};
  \diagram*{
    (i) -- [photon, dark] (m) -- [photon, edge label=\(Z'\)] (v),
    (f2) -- [fermion] (v) -- [fermion] (f1),
  };
\end{feynman}
\node[anchor=north east, xshift=-2pt, yshift=-4pt] at (v) {\(\epsilon e Q_f\)};
\node at (1.9,-2.0) {\cref{sec:kineticMixing}};
\end{tikzpicture}
\hfill
\begin{tikzpicture}[baseline=(m.base), scale=0.75]
\begin{feynman}
  \vertex (i) at (0,0) {\(\pi_D\)};
  \vertex[mixing] (m) at (1.4,0) {};
  \vertex (v) at (2.8,0);
  \vertex (f1) at (3.9, 1.0) {\(f\)};
  \vertex (f2) at (3.9,-1.0) {\(\bar f\)};
  \diagram*{
    (i) -- [scalar, dashed, dark] (m) -- [photon, edge label=\(Z_L\)] (v),
    (f2) -- [fermion] (v) -- [fermion] (f1),
  };
\end{feynman}
\node[anchor=north east, xshift=-2pt, yshift=-4pt] at (v) {\(\propto m_f/v\)};
\node at (1.9,-2.0) {\cref{sec:massMixing}};
\end{tikzpicture}
\hfill
\begin{tikzpicture}[baseline=(m.base), scale=0.75]
\begin{feynman}
  \vertex (i) at (0,0) {\(\pi_D\)};
  \vertex[mixing] (m) at (1.2,0) {};
  \vertex (v) at (2.5,0);
  \vertex[mixing] (x1) at (3.25, 0.75) {};
  \vertex[mixing] (x2) at (3.25,-0.75) {};
  \vertex (f1) at (4.4, 1.9) {\(f\)};
  \vertex (f2) at (4.4,-1.9) {\(\bar f\)};
  \diagram*{
    (i) -- [scalar, dashed, dark] (m) -- [photon, dark, edge label=\textcolor{black}{\(Z'_L\)}] (v),
    (v) -- [fermion, edge label=\(\Psi\)] (x1) -- [fermion] (f1),
    (f2) -- [fermion] (x2) -- [fermion, edge label=\(\Psi\)] (v),
  };
\end{feynman}
\node at (2.0,-2.0) {\cref{sec:effectiveZp}};
\end{tikzpicture}
\hfill
\begin{tikzpicture}[baseline=(c.base), scale=0.75]
\begin{feynman}
  \vertex (i) at (0,0) {\(\pi_D\)};
  \vertex[dot] (c) at (1.2,0) {};
  \vertex (va) at (2.6, 1.0);
  \vertex (vb) at (2.6,-1.0);
  \vertex (a1) at (3.6, 1.6) {\(f\)};
  \vertex (a2) at (3.6, 0.4) {\(\bar f\)};
  \vertex (b1) at (3.6,-0.4) {\(f\)};
  \vertex (b2) at (3.6,-1.6) {\(\bar f\)};
  \diagram*{
    (i) -- [scalar, dashed, dark] (c),
    (c) -- [photon, edge label=\(A'\)] (va),
    (c) -- [photon, edge label'=\(A'\)] (vb),
    (a2) -- [fermion] (va) -- [fermion] (a1),
    (b2) -- [fermion] (vb) -- [fermion] (b1),
  };
\end{feynman}
\node at (1.8,-2.0) {\cref{sec:anomaly}};
\end{tikzpicture}
\caption{Overview of the vector mediator models considered.}
\label{fig:dark_meson_portals}
\end{figure}

In this section, we consider a number of vector mediator models that are free of gauge anomalies and do not introduce any new SM flavor breaking.
A priori, the simplest vector portal relies on kinetic mixing with the SM photon. 
This portal, however, does not facilitate mixing between the $\pi_D$ and the SM vector degrees of freedom, leaving it stable. This is discussed in \cref{sec:kineticMixing}.
On the other hand, the dark pion can mix with the longitudinal mode of a massive vector boson, in analogy with charged pion decay in the SM. However, that mixing is not always sufficient to facilitate tree-level dark pion decay. 
We can reinstate the $\pi_D$ decays by allowing for a mass mixing term between the $Z'$ and the SM $Z$ (\cref{sec:massMixing}) or between a set of heavy fermions and the SM fermions (\cref{sec:effectiveZp}). The phenomenology of these models is similar to that of the models in \cref{sec:scalarmediators}. Finally, the $\pi_D$ could decay to a pair of light dark photons through a dark sector anomaly. The dark photons in turn can decay to the SM fermions, as discussed in \cref{sec:anomaly}. This model allows for prompt decays for almost arbitrarily low $m_{\pi_D}$ and predicts lepton-rich semi-visible jets, providing an additional experimental handle~\cite{Cazzaniga:2022hxl}. These four decay portals are summarized schematically in \cref{fig:dark_meson_portals}. 

As a point of notation, we will use ``$Z'$'' to mean a vector mediator that is heavy compared to the $\pi_D$. In \cref{sec:anomaly}, we consider a vector mediator that is lighter than the $\pi_D$. To clearly distinguish both cases, we will refer to this particle with ``$A'$''.

\subsection{Kinetic Mixing}
\label{sec:kineticMixing}

The simplest incarnation of a gauged U(1)$'$ portal introduces a dark photon that couples to the SM strictly through kinetic mixing with hypercharge~\cite{Holdom:1985ag}. This portal can lead to prompt decays of the $\rho_D$, but the $\pi_D$ is very long-lived~\cite{Berlin:2018tvf}. Intuitively, this is because the kinetic mixing operator $\epsilon F^{\mu\nu}F'_{\mu\nu}$ only depends on the transverse modes of the vector bosons, while the $\pi_D$ can only decay through the longitudinal mode of the dark photon. The $\rho_D$ can, however, decay to SM fermions, but this branching ratio is only expected to be relevant if its decay to a pair of $\pi_D$ is kinematically closed. Such $\rho_D$ decays would necessarily include leptonic modes and can be fairly prompt~\cite{Knapen:2021eip}. We focus on the regime with $2m_{\pi_D}< m_{\rho_D}$ in this work, however, and we therefore do not consider this portal further.

\subsection{Mass Mixing}
\label{sec:massMixing}

The next logical generalization is to allow for mass mixing between the $Z'$ and the SM $Z$, as this allows one to mix the longitudinal modes of both bosons.
The minimal example of this sort was worked out in detail by Cheng et al.~\cite{Cheng:2024hvq} and involves adding two additional Higgs fields: one field $\Phi$ that only breaks the U(1)$'$ associated with the $Z'$, and a second field $H'$ that breaks both the U(1)$'$ and the SM electroweak symmetry. The presence of the additional $H'$ field also allows one to charge the SM fermions directly under the U(1)$'$, while maintaining gauge-invariant Yukawa couplings. 
This is in contrast to the setup featured in the first Hidden Valley paper by Strassler \& Zurek~\cite{Strassler:2006im}, where the SM Higgs is charged under U(1)$'$.
As we show in \cref{sec: Appendix pi-Z' mixing},
the $\pi_D$ decays to SM fermions at tree level
only if SM fermions couple to a physical Goldstone mode that mixes with the $\pi_D$. 
This implies that the $\pi_D$ decay rate vanishes at tree level in the model presented in Ref.~\cite{Strassler:2006im}, making it a less suitable benchmark for our discussion. In this section, we therefore review and comment on the model of Cheng et al.~\cite{Cheng:2024hvq}, which straightforwardly satisfies the aforementioned criterion. Electroweak portals to confining sectors have been studied in one-light-flavor and multi-pion realizations~\cite{Cheng:2019yai,Cheng:2021kjg}, with complementary high- and low-energy probes~\cite{Cheng:2024aco}. These provide context for the specific mass-mixing model reviewed below.

The necessary ingredients are as follows:
\begin{enumerate}
    \item The dark quarks have chiral couplings to the $Z'$.
    \item A dark Higgs $\Phi$ with vev $v_\Phi$ that is neutral under the SM and gives mass to the dark quarks and $Z'$.
    \item A mediator Higgs $H'$ with vev $v'_H$ that has the same SM quantum numbers as the SM Higgs, in addition to the same charge under U(1)$'$ as $\Phi$ ($Q_{H'}=Q_{\Phi}$). 
    \item The Lagrangian contains an operator of the form $\Phi^\dagger H^\dagger H'$, which breaks a number of unwanted global symmetries.
\end{enumerate}
The presence of the $H'$ connects the Goldstone manifolds of the SM electroweak gauge symmetry and the dark U(1)$'$, and thus facilitates the mass mixing between the $Z$ and $Z'$.
In addition to the $\pi_D$ themselves, there are three more neutral pseudoscalar modes, one from each of the $H$, $H'$, and $\Phi$ fields. 
Two linear combinations form the longitudinal modes of the $Z$ and $Z'$ in the unitary gauge. The remaining two are the physical $\pi_D$ and an additional heavy pseudoscalar. 
In addition, there must be an electrically charged scalar in the spectrum. We assume that these additional fields are too heavy to impact the phenomenology.

\begin{figure}
    \centering
    \includegraphics[width=0.8\linewidth]{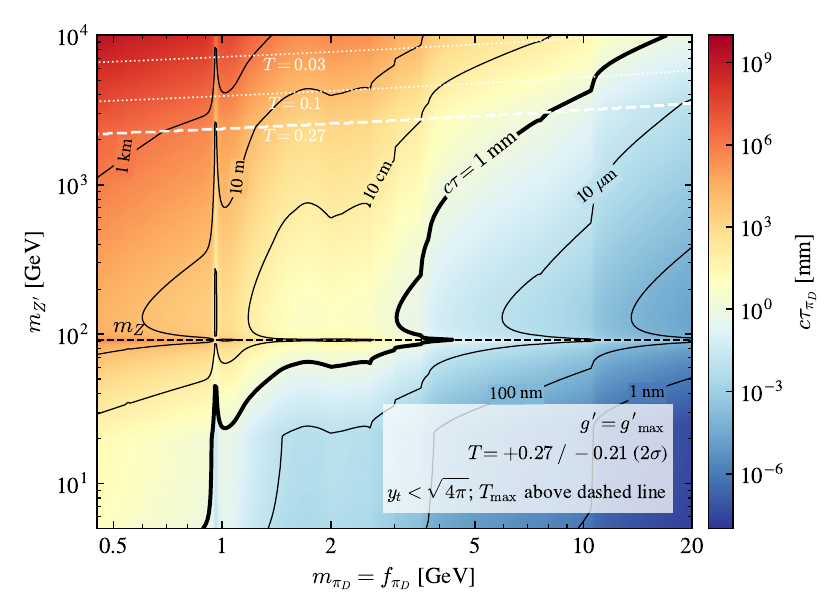}
    
    \caption{Contour plot of the minimum allowed decay length of the $\pi_D$ in the $m_{\pi_D}$ vs.~$m_{Z'}$ plane, assuming $m_{\pi_D}=f_{\pi_D}$. To minimize the allowed decay length, the $T$ parameter is fixed to its $\pm 2 \sigma$ values of the $S$--$T$ fit, $-0.21$ and $0.27$, below and above $m_{Z'}=m_Z$, respectively, corresponding to $\Delta m_Z=m_Z^{\rm SM}-m_Z=(-75, +96)\,\mathrm{MeV}$. For every value of $m_{Z'}$, we take the maximum value of $g'(m_{\pi_D})$ that allows us to place the Landau pole above $10\, \rm TeV$.  The bounds due to perturbativity of the top Yukawa and $g'$ are saturated above the white dashed line, while the $T$ parameter bound is saturated below it. \label{fig: Constraints on Ennio's model}}
\end{figure}

To find the decay rate of the $\pi_D$, one must calculate its overlap with the Goldstone mode of $H$, which is the only scalar that couples directly to the SM fermions. This was done in Ref.~\cite{Cheng:2024hvq}. Here, we briefly illustrate the argument for the case of $N_f=2$ and the assumption that the relevant pion mode is fully aligned with $\pi_D^3$.
The various Goldstone modes are the $\pi_D^3$ of dark chiral symmetry breaking and the $\varphi_H$, $\varphi'_H$, and $\varphi_\Phi$ of the three Higgs fields defined via
\begin{subequations}
\begin{align}
    H^0 &= \frac{1}{\sqrt{2}}(v_H + h+i\varphi_H)\\[3pt]
    H'^0 &= \frac{1}{\sqrt{2}}(v'_H + h'+i\varphi'_H)\\[3pt]
    \Phi &= \frac{1}{\sqrt{2}}(v_\Phi + h_\Phi+i\varphi_\Phi)\,,
\end{align}
\end{subequations}
with $H^0$ and $H'^0$ the neutral components of these electroweak doublets.
We find the light physical mode is 
\begin{subequations}
\begin{align}
\hspace{-8pt}\pi_D&=A\bigg[\frac{v_H^2 v_H'^2+\big(v_H^2+ v_H'^2\big) v_\Phi^2}{f_{\pi_D}}\,\pi^3_D+\big( v_H^2+ v_H'^2\big) v_\Phi \,\varphi_\Phi+ v_H^2 v_H'\,\varphi'_H- v_H v_H'^2\,\varphi_H\bigg]\label{eq:massmixgoldstone}\\[4pt]
\hspace{-8pt}A&\equiv f_{\pi_D}/\sqrt{\big[ v_H^2 v_H'^2+\big( v_H^2+ v_H'^2\big) v_\Phi^2\big]\big[ v_H^2 v_H'^2+\big( v_H^2+ v_H'^2\big)\big( v_\Phi^2+ f_{\pi_D}^2\big)\big]}\,.
\end{align}
\end{subequations}
Since only $H$ has Yukawa couplings, the SM fermions couple to the $CP$-odd sector only through
\begin{equation}
\mathcal L\supset i\,(2T^3_f)\,\frac{m_f}{v_H}\,\varphi_H\,\bar f\gamma_5 f\,,
\end{equation}
where $T_f^3$ is the SM isospin operator.
The $\pi_D$ inherits this coupling through its $\varphi_H$ component in \cref{eq:massmixgoldstone}. Matching onto the effective operator in \cref{eq:effoperators} gives
\begin{equation}
        C_{\pi f f}\simeq(2T^3_f)\frac{f_{\pi_D}^2}{v_H^2v_\Phi^2}\left[\frac{1}{v_\Phi^2}+\frac{1}{v_H^2}+\frac{1}{v'^2_H}\right]^{-1}\,,
\end{equation}
in the $f_{\pi_D} \ll v_\Phi$ limit. This implies a $c\tau\sim m_{\pi_D}^{-3}$ power law. For an arbitrary dark pion sector, this generalizes to 
\begin{equation}
        C_{\pi f f}\simeq(2T^3_f)\frac{2\mathrm{Tr}[T^a Q_{q_D}]}{Q_{H'}}\frac{f_{\pi_D}^2}{v_H^2v_\Phi^2}\left[\frac{1}{v_\Phi^2}+\frac{1}{v_H^2}+\frac{1}{v'^2_H}\right]^{-1}\,,
\end{equation}
where $Q_{q_D}$ is the axial U(1)$'$ charge matrix of the $q_D$.
This in turn yields the contours of the proper decay length in \cref{fig: Constraints on Ennio's model}. 
The $Z$--$Z'$ mixing has the additional effect of shifting the SM $Z$ mass relative to the $W$ mass, and is thus constrained by electroweak precision tests~\cite{Cheng:2024hvq}. In addition, $v_H$ is bounded from below by requiring that the top Yukawa coupling remains perturbative. 

The regime with prompt GeV-scale dark pion decays requires the $Z'$ mass $m_{Z'}$ to be $\mathcal{O}(10)$\,GeV. With this mass bound, a $Z'$-initiated semi-visible jet would be too soft to qualify as a jet, unless a large amount of initial-state radiation is present.
The separation of scales between $m_{Z'}$ and $\Lambda_D$ would also be too small for a true dark shower, so some alternative production mechanism would be required.
Alternatively, we may raise $m_{Z'}$ to several hundred GeV, at which point it is a viable production portal. For the $\pi_D$ to decay promptly, the model predicts $m_{\pi_D}\gtrsim 3.5$ GeV.
The phenomenology is qualitatively similar to that of the models discussed in \cref{sec:scalarmediators}, in the sense that the branching ratios to the SM fermions are hierarchical in mass. The main difference here is that leptons also participate, thus allowing for $\tau$s inside the semi-visible jet.

\subsection{Effective \texorpdfstring{$Z'$}{Z'}}
\label{sec:effectiveZp}

As we have seen, the mass mixing with the SM $Z$ generates semi-visible jets with a substantial $\tau$ content. If one is to consider purely hadronic semi-visible jets, a leptophobic $Z'$ needs to be constructed. When resonantly produced, such a heavy leptophobic $Z'$ is also a canonical production mediator for semi-visible jet phenomenology~\cite{Cohen:2015toa, Bernreuther:2019pfb, Cohen:2020afv, Kar:2020bws, Liu:2024rbe, Buckley:2025hty} and some experimental searches~\cite{CMS:2021dzg, ATLAS:2025kuz}. The requirement of gauge anomaly cancellation imposes strong constraints on UV models where the quarks couple directly to the $Z'$ while the leptons do not, as further explained in \cref{sec:leptophobic}. An alternative mechanism for generating couplings of the SM quarks to a heavy $Z'$ is to induce them via higher-dimensional operators that themselves arise from integrating out heavy vector-like quarks $\Psi$ with mass $M_\Psi$. Those $\Psi$ fields are themselves charged under the new U(1)$'$ gauge group but mix with the SM quarks. This is the ``effective $Z'$'' model of Ref.~\cite{Fox:2011qd}. 

The U(1)$'$ is spontaneously broken by the vev $v_\Phi$ of an SM-singlet complex scalar $\Phi$ with U(1)$'$ charge $Q_\Phi=2$, which we write as $\Phi=(v_\Phi+h_\Phi+i\varphi)/\sqrt2$ in the broken phase, as in \cref{sec: Appendix pi-Z' mixing}. The Goldstone mode $\varphi$ instead plays the same role as the pseudoscalar $a$ in \cref{sec:schannelfermion}, in that it couples both to the dark quarks and, through the mixing of $\Psi$ with the SM quarks, to the SM sector. The crucial difference is that $\varphi$ is the Goldstone mode of a gauged symmetry, so its mixing with the dark pion is fixed by the gauge structure rather than by a mass matrix. 
To allow the dark pion to decay through the longitudinal mode of the $Z'$, the U(1)$'$ symmetry also has to be broken by the chiral condensate in the dark sector, i.e.~the charge assignments of the dark quarks must be chiral. 
We take $N_f=2$ as a concrete example here, with the anomaly-free charge assignment $Q_L=q_+\tau^3$ and $Q_R=-q_-\tau^3$ of \cref{sec: Appendix pi-Z' mixing}. Analogous to \cref{sec:schannelfermion}, we further assume interaction terms of the form
\begin{equation}
    \mathcal{L}\supset - y_{D}^{11} \Phi\s \bar q_{D}^1P_Lq_{D}^1- y_{D}^{22} \Phi^\dagger\s \bar q_{D}^2P_Lq_{D}^2
    -  y_\Psi\, \Phi\, \bar \Psi^i P_R u^i
    + \text{h.c.} \,,
\label{eq:fermion mixing with pseudo from complex scalar}
\end{equation}
where we made the dark flavor indices explicit.    Gauge invariance of the dark Yukawa couplings then requires $q_++q_-=-Q_\Phi=-2$. 
Note that the dark quark masses are generated by the same vev, $m_q=y_D v_\Phi/\sqrt2$, so that we need $y_D\sim10^{-4}$ for $v_\Phi\sim$\,TeV. Unlike in \cref{sec: Effective gluon coupling,sec:schannelfermion}, $y_D$ does not control the mixing of the dark pion with $\varphi$. Instead, it only enters through the dark quark masses, and hence through $m_{\pi_D}$.

Expanding the kinetic terms of $\Phi$ and of the chiral Lagrangian (see \cref{eq:Zpmix}), the combination of Goldstone bosons that is eaten by the $Z'$ is determined by
\begin{equation}\label{eq:pregaugefixing}
    \mathcal{L}\supset 2g'\, Z'^\mu\big(v_\Phi\, \partial_\mu \varphi-f_{\pi_D}\,\partial_\mu \pi^3_D\big)\,,
\end{equation}
and the $Z'$ mass is $m_{Z'}^2=4g'^2\big(v_\Phi^2+f_{\pi_D}^2\big)$. Gauge fixing can remove \cref{eq:pregaugefixing}, leaving the orthogonal linear combination as the single physical pseudoscalar degree of freedom besides the two off-diagonal pions. We denote this physical decaying dark pion by
\begin{equation}
    \pi_D^{\text{ph}} = \frac{v_\Phi \,\pi^3_D + f_{\pi_D}\, \varphi}{\sqrt{v_\Phi^2 + f_{\pi_D}^2}}\,,
    \label{eq:piph}
\end{equation}
which couples to the SM quarks only through its $\varphi$ component. This model can thus be viewed as analogous to the model we studied in \cref{sec:schannelfermion}, with $\varphi$ in place of $a$. 

To obtain the coupling of $\pi_D^\text{ph}$ to the SM quarks, we integrate out $\Psi$ at tree level, following Ref.~\cite{Fox:2011qd}. In the broken phase, the Yukawa coupling in \cref{eq:fermion mixing with pseudo from complex scalar} induces a mass mixing $\mu\equiv y_\Psi v_\Phi/\sqrt2$ between $\Psi$ and the right-handed up quarks. This is the same mass mixing as in \cref{sec:schannelfermion}, and after canonically normalizing the fields, the result is conveniently expressed in terms of the right-handed mixing angle, $\sin^2\theta_R=\mu^2/(\hat M_\Psi^2+\mu^2)$. The $Z'$ thereby acquires an effective coupling $2g'\sin^2\theta_R$ to the right-handed up-type quarks. Using \cref{eq:piph}, the effective coupling of the physical dark pion to SM quarks is
\begin{align}
    \mathcal{L} &\supset -\frac{\sin^2\theta_R}{v_\Phi}\, \frac{f_{\pi_D}}{\sqrt{v_\Phi^2 + f_{\pi_D}^2}} \; \partial_\mu\pi_D^{\text{ph}}\,
        \bar u^{i} \gamma^\mu P_Ru^{i} \notag \\
    &\simeq
    -\frac{y_\Psi^2}{2M_\Psi^2}\, f_{\pi_D} \; \partial_\mu \pi_D^{\text{ph}}\,
        \bar u^{i} \gamma^\mu P_Ru^{i}\,,
    \label{eq:effZpcoupling}
\end{align}
where, in the second line, we assumed $\mu\ll M_\Psi$ and $v_\Phi\gg f_{\pi_D}$.
Dropping the vector component of the quark current, which vanishes upon integration by parts, and matching onto \cref{eq:effoperators} yields
\begin{subequations}
\begin{align}
    C_{\pi ff} &= -\sin^2\theta_R\,\frac{f_{\pi_D}^2}{v_\Phi\sqrt{v_\Phi^2+f_{\pi_D}^2}}
    \;\simeq\; -\frac{y_\Psi^2}{2}\,\frac{f_{\pi_D}^2}{M_\Psi^2}
    \;\simeq\; -\frac{4g'^2\sin^2\theta_R\, f_{\pi_D}^2}{m_{Z'}^2}\,,
    \label{eq:effZpCpiff}\\
    C_{\pi GG} &= 0\,,
\end{align}
\end{subequations}
giving another $c\tau\sim m_{\pi_D}^{-3}$ power law.
The last form of \cref{eq:effZpCpiff} is simply the na\"ive estimate from $Z'$ exchange, which ties the lifetime of the dark pion directly to the couplings that control $Z'$ production. As in the $t$-channel model, only the up-type quarks couple. We emphasize again that $C_{\pi ff}$ also induces the decay to gluons via \cref{eq:fermionDivergence}.

We bound the mixing as in \cref{sec:schannelfermion}. Since $y_\Psi$ is flavor universal, the top partner again sets the strongest constraint, and the bound on the $T$ parameter implies $\sin\theta_R\lesssim0.62$ for $M_\Psi=2$\,TeV. Requiring that $y_\Psi$ does not run into a Landau pole below 10\,TeV gives $y_\Psi\lesssim2.3$ at one loop, and the same requirement on the U(1)$'$ coupling gives $g'\lesssim0.9$ at $M_\Psi$ for $q_\pm=-1$ and $N_c=3$. The decay rate is maximized for small mixing, where \cref{eq:effZpCpiff} is independent of $v_\Phi$ and is bounded by
\begin{equation}
    |C_{\pi ff}|\lesssim \frac{y_\Psi^2}{2}\left(\frac{f_{\pi_D}}{M_\Psi}\right)^2\simeq 6.0\times10^{-6}\left(\frac{f_{\pi_D}}{3\,\text{GeV}}\right)^2\left(\frac{y_\Psi}{2.3}\right)^2\left(\frac{2\,\text{TeV}}{M_\Psi}\right)^2 .
\end{equation}
 Above the open-charm threshold, this comfortably exceeds the $C_{\pi ff}\gtrsim4\times10^{-6}$ needed for prompt decays, while below the threshold, the decay proceeds only through gluons and the required $C_{\pi ff}$ is several times larger (see \cref{fig: dark pion decay rate Wilson coeff fixed}). If we further assume $f_{\pi_D}\sim m_{\pi_D}$, we find
\begin{equation}
    m_{\pi_D}\gtrsim 2m_D\simeq 4\,\text{GeV}
\end{equation}
as the condition for a promptly decaying $\pi_D$. In terms of the $Z'$ parameters, this condition reads
\begin{equation}
    \sin^2\theta_R\gtrsim 0.077\left(\frac{m_{Z'}}{1\,\text{TeV}}\right)^2\left(\frac{4\,\text{GeV}}{f_{\pi_D}}\right)^2\left(\frac{0.9}{g'}\right)^2,
\end{equation}
and since $\sin^2\theta_R\lesssim0.38$, prompt decays require $m_{Z'}\lesssim2$\,TeV for $f_{\pi_D}\simeq 4$\,GeV.

The $Z'$ is produced through its coupling $2g'\sin^2\theta_R$ to the right-handed up and charm quarks only, which reduces the cross section by roughly a factor of three relative to the universal vector coupling usually assumed in dijet searches. Its partial widths to the up-type quarks and to the dark quarks are
\begin{subequations}
\begin{align}
    \Gamma(Z'\to q\bar q)&=\frac{3g'^2\sin^4\theta_R\,m_{Z'}}{2\pi}\\[3pt]
    \Gamma(Z'\to q_D\bar q_D)&=\frac{N_c\,g'^2(q_+^2+q_-^2)\,m_{Z'}}{12\pi}\,,
\end{align}
\end{subequations}
respectively. Because the coupling to quarks is suppressed by $\sin^2\theta_R$, the $Z'$ decays dominantly to the dark sector. Taking $N_c=3$, we find that $\mathrm{Br}(Z'\to q_D\bar q_D)$ ranges from $0.69$ at the bound on the $T$ parameter to $0.97$ for $\sin^2\theta_R=0.1$.  The QCD dijet resonance rate is therefore suppressed automatically.
We note that the leptophobia of this model is only approximate. Since $\Psi$ carries both hypercharge and U(1)$'$ charge, it generates kinetic mixing between U(1)$'$ and U(1)$_Y$ at one loop. This induces a small branching ratio of the $Z'$ to leptons, but it does not add leptonic decays of the dark pion, as explained in \cref{sec:kineticMixing}. Finally, we have taken the dark quark charges to be purely axial, $q_+=q_-$. A vector-like component of these charges would further enhance the branching ratio of the $Z'$ to the dark sector relative to dijets, at the cost of a faster running of the U(1)$'$ coupling and a broader $Z'$.

For our application, this approach has three main differences with respect to the version of the model explored in the previous sections:
\begin{enumerate}
    \item The mixing of the dark pion with $\varphi$ is kinetic rather than mass mixing. In \cref{sec:schannelfermion}, the $a$--$\pi_D$ mixing arises from the mass matrix and is suppressed by $m_{\pi_D}^2/m_a^2$, vanishing in the chiral limit. Here, it arises because $\varphi$ and $\pi^3_D$ are both partially eaten by the $Z'$, with mixing angle $f_{\pi_D}/v_\Phi$, which is independent of the dark quark masses.
    \item There is no U(1)$'$--SU(3)$_c^2$ gauge anomaly, so the pure gluon portal of \cref{sec: Effective gluon coupling} cannot be generated, and $C_{\pi GG}=0$.
    
    \item It provides a production mechanism for the dark sector via $q\bar q\to Z'$, with coupling $2g'\sin^2\theta_R$ to quarks, although gluon fusion is not present.
\end{enumerate}
Together, these imply that one can have a leptophobic $Z'$ mediator with a built-in production mechanism and prompt dark pions with masses near those of the ALP portals above. The additional complexity cost is a dark Higgs and a gauged U(1)$'$ under which the dark quarks must be chirally charged.

\begin{figure}
    \centering
    \includegraphics[width=0.7\linewidth]{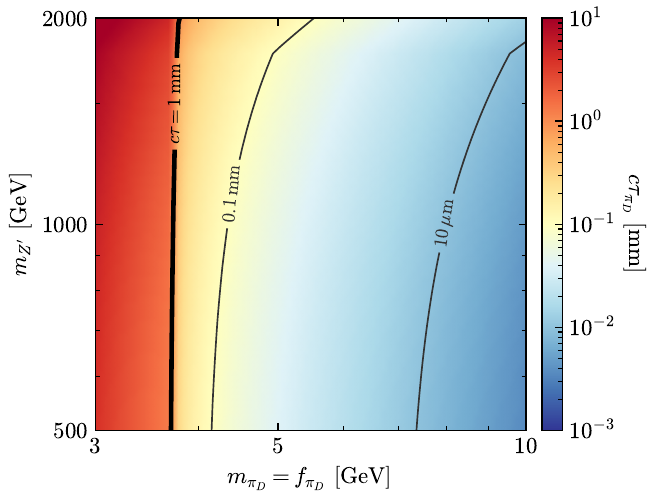}
    \caption{Proper lifetime contours of $\pi_D$ in the effective $Z'$ model with $N_f=2$ as a function of $m_{\pi_D}=f_{\pi_D}$ and $m_{Z'}$, minimized with respect to $y_\Psi$ and $g'$, holding $M_\Psi=2$\,TeV fixed. For $m_{Z'}\leq1.8\,$TeV, the couplings are taken to saturate the requirement of no Landau poles below 10\,TeV. For $m_{Z'}\geq1.8\,$TeV, $y_\Psi$ is taken to saturate constraints on the $T$ parameter. Promptness requires the dark pion to be heavier than approximately the $D$-meson threshold. 
    \label{fig:effZpctau}}
\end{figure}

In \cref{fig:effZpctau}, we show the minimal proper lifetime of $\pi_D$ in the plane of $m_{\pi_D}=f_{\pi_D}$ and $m_{Z'}$. At each point, we fix $M_\Psi=2$\,TeV and maximize the exact expression for $C_{\pi ff}$ in \cref{eq:effZpCpiff} with respect to $y_\Psi$ and $g'$, with $v_\Phi$ determined by $m_{Z'}$ and $g'$. We require that neither $y_\Psi$ nor the U(1)$'$ coupling runs into a Landau pole below 10\,TeV, where $g'$ runs from $m_{Z'}$ and $\Psi$ contributes to its running above $M_\Psi$, and that $\sin\theta_R$ satisfies the bound from the $T$ parameter. The lifetime is then computed with the perturbative decay rates of \cref{sec:EFT}, including only the up-type quarks. Since the Landau pole bounds $g'$ from above, the minimal $v_\Phi$ grows with $m_{Z'}$, and so does the off-diagonal mass $\mu$. For $m_{Z'}\lesssim1.8$\,TeV, the maximal Yukawa coupling $y_\Psi\simeq2.3$ is allowed, and the lifetime increases only mildly with $m_{Z'}$ as $\mu$ becomes comparable to $M_\Psi$. For a heavier $Z'$, the bound from the $T$ parameter is saturated, and $C_{\pi ff}$ falls as $1/m_{Z'}^2$. Over the whole range of $m_{Z'}$, the steep onset of the decay to charm quarks sets the boundary of prompt decays at $m_{\pi_D}\simeq 2m_D$.
Finally, note that for a mediator that couples only to the down-type quarks,  the charm final state is not available. A promptly decaying dark pion then likely must lie above the $B$-meson threshold.

For a more general number of flavors and charge assignment, one can use the same generalization as in \cref{sec:massMixing}, scaling $C_{\pi ff}$ by $2\Tr[Q_{q_D}T^a]/Q_\Phi$. As long as the charges in $Q_{q_D}$ are not large, this will tend to reduce $C_{\pi ff}$ compared to the two-flavor case, as the mixing of the Goldstone mode $\varphi$ gets distributed among more dark pion states.

\subsection{Chiral Anomaly}
\label{sec:anomaly}

The final vector mediator model has the dark pions decaying to light dark photons ($A'$) via a dark sector chiral anomaly, and those dark photons decay in turn to SM hadrons and leptons by mixing with the SM photon~\cite{Knapen:2021eip,Born:2023vll}.\footnote{Related lepton-jet signatures were developed in broken dark gauge sectors and electroweak production~\cite{Arkani-Hamed:2008kxc,Baumgart:2009tn,Cheung:2009su}, in Higgs-initiated cascades~\cite{Falkowski:2010cm,Falkowski:2010gv}, and through Abelian dark-photon radiation from dark matter~\cite{Buschmann:2015awa}. These are precedents for the observable signatures, with microscopic mechanisms distinct from the confining anomaly portal considered here.} The branching fractions of the dark photon to different SM final states will thus be determined by their electric charge,  kinematics, and the spectrum of hadronic resonances~\cite{Ilten:2018crw}. 

In the basis where the dark quarks have well-defined charges under U(1)$'$ described by the diagonal matrices $Q_L^{\text{diag}}$ and $Q_R^{\text{diag}}$, the Lagrangian contains
\begin{equation}
\mathcal{L} \supset g^\prime A^\prime_\mu \bar{q}_D \gamma^\mu \left(
Q_L^{\text{diag}} P_L + Q_R^{\text{diag}} P_R
\right) q_D\,,
\end{equation}
where $A^\prime_\mu$ is the dark photon with mass $m_{A'}<\frac{1}{2}m_{\pi_D}$ and $g^\prime$ is the U(1)$^\prime$ gauge coupling. As for all vector portals, we also need a scalar $\Phi$ with charge $Q_\Phi$ under U(1)$^\prime$ that acquires a vev $v_\Phi$ that spontaneously breaks U(1)$^\prime$. Yukawa couplings between $\Phi$ and the dark quarks contribute to the dark quark masses after symmetry breaking, in addition to any charge-diagonal Dirac masses. 

To convert to the mass basis, we perform the singular value decomposition
\begin{equation}
m_q = U_R \, m_q^{\text{diag}} \, U_L^\dagger\,,
\end{equation}
with $m_q^{\text{diag}}$ containing the physical masses along the diagonal and $U_{L/R}$ being unitary. 
The charge matrices become
\begin{align}
Q_L &= U_L^\dagger Q_L^{\text{diag}} U_L
\qquad\text{and}\qquad Q_R = U_R^\dagger Q_R^{\text{diag}} U_R\,.
\end{align}
The anomaly coefficient is set by the charge-squared matrix
\begin{equation}
Q^2 = 
\frac{Q_L^2 + Q_R^2}{2} = \frac{U_L^\dagger \left(Q_L^{\text{diag}}\right)^2 U_L + U_R^\dagger \left(Q_R^{\text{diag}}\right)^2 U_R}{2}.
\end{equation}
The Yukawa couplings communicate U(1)$^\prime$ symmetry breaking to the fermion sector, causing $Q^2$ to acquire off-diagonal entries that allow flavor off-diagonal pion species to decay via the Adler--Bell--Jackiw anomaly~\cite{Adler:1969gk,Bell:1969ts}:
\begin{equation}\label{eq:wilsoncoefficient}
    \mathcal{L} \supset
    \frac{N_c \, \alpha^\prime}{4\pi f_{\pi_{D}}} \text{Tr} 
    \left(
    T^a Q^2
    \right)
    \pi^a_{D} \,
    \varepsilon^{\mu\nu\alpha\beta}
    F^\prime_{\mu\nu}
    F^\prime_{\alpha\beta}
    \,,
\end{equation}
where $F^\prime$ is the dark photon field strength tensor and $\alpha^\prime\equiv(g^\prime)^2/4\pi$. 

This leads to the decay rate 
\begin{equation}
\Gamma_{\pi^a_{D}\to A^\prime A^\prime} = \frac{1}{\pi}\, m_{\pi^a_{D}}^3
\left(
\frac{N_c\,\alpha^\prime}{4\pi f_{\pi_{D}}}
\right)^2
\left(
\text{Tr}
\left(
T^a Q^2
\right)
\right)^2
\left(
1-\frac{4m_{A^\prime}^2}{m_{\pi^a_{D}}^2}
\right)^{3/2}
\,.
\end{equation}
If we consider $\mathcal{O}(1)\,$GeV mass scales in the dark sector, then 
\begin{equation} \label{eq:anomalyLifetime}
    c\tau_{\pi_D^a} 
    \simeq
    1\,\text{mm}\,
    \frac{10^{-10}}{\left(\alpha^\prime N_c \text{Tr}\left( \displaystyle T^a Q^2\right)\right)^2}
    \left(
    \frac{m_{\pi^a_{D}}^3/f_{\pi_{D}}^2}{1\,\text{GeV}}
    \right)^{-1}
    \left(
1-\frac{4m_{A^\prime}^2}{m_{\pi^a_{D}}^2}
    \right)^{-3/2},
\end{equation}
so this decay can be prompt even for the flavor off-diagonal species as long as $\alpha'N_c\text{Tr}\left(T^a Q^2\right)\gtrsim10^{-5}$, which can generically be true for moderate values of $\alpha'$. We focus here on the case where decays of the dark pion to a pair of dark photons are kinematically allowed, as this minimizes the lifetime. Ref.~\cite{Kamada:2021cow} has additional discussion of the off-shell $A'$ case. 
The lifetime of the $A'$, on the other hand, is solely determined by its mass and its mixing parameter with the SM photon ($\epsilon$). The current bounds in the $(m_{A'},\epsilon)$ plane allow for promptly decaying $A'$ for $m_{A'}\gtrsim 20$ MeV (see Ref.~\cite{Caputo:2026pdw} for a recent review).
From the point of view of searches for semi-visible jets at ATLAS and CMS, this model therefore allows for promptly decaying $\pi_D$ for $m_{\pi_D}\gtrsim 100$ MeV, depending somewhat on the $p_T$ spectrum of the $\pi_D$. 
Since the branching ratios of the $A'$ are dependent on the electric charges, one expects a lepton-rich semi-visible jet~\cite{Knapen:2021eip}. This in turn provides interesting experimental handles~\cite{Cazzaniga:2022hxl,Born:2023vll}.\footnote{It is possible to avoid lepton enhancement if the dark photon mass is tuned to be very near the mass of the SM $\rho$ meson. This would make the semi-visible jet signature much more challenging.}

The resulting soft Hidden Valley showers and muonic search channels have also been studied across LHCb, ATLAS, and CMS~\cite{Pierce:2017taw}. Dedicated experimental searches now target resonantly produced prompt lepton- and tau-enriched semi-visible jets~\cite{CMS:2026ivr} and low-mass, Higgs-initiated dark showers with nonprompt dimuon resonances~\cite{CMS:2025fnr}. Their different production and lifetime benchmarks require separate acceptance studies before applying their limits to the models considered here. The muon-based handles require $m_{A'}>2m_\mu$ and hence $m_{\pi_D}>2m_{A'}>4m_\mu$ for the on-shell cascade. In the range $2m_e<m_{A'}<2m_\mu$, the leading visible dark-photon decay is instead $A'\to e^+e^-$~\cite{Ilten:2018crw}. The current lightest prompt-pion scenarios therefore call for electron-sensitive strategies rather than the muon multiplicity emphasized here.

The treatment of $\rinv$ maps directly to the discussion in \cref{sec:model}, where we identify $\lambda \sim -i Q^2 $ and $\mathcal{O}_{\text{decay}} = F'\tilde F'$, as in \cref{eq:wilsoncoefficient}.
A priori, anomaly cancellation imposes some additional structure on $Q^2$, but we did not find evidence that this has an impact on the possible values for $\rinv$. Finally, we note that the dark pion may mix with the Goldstone mode of $\Phi$, but that Goldstone mode does not couple to the SM fermions. This mixing therefore cannot facilitate dark pion decay directly to two SM fermions without additional model building.

A production mechanism is not automatic in this model. At first glance, the minimal possibility would appear to be mixing between the SM Higgs and the radial mode $h_\Phi$ of $\Phi$. However, in this case, dark shower production competes with dark \textit{photon} production, as $h_\Phi$ can decay directly to dark photons, see e.g.~Ref.~\cite{Curtin:2014cca}. Parametrically, the ratio of the two partial widths scales as 
\begin{equation} \label{eq:Aqfraction}
    \frac{\Gamma_{h_\Phi\to A^\prime A^\prime}}{\Gamma_{h_\Phi\to q_D\bar{q}_D}} \sim \left( 
    \frac{m_{h_\Phi}}{y_D v_\Phi}
    \right)^2,
\end{equation}
where $m_{h_\Phi}$ is the mass of $h_\Phi$ and $y_D v_\Phi$ is the contribution of the Yukawa coupling to the dark quark mass. To evade powerful constraints on light scalars that mix with the Higgs~\cite{Winkler:2018qyg} and retain $\mathcal{O}(1)\,$GeV dark pion masses, one should take \mbox{$m_{h_\Phi}/(y_D v_\Phi)>1$}. This means that the branching ratio to dark photons is always unsuppressed. A minimal variation on this production mechanism would introduce an additional gauge-singlet scalar $\phi$ that mixes with the SM Higgs and couples to dark quarks. This would lead to a Higgs-induced dark shower with fairly soft semi-visible jets. When $m_{A'}>2m_\mu$, enhanced muon multiplicity could provide a useful experimental handle.

Direct Higgs decays to light neutral particles are already tested through prompt collimated lepton pairs~\cite{ATLAS:2024zxk}, with complementary searches for displaced collimated lepton or light-hadron pairs~\cite{ATLAS:2022izj}. These analyses constrain specified Higgs/dark-photon benchmarks. Applying their selections to a many-hadron dark shower requires a dedicated recasting study.

Since one is compelled to introduce a separate production mechanism for the anomaly-induced decay scenario, one could choose from the menu of production mediators discussed above, such as a resonant $Z'$ or a scalar that couples to SM quarks.\footnote{Kinetic mixing of a light dark photon as a decay channel with a resonant $Z'$ as the production channel was discussed in Ref.~\cite{Cazzaniga:2022hxl}. However, contrary to a claim in that work, the dark photon and $Z'$ must acquire their masses from multiple Abelian Higgses so that there are enough Goldstone modes to be eaten by the gauge bosons.} However, as shown throughout \cref{sec:scalarmediators,sec:vectormediators}, such models require many heavy mediator degrees of freedom that must meet various conditions, such as minimal flavor violation in order to avoid tuning. There is, alternatively, ample opportunity to explore simple models that would evade traditional searches with one production mediator $\phi$ that facilitates Higgs decay to dark quarks, one decay mediator $A'$, and one complex scalar $\Phi$. 

\section{Decay Now, Pay Later}

We have studied the required conditions for semi-visible jet topologies with promptly decaying dark mesons to hadronic final states in the SM.
In confining dark sectors, the dark hadrons typically decay back to the SM through a heavy, off-shell mediator. 
This introduces a strong power-law dependence of the decay width on the dark hadron mass, and, 
for sufficiently low masses, such models therefore generically predict displaced decays.
This creates an interesting tension in the context of semi-visible jet signatures: they must have a portal interaction that is strong enough to facilitate prompt decays of the dark hadrons while evading complementary constraints on the heavy mediators themselves. 
This substantially restricts the space of plausible UV completions, particularly if the dark pions are the decaying dark hadrons and have masses below the $b\bar b$ threshold. We surveyed the space of such decay portals and contextualized their relative complexity from a model-building point of view. 

Part of this context is understanding the relationship between the dark flavor symmetries and the number of dark pion species that can decay at tree level through a given portal operator. We presented general arguments for enumerating the possibilities of unstable species as a function of the number of flavors using the double commutant theorem. This counting has a direct impact on the possible spectrum of $\rinv$, which in turn influences the amount of missing momentum carried by a typical semi-visible jet. 

We further framed our survey in terms of effective operators in the IR that can mediate the decay and constructed several explicit UV completions for each. 
All our UV completions were required to be free of Landau poles below 10 TeV, to introduce no additional sources of SM flavor breaking, and to have all their gauge anomalies canceled.
We then characterized the different UV completions in terms of the ``price'' in model complexity one must pay to achieve prompt dark pion decays (see \cref{fig:complexity}). 
Broadly speaking, we find it straightforward to achieve prompt decay for $m_{\pi_D}$ above the $b\bar b$ threshold even in the simplest models. 
It is feasible to push down $m_{\pi_D}$ to the 3 to 10\,GeV range in most models, at the cost of some additional model complexity, fine tuning, and/or large couplings. 
We were not able to engineer prompt decays for $m_{\pi_D}\lesssim 1$ GeV without excessive amounts of fine tuning.

However, we identify a relatively straightforward exception to the latter statement: by invoking a \emph{light} dark photon mediator, the $\pi_D\to A'A', A' \to f\bar f$ cascade decay can render the $\pi_D$ decay prompt for $m_{\pi_D}\gtrsim 0.1$ GeV. 
This model does not come with a built-in production mechanism for the dark shower. However, it is fairly straightforward to enable production through an exotic decay of the SM Higgs into the dark sector.
This would produce a high-multiplicity, promptly decaying dark shower from Higgs boson decays, leading to lepton-rich semi-visible jets that can be too soft to meet typical thresholds used in purely hadronic semi-visible-jet searches. When the muon channel is kinematically open, low-mass dimuon resonances and muon multiplicity provide additional handles.

In summary, signal-driven benchmarks for dark sectors are best understood within their UV context, which tends to be more complicated for low-mass $\pi_D$ that decay promptly to SM hadrons.
This is good news, as the ``worst-case scenario'' of a dark shower that very strongly resembles SM QCD jets seems rather difficult to engineer from a model-building point of view.
Complementary search strategies, such as electroweak precision tests, dilepton/dijet resonances, and flavor-changing neutral currents, are the leading discovery channels in some regions of parameter space. Some decay portals are also in need of a separate production portal in order to achieve prompt decays. In other words, promptness usually comes at a price.

\section*{Acknowledgments}
We thank Christian Bauer, Cesare Cazzaniga, Ennio Salvioni, Michele Papucci, Dean Robinson, Christiane Scherb, Matthew Strassler, Neal Weiner, and Kathryn Zurek for useful conversations.
The authors acknowledge the use of various AI tools such as Claude and ChatGPT for writing code, editing text, and developing ideas.
The work of AB was supported by the U.S. Department of Energy, Office of Science Graduate Research (SCGSR) program, which is administered by the Oak Ridge Institute for Science and Education under contract number DE-SC0014664. AB is supported by the U.S. Department of Energy, Office of Science, Office of High Energy Physics, under Award Number DE-SC0011632 and by the Walter Burke Institute for Theoretical Physics.
TC is supported by the U.S. Department of Energy, Office of Science, Office of High Energy Physics, under Award Number DE-SC0011640.
SK is supported by the U.S. Department of Energy, Office of Science, Office of High Energy Physics, under Award Number DE-AC02-05CH11231.

\appendix

\crefalias{section}{appendix}
\crefalias{subsection}{appendix}

\section*{Appendices}
\phantomsection
\addcontentsline{toc}{section}{Appendices}

\section{Pion--\texorpdfstring{$Z'$}{Z'} Mixing}
\label{sec: Appendix pi-Z' mixing}

We recompute the dark pion decay in the original Hidden Valley  model of Ref.~\cite{Strassler:2006im}. The field content and charge assignments are tabulated below.
\begin{center}
    \begin{tabular}{c|c|c|c|c|c|c|c|c|c|c|c|c}
        \hline
& $q$ & $u^c$ & $d^c$ & $\ell$ & $e^c$ & $N$ & $U$ & $\bar{U}$ & $C$ & $\bar{C}$ & $H$ & $\Phi$ \\ \hline
SU(3)$_c$ & $\mathbf{3}$ & $\overline{\mathbf{3}}$ & $\overline{\mathbf{3}}$ & $\mathbf{1}$ & $\mathbf{1}$ & $\mathbf{1}$ & $\mathbf{1}$ & $\mathbf{1}$ & $\mathbf{1}$ & $\mathbf{1}$ & $\mathbf{1}$ & $\mathbf{1}$ \\
SU(2)$_L$ & $\mathbf{2}$ & $\mathbf{1}$ & $\mathbf{1}$ & $\mathbf{2}$ & $\mathbf{1}$ & $\mathbf{1}$ & $\mathbf{1}$ & $\mathbf{1}$ & $\mathbf{1}$ & $\mathbf{1}$ & $\mathbf{2}$ & $\mathbf{1}$ \\ 
U(1)$_Y$ & $1/6$ & $-2/3$ & $1/3$ & $-1/2$ & 1 & 0 & 0 & 0 & 0 & 0 & $1/2$ & 0 \\
U(1)$^\prime$ & $-1/5$ & $-1/5$ & $3/5$ & $3/5$ & $-1/5$ & $-1$ & $q_+$ & $q_-$ & $-q_+$ & $-q_-$ & $2/5$ & 2 \\
SU($N_c$) & $\mathbf{1}$ & $\mathbf{1}$ & $\mathbf{1}$ & $\mathbf{1}$ & $\mathbf{1}$ & $\mathbf{1}$ & $\mathbf{N_c}$ & $\mathbf{\overline{N}_c}$ & $\mathbf{N_c}$ & $\mathbf{\overline{N}_c}$ & $\mathbf{1}$ & $\mathbf{1}$ \\ \hline
    \end{tabular}
\end{center}
SM fermion generations are treated universally, $N$ is a family of right-handed neutrinos, and  $\Phi$ acquires a vacuum expectation value $v_\Phi$ that contributes to the breaking of U(1)$'$. The dark quark charges satisfy $q_+ + q_- = -2$. For each SM fermion $f$, the U(1)$'$ charges satisfy $Q_f + Q_{\bar{f}} = \pm Q_H$.

We express the pion fields in the non-linear sigma model representation 
\begin{equation}\label{eq:sigmadef}
\Sigma = \exp(2i\pi^a_D T^a / f_{\pi_D})\,,
\end{equation}
where $T^a\equiv \tau^a/2$ are the relevant flavor generators, with $\tau^a$ the Pauli matrices. The covariant derivative is 
\begin{equation}
D_\mu\Sigma = \partial_\mu \Sigma + i g^\prime Z^\prime_\mu (Q_L \Sigma - \Sigma Q_R)\,,
\end{equation}
where $g^\prime$ is the U(1)$'$ coupling, and the left- and right-handed dark quark charge matrices are
\begin{align}\label{eq:flavorembedding}
Q_L &= 
\text{diag}(q_+,-q_+) = q_+\tau^3\,,
&
Q_R &= 
\text{diag}(-q_-,q_-) = -q_-\tau^3\,.
\end{align}
Under the U(1)$'$, the $\Sigma$ transforms as
\begin{equation}
\Sigma\to L\,\Sigma\,R^\dagger ,
\end{equation}
with
\begin{equation}
    R= e^{ig'\theta Q_R}\quad\mathrm{and}\quad L =e^{ig'\theta Q_L}.
\end{equation}

Expanding out the chiral Lagrangian to terms that are at most linear in the $\pi_D$ fields, we have
\begin{align}
D_\mu\Sigma &= \frac{2i}{f_{\pi_D}}\left(
    T^a \partial_\mu\pi^a_D + \frac{g^\prime}{2}f_{\pi_D}(q_++q_-)\tau^3 Z^\prime_\mu
\right) + \dots\,,  \\[5pt] 
\frac{f_{\pi_D}^2}{4} \text{Tr}|D_\mu\Sigma|^2 &\supset
\frac{g^\prime}{2}f_{\pi_D}(q_++q_-)\text{Tr}(\{T^a,\tau^3\})Z^\prime_\mu\partial^\mu\pi^a_D \notag \\[4pt]
&= -2g^\prime f_{\pi_D}\, Z^\prime_\mu \partial^\mu \pi^3_D\,. \label{eq:Zpmix}
\end{align}
The last line is the mixing term that couples the $\pi^3_D$ to the longitudinal mode of the $Z'$. 

The two Yukawas 
\begin{equation}
  \mathcal{L}_{\rm yuk}\supset y_U \Phi\bar U U + y_C \Phi^\dagger \bar C C 
\end{equation}
 assemble into a single U(1)$'$-breaking spurion, and writing $\Phi=|\Phi|e^{2\pi i \varphi/ v_\Phi}$,
\begin{equation}
    \mathcal{X} = 2B\begin{pmatrix} y_U\,\Phi & 0\\ 0 & y_C\,\Phi^\dagger\end{pmatrix}
    = 2B|\Phi|\, e^{\,2\pi i \tau^3 \varphi/v_\Phi}\,\mathrm{diag}(y_U,y_C)\,,
\end{equation}
with $B$ an overall constant and where the phase $\varphi$ sits in the $\tau^3$ rotation and the (real) Yukawa magnitudes in the trailing diagonal. 
This transforms as
\begin{equation}
\mathcal{X}\to R\,\mathcal{X}\,L^\dagger
\end{equation}
such that the mass term
\begin{equation} \label{eq:massspurion}
    \mathcal{L}_m = \frac{f_{\pi_D}^2}{4}\,\mathrm{Tr}\!\big[\mathcal{X}\Sigma
        + \Sigma^\dagger\mathcal{X}^\dagger\big]
\end{equation}
is U(1)$'$-invariant.

\subsection{Direct Computation}

Next, we explicitly compute the decay in the unitary gauge. The relevant diagrams for dark pion decay to SM fermions via the mixing in \cref{eq:Zpmix} are of the form 
\begin{center}
    \includegraphics[width=0.3\linewidth]{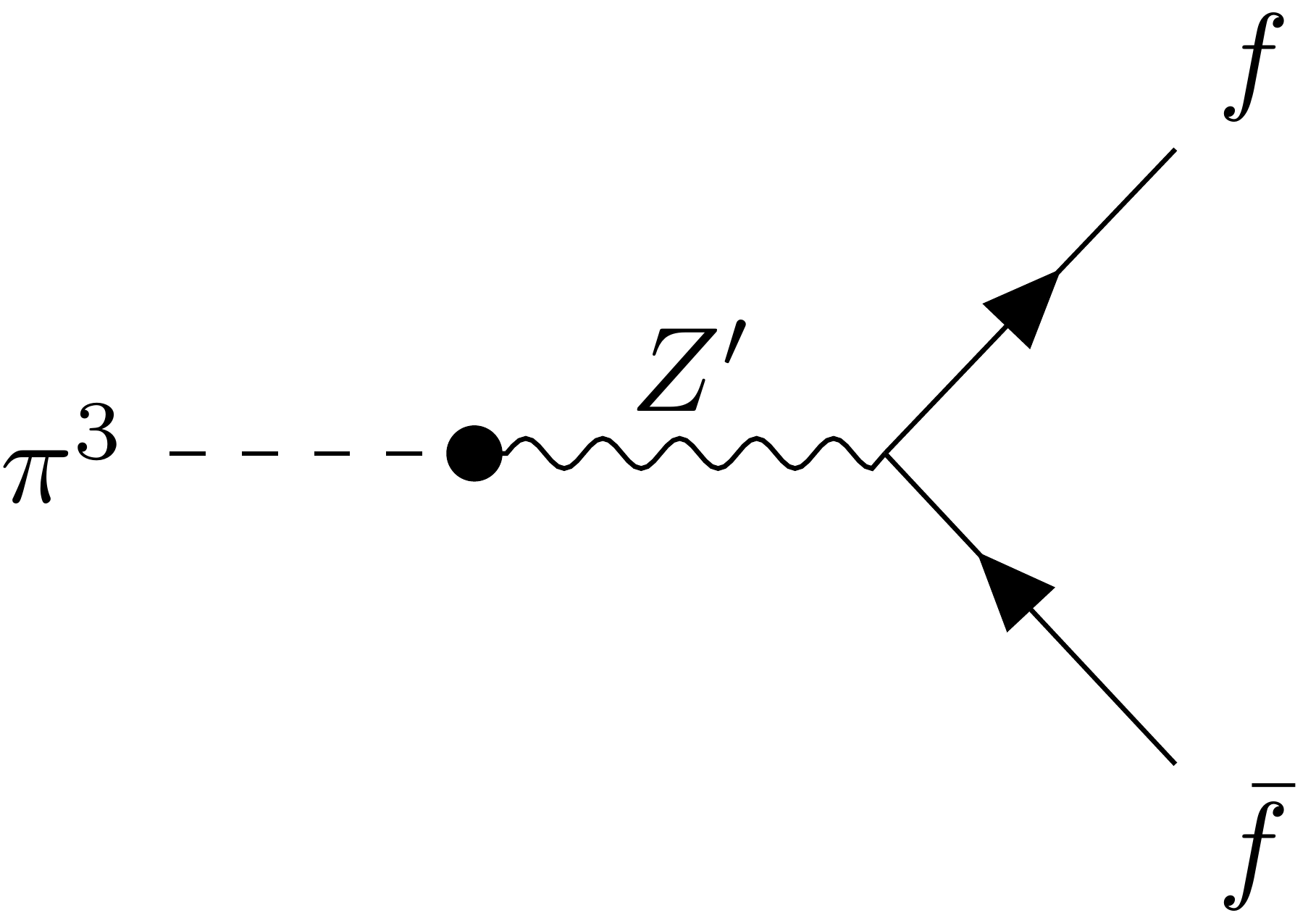}
    \hspace{2.5em}
    \includegraphics[width=0.4\linewidth]{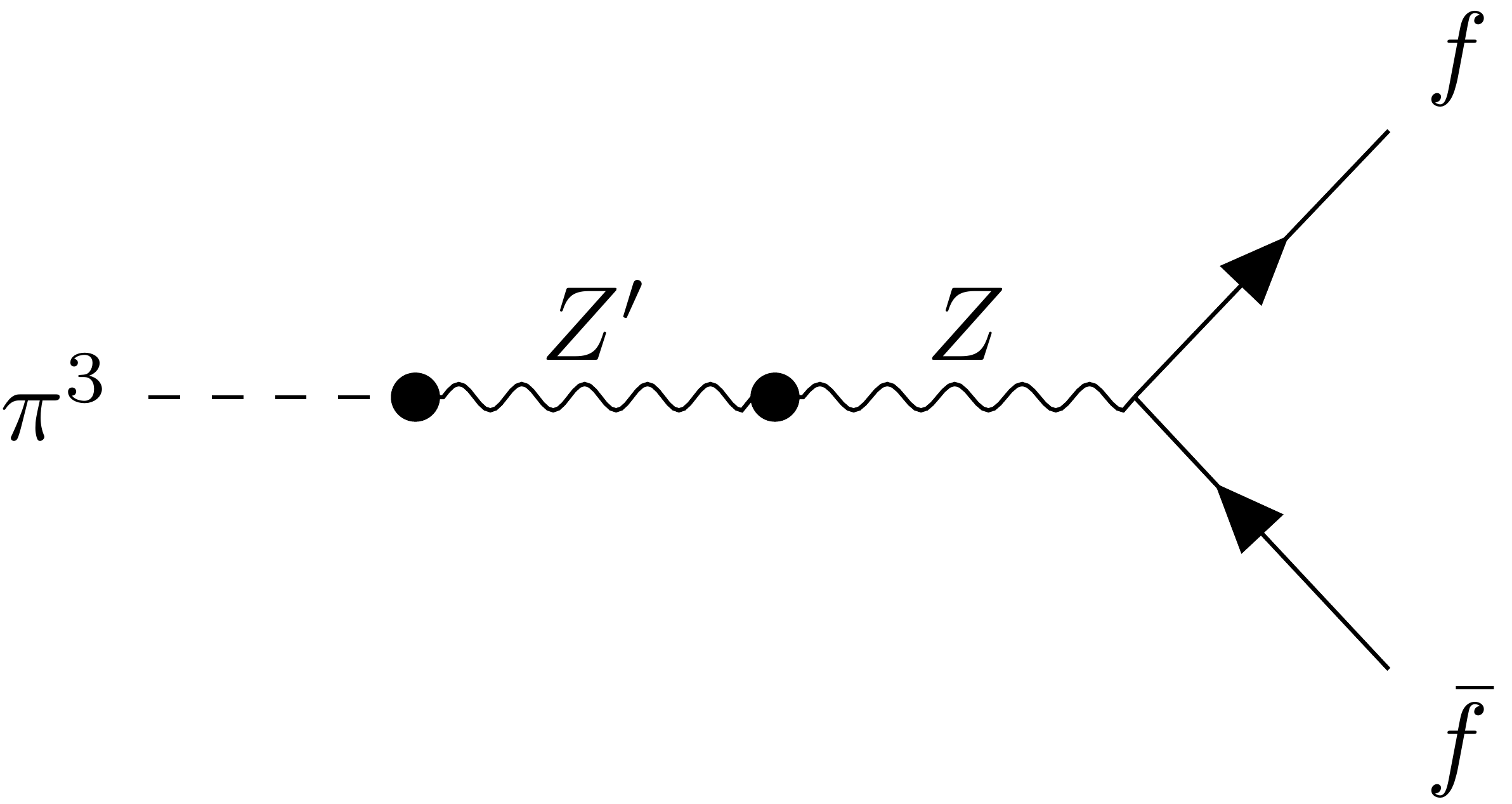}
\end{center}
and so on, with gauge eigenstates $Z$ and $Z'$ and dots denoting mixing. Upon switching to the gauge boson mass basis, diagrams such as the right-hand diagram with additional mixing insertions are resummed. The derivative in \cref{eq:Zpmix} leads to a factor of the dark pion momentum $p_\mu$ that, whenever contracted with one of the massive gauge boson propagators with mass $m_V$, gives
\begin{equation}\label{eq:propsimple}
    p^\mu \ \frac{g_{\mu\nu} - p_\mu p_\nu / m_V^2}{p^2-m_V^2} = -\frac{1}{m_V^2}\,p_\nu\,.
\end{equation}
We immediately conclude that the matrix elements will vanish when contracted with massless fermion spinor factors, so only massive SM fermions in the final state contribute (this is just the usual helicity suppression argument). We will now show that these two-body tree-level decays to massive SM fermions also vanish.

Any contribution from vector currents is projected out by contraction with the momentum because $\partial_\mu J_V^\mu = 0$, and only the axial current contributions remain. In the gauge basis, the massive SM fermions have the axial couplings to the $Z$ and $Z'$
\begin{equation}
    \mathcal{L} \supset Z_\mu J^\mu_{AZ} + Z'_\mu J_{AZ'}^\mu = \left(\frac{g_2}{2c_W} T^3 Z_\mu + \frac{g'}{2} (Q_f + Q_{\bar{f}}) Z'_\mu \right)J_{A}^\mu\,,
\end{equation}
where $g_2$ is the SU(2)$_L$ coupling, $c_W$ is the cosine of the Weinberg angle, $T^3$ is the weak isospin, and $J^\mu_A \equiv \bar f\gamma^\mu\gamma_5 f$
the SM axial current for fermion $f$. Using the above charge assignments, this can be simplified to 
\begin{equation} \label{eq:axialJs}
    \mathcal{L} \supset T^3 \left(\frac{g_2}{2c_W} Z_\mu - Q_H g'Z'_\mu \right)J_{A}^\mu\,.
\end{equation}
To convert to the mass basis, we turn to the Higgs kinetic terms. The photon remains a mass eigenstate with the usual definition in terms of SM parameters. Including just the electrically neutral massive gauge bosons,
\begin{align}
    |D_\mu H|^2 + |D_\mu \Phi|^2 &\supset \frac{1}{2} v_H^2 \left( \frac{g_2}{2c_W} Z_\mu - Q_H g' Z_\mu'  \right)^2 + \frac{1}{2} (Q_\Phi v_\Phi g'Z'_\mu)^2 \notag\\[4pt]
    &=\frac{v_H^2}{2} \begin{pmatrix}
        Z \\ Z'
    \end{pmatrix}^\tp
    \begin{pmatrix}
        \left(\frac{g_2}{2c_W}\right)^2 & -Q_H g' \frac{g_2 }{2c_W} \\
        -Q_H g' \frac{g_2}{2c_W} \ \ & \left(Q_H^2+Q_\Phi^2v_\Phi^2/v_H^2\right)g'^2
    \end{pmatrix}
    \begin{pmatrix}
        Z \\ Z'
    \end{pmatrix},
\end{align}
where $v_H$ is the vacuum expectation value of the SM Higgs. $Q_H$ and $Q_\Phi$ are the U(1)$'$ charges of $H$ and $\Phi$. Defining the mass eigenstates
\begin{equation}
    \begin{pmatrix}
        \hat{Z} \\ \hat{Z}'
    \end{pmatrix}
    =
    \begin{pmatrix}
       c_\theta & -s_\theta \\
       s_\theta & c_\theta
    \end{pmatrix}
    \begin{pmatrix}
        Z \\ Z'
    \end{pmatrix},
\end{equation}
with $\theta$ the mixing angle, the physical masses $\hat{m}_Z$ and $\hat{m}_{Z'}$ satisfy
\begin{align}
    \hspace{-0.65em}
    \begin{pmatrix}
        c_\theta & s_\theta \\
        -s_\theta & c_\theta
    \end{pmatrix}
    \begin{pmatrix}
        \hat{m}_{Z}^2 &  \\
         & \hat{m}_{Z'}^2
    \end{pmatrix}
    \begin{pmatrix}
        c_\theta & -s_\theta \\
        s_\theta & c_\theta
    \end{pmatrix}
    &= v_H^2 
    \begin{pmatrix}
        \left(\frac{g_2}{2c_W}\right)^2 & -Q_H g' \frac{g_2 }{2c_W} \\
        -Q_H g' \frac{g_2}{2c_W} \ \ & \left(Q_H^2+Q^2_\Phi \frac{v_\Phi^2}{v_H^2}\right)g'^2
    \end{pmatrix},    \\
    \hat{m}_{Z}^2c_\theta^2+\hat{m}_{Z'}^2s_\theta^2 &= \left( \frac{g_2}{2c_W} \right)^2 v_H^2\,, \\
    (\hat{m}_{Z}^2-\hat{m}_{Z'}^2)s_\theta c_\theta &= Q_Hg'\frac{g_2}{2c_W}v_H^2 
    \,.
\end{align}
For the axial currents in \cref{eq:axialJs}, this implies
\begin{align}
    T^3 \left(\frac{g_2}{2c_W} Z_\mu - Q_H g'Z'_\mu \right)J_{A}^\mu 
    \propto\ & \big[(\hat{m}_{Z}^2c_\theta^2+\hat{m}_{Z'}^2s_\theta^2) \, Z_\mu
    - (\hat{m}_{Z}^2-\hat{m}_{Z'}^2)s_\theta c_\theta \, Z'_\mu\big] J_{A}^\mu \notag \\
    =& \,\Big[\big((\hat{m}_{Z}^2c_\theta^2+\hat{m}_{Z'}^2s_\theta^2)c_\theta + (\hat{m}_{Z}^2-\hat{m}_{Z'}^2)s_\theta^2 c_\theta\big)\, \hat{Z}_\mu \notag\\
    +& \hphantom{[}\big((\hat{m}_{Z}^2c_\theta^2+\hat{m}_{Z'}^2s_\theta^2)s_\theta - (\hat{m}_{Z}^2-\hat{m}_{Z'}^2)s_\theta c_\theta^2\big)\, \hat{Z}'_\mu\Big]J_{A}^\mu \notag \\
    =& \,(\hat{m}_{Z}^2 c_\theta \hat{Z}_\mu + \hat{m}_{Z'}^2 s_\theta \hat{Z}'_\mu)J_{A}^\mu\,. 
\end{align}
In the gauge basis, the $\pi^3_D$ only couples to the $Z'$. In the mass basis, the amplitudes with the $\hat Z$ and $\hat Z'$ are therefore proportional to $-s_\theta$ and $c_\theta$, respectively.
Thus, the amplitudes associated with $\pi^3_D$ mixing with each of the gauge boson mass eigenstates are, up to common factors shared by both terms,
\begin{align}
    i\mathcal{M}_{\hat{Z}} \propto \left(\frac{-s_\theta}{\hat{m}^2_{Z}} \right) & \left(\hat{m}_{Z}^2 c_\theta\right)\,, \\
    i\mathcal{M}_{\hat{Z}'} \propto \left(\frac{c_\theta}{\hat{m}^2_{Z'}} \right) & \left(\hat{m}_{Z'}^2 s_\theta\right) \,.
\end{align}
The masses in the denominators are from the propagators in \cref{eq:propsimple}. These two pieces exactly cancel one another, indicating that the decay does not proceed via this process.

\subsection{Gauge Fixing}

We can understand the cancellation above by treating the $\pi^3_D$ on the same footing as the other Goldstone degrees of freedom from the breaking of $\text{SU(2)}_L\times\text{U(1)}_Y\times\text{U(1)}'$. After all, the chiral condensate contributes to the symmetry breaking, and the pion contributes to the longitudinal modes of the massive gauge bosons. With gauge fixing, we can impose that quadratic terms in the Lagrangian are diagonal in the fields, thereby eliminating mixing terms of the form in \cref{eq:Zpmix} and identifying which linear combinations of scalars correspond to physical propagating degrees of freedom and which are eaten by the gauge bosons. We frame the discussion in a general $R_\xi$ gauge to show that the interpretation is not special to the unitary gauge.

The $H$ and $\Phi$ fields can be parametrized as 
\begin{align}
    H &= 
    \begin{pmatrix}
    \varphi^+ \\
    \frac{1}{\sqrt{2}}(v_H + h + i \varphi_Z)
    \end{pmatrix}, \\
    \Phi &= \frac{1}{\sqrt{2}}(v_\Phi + h_\Phi + i \varphi)\,,
\end{align}
where $h$, $\varphi_Z$, $h_\Phi$, and $\varphi$ are real. The mixing terms are 
\begin{align} \label{eq:kineticMix}
    |D_\mu H|^2 + |D_\mu \Phi|^2 + \frac{f_{\pi_D}^2}{4} \text{Tr}|D_\mu\Sigma|^2 \supset (&a_{H}Z_\mu + a'_{H}Z'_\mu) \partial^\mu \varphi_Z \notag \\
    + \, &a_{\Phi} Z'_\mu \partial^\mu \varphi + a_\pi Z'_\mu \partial^\mu \pi^3_D  \notag \\
    = \, &a_H \partial^\mu \varphi_Z \, Z_\mu \notag \\
    + \, (&a'_{H}\partial^\mu \varphi_Z  
    + a_{\Phi} \partial^\mu \varphi + a_\pi \partial^\mu \pi^3_D)Z'_\mu\,,   
\end{align}
where the coefficients $a_i$ are kept abstract to emphasize that the specific charge assignments and combinations of vacuum expectation values are not the important features. Rather, as shown below, the important feature is that $a_H$ is the only non-vanishing coefficient multiplying the $Z$, and all others multiply the $Z'$. Defining the mass eigenstates and eigenvalues as above, the gauge-fixing Lagrangian contains
\begin{align}
    \mathcal{L}_{\rm GF} &\supset -\frac{1}{2\xi}(\partial^\mu \hat{Z}_\mu+\xi \hat{m}_Z G)^2 -\frac{1}{2\xi'}(\partial^\mu \hat{Z}'_\mu+\xi' \hat{m}_{Z'} G')^2 \notag\\[3pt]
    &\supset - \hat{m}_Z G\, \partial^\mu \hat{Z}_\mu - \hat{m}_{Z'} G'\, \partial^\mu \hat{Z}'_\mu \to \hat{m}_Z \partial^\mu G\, \hat{Z}_\mu + \hat{m}_{Z'} \partial^\mu G'\, \hat{Z}'_\mu \notag \\[3pt]
    &= (c_\theta\,\hat{m}_Z\, \partial^\mu G + s_\theta\,\hat{m}_{Z'}\, \partial^\mu G') Z_\mu + (-s_\theta\,\hat{m}_Z\, \partial^\mu G + c_\theta\,\hat{m}_{Z'}\, \partial^\mu G') Z'_\mu\,, \label{eq:GFMix}
\end{align}
where $G$ and $G'$ are the unphysical eaten Goldstone modes, and the arrow in the second line of \cref{eq:GFMix} represents integration by parts to swap the positions of the derivatives. To cancel the mixing terms between \cref{eq:kineticMix,eq:GFMix}, we must have 
\begin{align}
    a_H \varphi_Z &= - (c_\theta\,\hat{m}_Z\, G + s_\theta\,\hat{m}_{Z'}\, G')\,, \label{eq:phiZ} \\[3pt]
    (a'_{H} \varphi_Z  
    + a_{\Phi} \varphi + a_\pi \pi^3_D) &= -(-s_\theta\,\hat{m}_Z\,  G + c_\theta\,\hat{m}_{Z'}\,G')\,.
\end{align}
The physical scalar degree of freedom $\pi_D^{\text{ph}}$ must be orthogonal to the eaten modes $G$ and $G'$, and because of \cref{eq:phiZ}, it is therefore also orthogonal to $\varphi_Z$. That is, the neutral SM Higgs Goldstone is entirely eaten by the $Z$, because there is only one field ($H$) that breaks SM electroweak symmetry. Since $\pi_D^{\text{ph}}$ has no mixing with $H$, it inherits all of its couplings from $\varphi$ and $\pi^3_D$. Neither of these scalars has Yukawa couplings to SM fermions, so $\pi_D^{\text{ph}}$ does not couple to them at tree level, and it cannot decay in the fashion that one might expect. Another way to see the same result is that in \cref{eq:kineticMix}, one has the freedom to eliminate the mixing terms by setting $\varphi_Z$ to 0 (as in the unitary gauge) and $\varphi$ to $-(a_\pi/a_\Phi)\pi^3_D$. 

The lack of couplings to the SM fermions was a result of the SM Higgs being entirely eaten. This can be avoided in a model such as the one in Ref.~\cite{Cheng:2024hvq}, where an additional mediator Higgs is charged under both the SM and U(1)$'$. In this case, \cref{eq:phiZ} has another term on the left-hand side for the imaginary part of the mediator Higgs, and $\pi_D^{\text{ph}}$ inherits SM Yukawa couplings that facilitate its decay.

\subsection{Effective Operators}

The same cancellation can also be seen in the EFT in which the $Z$ and the $Z'$ are integrated out:
\begin{align}
    \mathcal{L}& \supset T^3 \frac{2c_W}{g_2 v_H^2}(\hat{m}_Z^2 c_\theta \hat{Z}_\mu+ \hat{m}_{Z'}^2 s_\theta\hat{Z}'_\mu)J_A^\mu+\frac{g'Q_\Phi}{2}(c_\theta \hat{Z}'_\mu-s_\theta \hat{Z}_\mu)J_A'^\mu+X_V\notag\\[3pt]
    &+\frac{1}{2}\hat{Z}^\mu (\hat{m}_Z^2 g_{\mu\nu}-(\partial_\mu\partial_\nu-\Box g_{\mu\nu}))\hat{Z}^\nu \notag\\[3pt]
    &+\frac{1}{2}\hat{Z}'^\mu (\hat{m}_{Z'}^2 g_{\mu\nu}-(\partial_\mu\partial_\nu-\Box g_{\mu\nu}))\hat{Z}'^\nu\,,
\end{align}
where $J_A'^\mu$ is the axial current of the dark quarks, which contains $\partial^\mu\pi^3_D$ (see \cref{eq:Zpmix}), and $X_V$ indicates terms involving the vector currents, which do not contribute to the pion decay.

The equations of motion then give
\begin{subequations}
\begin{align}
    \hat{Z}^\mu &=-\frac{1}{\hat{m}_Z^2}\left(\delta^\mu_\nu+\frac{1}{\hat{m}_Z^2}(\partial^\mu\partial_\nu-\delta^\mu_\nu\Box)\right)\left(T^3 \frac{2c_W}{g_2 v_H^2}\hat{m}_Z^2 c_\theta J_A^\nu -\frac{g'Q_\Phi}{2}s_\theta J_A'^\nu\right) \notag \\
    & \ \ +\dots\,,  \\[3pt]
    \hat{Z}'^\mu &=-\frac{1}{\hat{m}_{Z'}^2}\left(\delta^\mu_\nu+\frac{1}{\hat{m}_{Z'}^2}(\partial^\mu\partial_\nu-\delta^\mu_\nu\Box)\right)\left(T^3 \frac{2c_W}{g_2 v_H^2}\hat{m}_{Z'}^2 s_\theta J_A^\nu +\frac{g'Q_\Phi}{2}c_\theta J_A'^\nu\right) \\
    & \ \ + \dots\,.  \notag
\end{align}
\end{subequations}
The coefficient of the dimension-6 operator vanishes:
\begin{align}
   &\left(-T^3 \frac{2 c_W}{g_2v_H^2} \hat{m}_Z^2s_\theta \frac{g'Q_\Phi c_\theta}{2\hat{m}_Z^2}+T^3 \frac{2 c_W}{g_2v_H^2} \hat{m}_{Z'}^2c_\theta \frac{g'Q_\Phi s_\theta}{2\hat{m}_{Z'}^2} \right.   \notag \\ 
   &\ \ \ \ \ \ \,  \left.-T^3 \frac{g'Q_\Phi c_\theta}{2}\frac{2 c_W}{g_2v_H^2} s_\theta +T^3 \frac{g'Q_\Phi s_\theta}{2}\frac{2 c_W}{g_2v_H^2} c_\theta\right) J_A^\mu J_{A\,\mu}'=0\,.
\end{align}
All the higher-order terms cancel pairwise because, given the structure of the equations of motion, one can always integrate by parts and reduce them to the form
\begin{equation}
    J_A^\mu (\delta^\nu_\mu \Box - \partial_\mu \partial^\nu)^n J_{A\,\nu}'\propto J_A^\mu (\delta^\nu_\mu \Box - \partial_\mu \partial^\nu)^n \partial_\nu\pi_D=0\,.
\end{equation}
This argument provides additional intuition for the origin of the cancellation without treating the heavy gauge bosons as dynamical.

\section{Charging Quarks Without Charging Leptons}
\label{sec:leptophobic}

It is possible to have a leptophobic $Z'$ that couples to the SM quarks directly rather than via mixing with mediator fermions as in \cref{sec:effectiveZp}. However, cancellation of gauge anomalies imposes strong constraints on the space of self-consistent UV theories due to the chiral nature of the SM quarks~\cite{Ellis:2017tkh,Ismail:2017ulg}. Only a few mechanisms can ensure this:
\begin{enumerate}
    \item Anomalies cancel within the SM sector itself. The only way to cancel the mixed U(1)$'$--SU(2)$_L^2$ anomaly is for the U(1)$'$ charges of the three quark doublet generations to sum to zero. These generation non-universal charge assignments lead to tree-level flavor-changing neutral currents (FCNCs), which are strongly constrained when the charges are generic. The constraints are much weaker if the first two generations have identical charges~\cite{Barger:2009qs}.
    \item New heavy fermions (``anomalons'') are charged under the SM and U(1)$'$, with the anomalies canceling between the SM and anomalon contributions. In this case, the U(1)$'$ charges can be generation-universal and vector-like with respect to the SM quarks. Such a model essentially has gauged baryon number~\cite{FileviezPerez:2010gw,FileviezPerez:2011pt,Duerr:2013dza,FileviezPerez:2014lnj, Dobrescu:2015asa, Butterworth:2024eyr, FileviezPerez:2024fzc, Debnath:2024cil, Butterworth:2025asm}.  A new scalar is typically also required to facilitate anomalon decays in the early Universe.
    \item The SM quarks themselves have no tree-level couplings to the $Z'$ but inherit effective couplings to it when other fermions are integrated out. This is the effective $Z'$ scenario~\cite{Fox:2011qd}, discussed in \cref{sec:effectiveZp} above. 
\end{enumerate}

Since the $Z'$ is produced via light-quark interactions, there is an irreducible dijet invariant mass constraint, as with the other resonant production mechanisms. Such dijet resonance constraints can be evaded if the dark quarks have large couplings to the $Z'$ compared to the SM quarks or if the number of dark flavors or colors is somewhat large. 

The rest of this appendix discusses other model-building and experimental constraints required for these scenarios to have self-consistent UV completions. If all of these constraints can be accommodated, then the leptophobic $Z'$ can be a mechanism for hadronic semi-visible jets.
Suppose the SM quarks couple to a leptophobic $Z'$ at tree level.  We will enumerate the features of a minimal model that would allow this $Z'$ to facilitate prompt decays of the dark pions to light quarks via mixing with the $Z'$ longitudinal mode. As explained in \cref{sec: Appendix pi-Z' mixing}, such decays require the dark pion to mix with an uneaten pseudo-Goldstone mode that couples to the fermions, so more ingredients are required than one might expect. The minimal list of assumptions is as follows:
\begin{itemize}
    \item The dark pion must mix with a scalar that has Yukawa couplings to the SM quarks but not the leptons. If the quarks do not mix with other colored fermions as in \cref{sec:effectiveZp}, this implies an additional ``leptophobic Higgs'' $H_q$ doublet with the same quantum numbers as the SM Higgs $H$, a vev $v_q$, and Yukawas $y_q^u$ and $y_q^d$ but negligible couplings to leptons: 
    \begin{equation}
        \mathcal{L} \supset - q (y_{\rm SM}^u H + y_{q}^u H_q) u^c - q(y_{\rm SM}^d \widetilde{H} + y_{q}^d \widetilde{H}_q) d^c - \ell\, y_{\rm SM}^e \widetilde{H} \,e^c + \text{h.c.} \,,
    \end{equation}
    (using the same two-component notation for the SM fermions as \cref{sec: Appendix pi-Z' mixing}) where the $y_q$ components must be small enough compared to the SM Yukawas $y_{\rm SM}$ to not impart too much mass to the quarks or disrupt the Cabibbo--Kobayashi--Maskawa (CKM) matrix, while also large enough to facilitate the prompt decay of the $\pi_D$. 
    
    \item In order to induce the mixings between the scalars, there must be a ``mediator Higgs'' $H'$ with a vev $v'_{H}$ that has the same gauge quantum numbers as $H$, as well as charge $Q_{H'}$ under  U$(1)'$. The SM and leptophobic Higgs doublets cannot play this role, as the Yukawa terms must be gauge invariant, the SM Higgs must still couple to the quarks, and the leptons are U$(1)'$-neutral.
    \item The mediator Higgs $H'$ cannot give all of the mass to a TeV-scale $Z'$, as its vev would then give too much mass to the SM $W$ and $Z$. Thus, there must be yet another Higgs $\Phi$ with U(1)$'$ charge $Q_\Phi$, this one an SM singlet, whose vev $v_\Phi$ provides the dominant contribution to the $Z'$ mass:
    \begin{equation}
        \mathcal{L} \supset \frac{1}{2}\big(Q_{H'}^2 (v'_{H})^2 + Q_{\Phi}^2 v_{\Phi}^2\big) \big(g' Z'\big)^2\,,
    \end{equation}
    with $v_{\Phi}\gg v'_{H}$.
    \item The mixings of the Goldstone modes must be large enough that the dark pion decays promptly, but not so large as to disrupt electroweak precision observables. As discussed in \cref{sec:massMixing}, this is highly constraining.
    \item All other physical linear combinations of Higgs Goldstone modes, some of which have electric charge, must be heavy enough to be unobserved. This requires explicit breaking of global symmetries of the form $H \to e^{i\theta + i \theta^i \tau^i} H$,
    and likewise for $H_q$ and $H'$, where $\tau^i$ are the Pauli matrices.
    The explicit breaking can be generated by trilinear terms in the scalar potential of the form
    \begin{equation} \label{eq:HiggsTrilinear}
        V\supset -(\mu_1 H^\dagger + \mu_2 H_q^\dagger) H'\, \Phi^\dagger + \text{h.c.}\,,
    \end{equation}
    where $\mu_1$ and $\mu_2$ must be large enough to make the physical Goldstone modes heavy, but not so large as to induce mixings that violate the above assumptions. For these terms to be gauge invariant, we can conclude $Q_{H'}=Q_\Phi$. Quartic terms involving both $H$ and $H_q$ could also contribute to the masses of Goldstone modes in those doublets, but the trilinear terms in \cref{eq:HiggsTrilinear} are needed to lift the Goldstone modes in the $H'$ doublet.
    \item The dark pion must inherit its Yukawa couplings dominantly from $H_q$ rather than $H$ so as to suppress decays to leptons. The parameters that determine this relationship are the vevs of the four Higgses and the aforementioned cross-terms in the scalar potential that mix the various Goldstone modes.
    \item The light dark quarks that participate in the dark shower must have chiral couplings so that the chiral condensate contributes to the breaking of U$(1)'$. This is required for the existence of the parity-violating mixings between the dark pion and the longitudinal mode of the $Z'$.
    \item The branching fraction of the $Z'$ to the dark sector must be large (due to large U(1)$'$ charges or flavor/color enhancement) so that dijet resonance signals are suppressed.
    \item All other constraints from anomalons, the scalars that facilitate decays of the anomalons, or FCNCs must also be evaded.
\end{itemize}
There may exist parameter space that satisfies all of these conditions, but such a model is clearly non-generic.
Many of these model-building requirements are independent of the dark pion lifetime, so having displaced dark pion decays to only light quarks also requires the model to be non-generic.

\addcontentsline{toc}{section}{References}
\bibliographystyle{JHEP}
\bibliography{bib}

@article{Born:2023vll,
    author = "Born, Susan and Karur, Rohith and Knapen, Simon and Shelton, Jessie",
    title = "{Scouting for dark showers at CMS and LHCb}",
    eprint = "2303.04167",
    archivePrefix = "arXiv",
    primaryClass = "hep-ph",
    doi = "10.1103/PhysRevD.108.035034",
    journal = "Phys. Rev. D",
    volume = "108",
    number = "3",
    pages = "035034",
    year = "2023"
}

@inproceedings{Caputo:2026pdw,
    author = "Caputo, Andrea and Essig, Rouven",
    title = "{The Dark Photon: a 2026 Perspective}",
    eprint = "2603.08430",
    archivePrefix = "arXiv",
    primaryClass = "hep-ph",
    doi = "10.1016/B978-0-443-26598-3.00059-6",
    publisher = "Elsevier",
    volume = "3",
    pages = "724",
    year = "2026"
}

@article{Curtin:2014cca,
    author = "Curtin, David and Essig, Rouven and Gori, Stefania and Shelton, Jessie",
    title = "{Illuminating Dark Photons with High-Energy Colliders}",
    eprint = "1412.0018",
    archivePrefix = "arXiv",
    primaryClass = "hep-ph",
    reportNumber = "YITP-SB-14-49",
    doi = "10.1007/JHEP02(2015)157",
    journal = "JHEP",
    volume = "02",
    pages = "157",
    year = "2015"
}

@article{Fischer:2026bka,
    author = {Fischer, Yannick and Haller, Johannes and Hoecker, Andreas and Kogler, Roman and Labe, Finn and M{\"o}nig, Klaus and Schwarz, Dennis and Stelzer, J{\"o}rg},
    collaboration = "Gfitter Group",
    title = "{The Higgs boson through the lens of electroweak precision data}",
    eprint = "2607.09861",
    archivePrefix = "arXiv",
    primaryClass = "hep-ph",
    reportNumber = "DESY-26-089",
    month = "7",
    year = "2026"
}

@article{Strassler:2008fv,
    author = "Strassler, Matthew J.",
    title = "{On the Phenomenology of Hidden Valleys with Heavy Flavor}",
    eprint = "0806.2385",
    archivePrefix = "arXiv",
    primaryClass = "hep-ph",
    month = "6",
    year = "2008"
}

@article{Gieseke:2025gfq,
    author = "Gieseke, Stefan and Kahlhoefer, Felix and Seebach, Henry",
    title = "{Branching ratios for Higgs-mixed scalars at the GeV scale from hadronisation models with conservation laws}",
    eprint = "2510.17961",
    archivePrefix = "arXiv",
    primaryClass = "hep-ph",
    reportNumber = "KA-TP-33-2025, TTP25-037, P3H-25-078",
    doi = "10.1016/j.physletb.2026.140321",
    journal = "Phys. Lett. B",
    volume = "875",
    pages = "140321",
    year = "2026"
}

@article{Spira:1997dg,
    author = "Spira, Michael",
    title = "{QCD effects in Higgs physics}",
    eprint = "hep-ph/9705337",
    archivePrefix = "arXiv",
    reportNumber = "CERN-TH-97-068, CERN-TH-97-68",
    doi = "10.1002/(SICI)1521-3978(199804)46:3<203::AID-PROP203>3.0.CO;2-4",
    journal = "Fortsch. Phys.",
    volume = "46",
    pages = "203--284",
    year = "1998"
}

@article{Gershtein:2020mwi,
    author = "Gershtein, Yuri and Knapen, Simon and Redigolo, Diego",
    title = "{Probing naturally light singlets with a displaced vertex trigger}",
    eprint = "2012.07864",
    archivePrefix = "arXiv",
    primaryClass = "hep-ph",
    reportNumber = "CERN-TH-2020-207",
    doi = "10.1016/j.physletb.2021.136758",
    journal = "Phys. Lett. B",
    volume = "823",
    pages = "136758",
    year = "2021"
}

@article{ATLAS:2023swa,
    author = "Aad, Georges and others",
    collaboration = "ATLAS",
    title = "{Search for non-resonant production of semi-visible jets using Run 2 data in ATLAS}",
    eprint = "2305.18037",
    archivePrefix = "arXiv",
    primaryClass = "hep-ex",
    reportNumber = "CERN-EP-2023-084",
    doi = "10.1016/j.physletb.2023.138324",
    journal = "Phys. Lett. B",
    volume = "848",
    pages = "138324",
    year = "2024"
}

@article{Winkler:2018qyg,
    author = "Winkler, Martin Wolfgang",
    title = "{Decay and detection of a light scalar boson mixing with the Higgs boson}",
    eprint = "1809.01876",
    archivePrefix = "arXiv",
    primaryClass = "hep-ph",
    reportNumber = "NORDITA-2018-087",
    doi = "10.1103/PhysRevD.99.015018",
    journal = "Phys. Rev. D",
    volume = "99",
    number = "1",
    pages = "015018",
    year = "2019"
}

@article{Spira:1995rr,
    author = "Spira, M. and Djouadi, A. and Graudenz, D. and Zerwas, P. M.",
    title = "{Higgs boson production at the LHC}",
    eprint = "hep-ph/9504378",
    archivePrefix = "arXiv",
    reportNumber = "DESY-94-123, UDEM-GPP-TH-95-16, CERN-TH-95-30, CERN-TH-95-030",
    doi = "10.1016/0550-3213(95)00379-7",
    journal = "Nucl. Phys. B",
    volume = "453",
    pages = "17--82",
    year = "1995"
}

@article{Knapen:2021eip,
    author = "Knapen, Simon and Shelton, Jessie and Xu, Dong",
    title = "{Perturbative benchmark models for a dark shower search program}",
    eprint = "2103.01238",
    archivePrefix = "arXiv",
    primaryClass = "hep-ph",
    doi = "10.1103/PhysRevD.103.115013",
    journal = "Phys. Rev. D",
    volume = "103",
    number = "11",
    pages = "115013",
    year = "2021"
}

@article{Knapen:2016hky,
    author = "Knapen, Simon and Pagan Griso, Simone and Papucci, Michele and Robinson, Dean J.",
    title = "{Triggering Soft Bombs at the LHC}",
    eprint = "1612.00850",
    archivePrefix = "arXiv",
    primaryClass = "hep-ph",
    doi = "10.1007/JHEP08(2017)076",
    journal = "JHEP",
    volume = "08",
    pages = "076",
    year = "2017"
}

@article{Kulkarni:2024okx,
    author = {Kulkarni, Suchita and Masouminia, M. R. and Pl\"atzer, Simon and Stafford, Dominic},
    title = "{Dark sector showers and hadronisation in Herwig 7}",
    eprint = "2408.10044",
    archivePrefix = "arXiv",
    primaryClass = "hep-ph",
    reportNumber = "IPPP/24/54, IPPP/24/54; PUBDB-2024-06237",
    doi = "10.1140/epjc/s10052-024-13587-8",
    journal = "Eur. Phys. J. C",
    volume = "84",
    number = "11",
    pages = "1210",
    year = "2024"
}

@article{Cohen:2023mya,
    author = "Cohen, Timothy and Roloff, Jennifer and Scherb, Christiane",
    title = "{Dark sector showers in the Lund jet plane}",
    eprint = "2301.07732",
    archivePrefix = "arXiv",
    primaryClass = "hep-ph",
    reportNumber = "CERN-TH-2023-007",
    doi = "10.1103/PhysRevD.108.L031501",
    journal = "Phys. Rev. D",
    volume = "108",
    number = "3",
    pages = "L031501",
    year = "2023"
}

@article{Curtin:2022tou,
    author = "Curtin, David and Gemmell, Caleb and Verhaaren, Christopher B.",
    title = "{Simulating glueball production in Nf=0 QCD}",
    eprint = "2202.12899",
    archivePrefix = "arXiv",
    primaryClass = "hep-ph",
    doi = "10.1103/PhysRevD.106.075015",
    journal = "Phys. Rev. D",
    volume = "106",
    number = "7",
    pages = "075015",
    year = "2022"
}

@article{Forsyth:2026dmy,
    author = "Forsyth, Joshua and Low, Matthew and Tenney, Carson and Verhaaren, Christopher B.",
    title = "{Semi-visible Emerging Jets from Natural Quirks}",
    eprint = "2612.15708",
    archivePrefix = "arXiv",
    primaryClass = "hep-ph",
    month = "12",
    year = "2026"
}

@article{Adler:1969gk,
    author = "Adler, Stephen L.",
    title = "{Axial vector vertex in spinor electrodynamics}",
    doi = "10.1103/PhysRev.177.2426",
    journal = "Phys. Rev.",
    volume = "177",
    pages = "2426--2438",
    year = "1969"
}

@article{Bell:1969ts,
    author = "Bell, J. S. and Jackiw, R.",
    title = "{A PCAC puzzle: $\pi^0 \to \gamma \gamma$ in the $\sigma$ model}",
    doi = "10.1007/BF02823296",
    journal = "Nuovo Cim. A",
    volume = "60",
    pages = "47--61",
    year = "1969"
}

@article{Kulkarni:2025rsl,
    author = "Kulkarni, Suchita and Lockyer, Joshua and Strassler, Matthew J.",
    title = "{On the simulation of hidden parton showers in the conformal window}",
    eprint = "2502.18566",
    archivePrefix = "arXiv",
    primaryClass = "hep-ph",
    doi = "10.1007/JHEP09(2025)150",
    journal = "JHEP",
    volume = "09",
    pages = "150",
    year = "2025"
}

@article{CMS:2025fnr,
    author = "Hayrapetyan, Aram and others",
    collaboration = "CMS",
    title = "{Search for low-mass hidden-valley dark showers with non-prompt muon pairs in proton-proton collisions at $ \sqrt{s}=13 $ TeV}",
    eprint = "2511.11888",
    archivePrefix = "arXiv",
    primaryClass = "hep-ex",
    reportNumber = "CMS-EXO-24-008, CERN-EP-2025-241",
    doi = "10.1007/JHEP03(2026)189",
    journal = "JHEP",
    volume = "03",
    pages = "189",
    year = "2026"
}

@article{Cheng:2024hvq,
    author = "Cheng, Hsin-Chia and Jiang, Xu-Hui and Li, Lingfeng and Salvioni, Ennio",
    title = "{Dark showers from Z-dark Z' mixing}",
    eprint = "2401.08785",
    archivePrefix = "arXiv",
    primaryClass = "hep-ph",
    doi = "10.1007/JHEP04(2024)081",
    journal = "JHEP",
    volume = "04",
    pages = "081",
    year = "2024"
}

@article{Strassler:2006im,
    author = "Strassler, Matthew J. and Zurek, Kathryn M.",
    title = "{Echoes of a hidden valley at hadron colliders}",
    eprint = "hep-ph/0604261",
    archivePrefix = "arXiv",
    doi = "10.1016/j.physletb.2007.06.055",
    journal = "Phys. Lett. B",
    volume = "651",
    pages = "374--379",
    year = "2007"
}

@article{Cohen:2015toa,
    author = "Cohen, Timothy and Lisanti, Mariangela and Lou, Hou Keong",
    title = "{Semivisible Jets: Dark Matter Undercover at the LHC}",
    eprint = "1503.00009",
    archivePrefix = "arXiv",
    primaryClass = "hep-ph",
    doi = "10.1103/PhysRevLett.115.171804",
    journal = "Phys. Rev. Lett.",
    volume = "115",
    number = "17",
    pages = "171804",
    year = "2015"
}

@article{Bernreuther:2019pfb,
    author = {Bernreuther, Elias and Kahlhoefer, Felix and Kr\"amer, Michael and Tunney, Patrick},
    title = "{Strongly interacting dark sectors in the early Universe and at the LHC through a simplified portal}",
    eprint = "1907.04346",
    archivePrefix = "arXiv",
    primaryClass = "hep-ph",
    reportNumber = "TTK-19-25, P3H-19-019",
    doi = "10.1007/JHEP01(2020)162",
    journal = "JHEP",
    volume = "01",
    pages = "162",
    year = "2020"
}

@article{Cohen:2020afv,
    author = "Cohen, Timothy and Doss, Joel and Freytsis, Marat",
    title = "{Jet Substructure from Dark Sector Showers}",
    eprint = "2004.00631",
    archivePrefix = "arXiv",
    primaryClass = "hep-ph",
    doi = "10.1007/JHEP09(2020)118",
    journal = "JHEP",
    volume = "09",
    pages = "118",
    year = "2020"
}

@article{Kar:2020bws,
    author = "Kar, Deepak and Sinha, Sukanya",
    title = "{Exploring jet substructure in semi-visible jets}",
    eprint = "2007.11597",
    archivePrefix = "arXiv",
    primaryClass = "hep-ph",
    doi = "10.21468/SciPostPhys.10.4.084",
    journal = "SciPost Phys.",
    volume = "10",
    number = "4",
    pages = "084",
    year = "2021"
}

@article{Liu:2024rbe,
    author = "Liu, Bingxuan and Pedro, Kevin",
    title = "{Semi-visible jets + X: illuminating dark showers with radiation}",
    eprint = "2409.04741",
    archivePrefix = "arXiv",
    primaryClass = "hep-ph",
    reportNumber = "FERMILAB-PUB-24-0563-CSAID-PPD",
    doi = "10.1007/JHEP12(2024)105",
    journal = "JHEP",
    volume = "12",
    pages = "105",
    year = "2024"
}

@article{Buckley:2025hty,
    author = "Buckley, Andy and Butterworth, Jon and Corpe, Louie and Doglioni, Caterina and Kar, Deepak and Prat, Clarisse and Sinha, Sukanya and Wilson-Edwards, Danielle",
    title = "{Probing the sensitivity of semi-visible jets to current LHC measurements using the CONTUR toolkit}",
    eprint = "2502.11237",
    archivePrefix = "arXiv",
    primaryClass = "hep-ph",
    month = "2",
    year = "2025"
}

@article{CMS:2021dzg,
    author = "Tumasyan, Armen and others",
    collaboration = "CMS",
    title = "{Search for resonant production of strongly coupled dark matter in proton-proton collisions at 13 TeV}",
    eprint = "2112.11125",
    archivePrefix = "arXiv",
    primaryClass = "hep-ex",
    reportNumber = "CMS-EXO-19-020, CERN-EP-2021-252",
    doi = "10.1007/JHEP06(2022)156",
    journal = "JHEP",
    volume = "06",
    pages = "156",
    year = "2022"
}

@article{ATLAS:2025kuz,
    author = "Aad, Georges and others",
    collaboration = "ATLAS",
    title = "{Search for new physics in final states with semivisible jets or anomalous signatures using the ATLAS detector}",
    eprint = "2505.01634",
    archivePrefix = "arXiv",
    primaryClass = "hep-ex",
    reportNumber = "CERN-EP-2025-101",
    doi = "10.1103/44zp-mh1q",
    journal = "Phys. Rev. D",
    volume = "112",
    number = "1",
    pages = "012021",
    year = "2025"
}

@article{Barger:2009qs,
    author = "Barger, Vernon and Everett, Lisa L. and Jiang, Jing and Langacker, Paul and Liu, Tao and Wagner, Carlos E. M.",
    title = "{b ---{\ensuremath{>}} s Transitions in Family-dependent U(1)-prime Models}",
    eprint = "0906.3745",
    archivePrefix = "arXiv",
    primaryClass = "hep-ph",
    reportNumber = "ANL-HEP-PR-09-31, EFI-09-02, MADPH-09-1530",
    doi = "10.1088/1126-6708/2009/12/048",
    journal = "JHEP",
    volume = "12",
    pages = "048",
    year = "2009"
}

@article{FileviezPerez:2010gw,
    author = "Fileviez Perez, Pavel and Wise, Mark B.",
    title = "{Baryon and lepton number as local gauge symmetries}",
    eprint = "1002.1754",
    archivePrefix = "arXiv",
    primaryClass = "hep-ph",
    doi = "10.1103/PhysRevD.82.079901",
    journal = "Phys. Rev. D",
    volume = "82",
    pages = "011901",
    year = "2010",
    note = "[Erratum: Phys.Rev.D 82, 079901 (2010)]"
}

@article{FileviezPerez:2011pt,
    author = "Fileviez Perez, Pavel and Wise, Mark B.",
    title = "{Breaking Local Baryon and Lepton Number at the TeV Scale}",
    eprint = "1106.0343",
    archivePrefix = "arXiv",
    primaryClass = "hep-ph",
    doi = "10.1007/JHEP08(2011)068",
    journal = "JHEP",
    volume = "08",
    pages = "068",
    year = "2011"
}

@article{Duerr:2013dza,
    author = "Duerr, Michael and Fileviez Perez, Pavel and Wise, Mark B.",
    title = "{Gauge Theory for Baryon and Lepton Numbers with Leptoquarks}",
    eprint = "1304.0576",
    archivePrefix = "arXiv",
    primaryClass = "hep-ph",
    doi = "10.1103/PhysRevLett.110.231801",
    journal = "Phys. Rev. Lett.",
    volume = "110",
    pages = "231801",
    year = "2013"
}

@article{FileviezPerez:2014lnj,
    author = "Fileviez Perez, Pavel and Ohmer, Sebastian and Patel, Hiren H.",
    title = "{Minimal Theory for Lepto-Baryons}",
    eprint = "1403.8029",
    archivePrefix = "arXiv",
    primaryClass = "hep-ph",
    doi = "10.1016/j.physletb.2014.06.057",
    journal = "Phys. Lett. B",
    volume = "735",
    pages = "283--287",
    year = "2014"
}

@article{Butterworth:2024eyr,
    author = "Butterworth, Jon and Debnath, Hridoy and Fileviez Perez, Pavel and Yeh, Yoran",
    title = "{Dark matter from anomaly cancellation at the LHC}",
    eprint = "2405.03749",
    archivePrefix = "arXiv",
    primaryClass = "hep-ph",
    reportNumber = "MCNET-24-15",
    doi = "10.1103/PhysRevD.110.075001",
    journal = "Phys. Rev. D",
    volume = "110",
    number = "7",
    pages = "075001",
    year = "2024"
}

@article{FileviezPerez:2024fzc,
    author = "Fileviez Perez, Pavel",
    title = "{Lepton and baryon numbers as local gauge symmetries}",
    eprint = "2406.06866",
    archivePrefix = "arXiv",
    primaryClass = "hep-ph",
    doi = "10.1103/PhysRevD.110.035018",
    journal = "Phys. Rev. D",
    volume = "110",
    number = "3",
    pages = "035018",
    year = "2024"
}

@article{Debnath:2024cil,
    author = "Debnath, Hridoy and Fileviez Perez, Pavel and Gonzalez-Quesada, Kevin",
    title = "{Gamma lines and dark matter from anomaly cancellation}",
    eprint = "2409.17976",
    archivePrefix = "arXiv",
    primaryClass = "hep-ph",
    doi = "10.1103/PhysRevD.111.055027",
    journal = "Phys. Rev. D",
    volume = "111",
    number = "5",
    pages = "055027",
    year = "2025"
}

@article{Butterworth:2025asm,
    author = "Butterworth, Jon and Debnath, Hridoy and Egan, Joseph and Fileviez Perez, Pavel",
    title = "{Local baryon number at the LHC}",
    eprint = "2505.06341",
    archivePrefix = "arXiv",
    primaryClass = "hep-ph",
    doi = "10.1103/2wbm-g6yv",
    journal = "Phys. Rev. D",
    volume = "112",
    number = "1",
    pages = "015012",
    year = "2025"
}

@article{Dobrescu:2015asa,
    author = "Dobrescu, Bogdan A.",
    title = "{Leptophobic Boson Signals with Leptons, Jets and Missing Energy}",
    eprint = "1506.04435",
    archivePrefix = "arXiv",
    primaryClass = "hep-ph",
    reportNumber = "FERMILAB-PUB-15-259-T",
    month = "6",
    year = "2015"
}

@article{Fox:2011qd,
    author = "Fox, Patrick J. and Liu, Jia and Tucker-Smith, David and Weiner, Neal",
    title = "{An Effective Z'}",
    eprint = "1104.4127",
    archivePrefix = "arXiv",
    primaryClass = "hep-ph",
    reportNumber = "FERMILAB-PUB-11-179-T",
    doi = "10.1103/PhysRevD.84.115006",
    journal = "Phys. Rev. D",
    volume = "84",
    pages = "115006",
    year = "2011"
}

@article{Schwaller:2015gea,
    author = "Schwaller, Pedro and Stolarski, Daniel and Weiler, Andreas",
    title = "{Emerging Jets}",
    eprint = "1502.05409",
    archivePrefix = "arXiv",
    primaryClass = "hep-ph",
    reportNumber = "CERN-PH-TH-2015-031, DESY-15-026",
    doi = "10.1007/JHEP05(2015)059",
    journal = "JHEP",
    volume = "05",
    pages = "059",
    year = "2015"
}

@article{Renner:2018fhh,
    author = "Renner, Sophie and Schwaller, Pedro",
    title = "{A flavoured dark sector}",
    eprint = "1803.08080",
    archivePrefix = "arXiv",
    primaryClass = "hep-ph",
    doi = "10.1007/JHEP08(2018)052",
    journal = "JHEP",
    volume = "08",
    pages = "052",
    year = "2018"
}

@article{Mies:2020mzw,
    author = "Mies, Hanna and Scherb, Christiane and Schwaller, Pedro",
    title = "{Collider constraints on dark mediators}",
    eprint = "2011.13990",
    archivePrefix = "arXiv",
    primaryClass = "hep-ph",
    reportNumber = "MITP/20-068,P3H-20-069,TTK-20-41",
    doi = "10.1007/JHEP04(2021)049",
    journal = "JHEP",
    volume = "04",
    pages = "049",
    year = "2021"
}

@article{Carrasco:2023loy,
    author = "Carrasco, Juliana and Zurita, Jos{\'e}",
    title = "{Emerging jet probes of strongly interacting dark sectors}",
    eprint = "2307.04847",
    archivePrefix = "arXiv",
    primaryClass = "hep-ph",
    doi = "10.1007/JHEP01(2024)034",
    journal = "JHEP",
    volume = "01",
    pages = "034",
    year = "2024"
}

@article{Cohen:2017pzm,
    author = "Cohen, Timothy and Lisanti, Mariangela and Lou, Hou Keong and Mishra-Sharma, Siddharth",
    title = "{LHC Searches for Dark Sector Showers}",
    eprint = "1707.05326",
    archivePrefix = "arXiv",
    primaryClass = "hep-ph",
    reportNumber = "PUPT-2529",
    doi = "10.1007/JHEP11(2017)196",
    journal = "JHEP",
    volume = "11",
    pages = "196",
    year = "2017"
}

@article{Carmona:2024tkg,
    author = "Carmona, Adrian and Elahi, Fatemeh and Scherb, Christiane and Schwaller, Pedro",
    title = "{Dark showers from sneaky dark matter}",
    eprint = "2411.15073",
    archivePrefix = "arXiv",
    primaryClass = "hep-ph",
    reportNumber = "MITP/24-083",
    doi = "10.1007/JHEP06(2025)198",
    journal = "JHEP",
    volume = "06",
    pages = "198",
    year = "2025"
}

@article{Kar:2022hxn,
    author = "Kar, Deepak and Nzuza, Wandile and Sinha, Sukanya",
    title = "{2B or not $^{2}$B, a study of bottom-quark-philic semi-visible jets}",
    eprint = "2207.01885",
    archivePrefix = "arXiv",
    primaryClass = "hep-ph",
    doi = "10.21468/SciPostPhysCore.7.4.071",
    journal = "SciPost Phys. Core",
    volume = "7",
    pages = "071",
    year = "2024"
}

@article{Canelli:2021aps,
    author = "Canelli, Florencia and de Cosa, Annapaola and Pottier, Luc Le and Niedziela, Jeremi and Pedro, Kevin and Pierini, Maurizio",
    title = "{Autoencoders for semivisible jet detection}",
    eprint = "2112.02864",
    archivePrefix = "arXiv",
    primaryClass = "hep-ph",
    doi = "10.1007/JHEP02(2022)074",
    journal = "JHEP",
    volume = "02",
    pages = "074",
    year = "2022"
}

@inproceedings{Beauchesne:2021qrw,
    author = "Beauchesne, Hugues and Grilli di Cortona, Giovanni",
    title = "{Event-level variables for semivisible jets using anomalous jet tagging}",
    booktitle = "{Snowmass 2021}",
    eprint = "2111.12156",
    archivePrefix = "arXiv",
    primaryClass = "hep-ph",
    month = "11",
    year = "2021"
}

@article{Faucett:2022zie,
    author = "Faucett, Taylor and Hsu, Shih-Chieh and Whiteson, Daniel",
    title = "{Learning to identify semi-visible jets}",
    eprint = "2208.10062",
    archivePrefix = "arXiv",
    primaryClass = "hep-ph",
    doi = "10.1007/JHEP12(2022)132",
    journal = "JHEP",
    volume = "12",
    pages = "132",
    year = "2022"
}

@article{Bai:2023yyy,
    author = "Bai, Kehang and Mastandrea, Radha and Nachman, Benjamin",
    title = "{Non-resonant anomaly detection with background extrapolation}",
    eprint = "2311.12924",
    archivePrefix = "arXiv",
    primaryClass = "hep-ph",
    doi = "10.1007/JHEP04(2024)059",
    journal = "JHEP",
    volume = "04",
    pages = "059",
    year = "2024"
}

@article{Favaro:2023xdl,
    author = {Favaro, Luigi and Kr{\"a}mer, Michael and Modak, Tanmoy and Plehn, Tilman and R{\"u}schkamp, Jan},
    title = "{Semi-visible jets, energy-based models, and self-supervision}",
    eprint = "2312.03067",
    archivePrefix = "arXiv",
    primaryClass = "hep-ph",
    doi = "10.21468/SciPostPhys.18.2.042",
    journal = "SciPost Phys.",
    volume = "18",
    number = "2",
    pages = "042",
    year = "2025"
}

@article{Lu:2023gjk,
    author = "Lu, Chih-Ting and Lv, Huifang and Shen, Wei and Wu, Lei and Zhang, Jia",
    title = "{Probing dark QCD sector through the Higgs portal with machine learning at the LHC}",
    eprint = "2304.03237",
    archivePrefix = "arXiv",
    primaryClass = "hep-ph",
    doi = "10.1007/JHEP08(2023)187",
    journal = "JHEP",
    volume = "08",
    pages = "187",
    year = "2023"
}

@article{Li:2026jop,
    author = "Li, Jinmian and Pei, Junle and Zhang, Rao",
    title = "{Disentangling Dark Gauge Symmetries with Deep Learning on the Lund Jet Plane}",
    eprint = "2606.25513",
    archivePrefix = "arXiv",
    primaryClass = "hep-ph",
    month = "6",
    year = "2026"
}

@article{Buschmann:2015awa,
    author = "Buschmann, Malte and Kopp, Joachim and Liu, Jia and Machado, Pedro A. N.",
    title = "{Lepton Jets from Radiating Dark Matter}",
    eprint = "1505.07459",
    archivePrefix = "arXiv",
    primaryClass = "hep-ph",
    reportNumber = "MITP-15-036, IFT-UAM-CSIC-15-047, FTUAM-15-13",
    doi = "10.1007/JHEP07(2015)045",
    journal = "JHEP",
    volume = "07",
    pages = "045",
    year = "2015"
}

@article{Asadi:2026mip,
    author = "Asadi, Pouya and Batz, Austin and Kribs, Graham D.",
    title = "{Rich Phenomenology from Simple Ingredients: A Review of Confining Dark Sectors}",
    eprint = "2606.30760",
    archivePrefix = "arXiv",
    primaryClass = "hep-ph",
    reportNumber = "CERN-TH-2026-156",
    month = "6",
    year = "2026"
}

@article{Albouy:2022cin,
    author = "Albouy, Guillaume and others",
    title = "{Theory, phenomenology, and experimental avenues for dark showers: a Snowmass 2021 report}",
    eprint = "2203.09503",
    archivePrefix = "arXiv",
    primaryClass = "hep-ph",
    reportNumber = "FERMILAB-PUB-22-303-PPD-SCD-T",
    doi = "10.1140/epjc/s10052-022-11048-8",
    journal = "Eur. Phys. J. C",
    volume = "82",
    number = "12",
    pages = "1132",
    year = "2022"
}

@article{Beauchesne:2022phk,
    author = "Beauchesne, Hugues and Cazzaniga, Cesare and de Cosa, Annapaola and Doglioni, Caterina and Fitschen, Tobias and di Cortona, Giovanni Grilli and Zhou, Ziyuan",
    title = "{Uncovering tau leptons-enriched semi-visible jets at the LHC}",
    eprint = "2212.11523",
    archivePrefix = "arXiv",
    primaryClass = "hep-ph",
    doi = "10.1140/epjc/s10052-023-11775-6",
    journal = "Eur. Phys. J. C",
    volume = "83",
    number = "7",
    pages = "599",
    year = "2023"
}

@article{Cazzaniga:2022hxl,
    author = "Cazzaniga, Cesare and de Cosa, Annapaola",
    title = "{Leptons lurking in semi-visible jets at the LHC}",
    eprint = "2206.03909",
    archivePrefix = "arXiv",
    primaryClass = "hep-ph",
    doi = "10.1140/epjc/s10052-022-10775-2",
    journal = "Eur. Phys. J. C",
    volume = "82",
    number = "9",
    pages = "793",
    year = "2022"
}

@article{CMS:2026ivr,
    author = "Gevorgyan, Arzunik and others",
    collaboration = "CMS",
    title = "{Search for resonant production of lepton-enriched semivisible jets in proton-proton collisions at $\sqrt{s}$ = 13 TeV}",
    eprint = "2608.05323",
    archivePrefix = "arXiv",
    primaryClass = "hep-ex",
    reportNumber = "CMS-EXO-24-029, CERN-EP-2026-198",
    month = "8",
    year = "2026"
}

@article{Agrawal:2014aoa,
    author = "Agrawal, Prateek and Blanke, Monika and Gemmler, Katrin",
    title = "{Flavored Dark Matter beyond Minimal Flavor Violation}",
    eprint = "1405.6709",
    archivePrefix = "arXiv",
    primaryClass = "hep-ph",
    reportNumber = "CERN-PH-TH-2014-098, FERMILAB-PUB-14-141-T",
    doi = "10.1007/JHEP10(2014)072",
    journal = "JHEP",
    volume = "10",
    pages = "072",
    year = "2014"
}

@article{DallaValleGarcia:2023xhh,
    author = "Dalla Valle Garcia, Giovani and Kahlhoefer, Felix and Ovchynnikov, Maksym and Zaporozhchenko, Andrii",
    title = "{Phenomenology of axionlike particles with universal fermion couplings revisited}",
    eprint = "2310.03524",
    archivePrefix = "arXiv",
    primaryClass = "hep-ph",
    reportNumber = "TTP23-042, P3H-23-070",
    doi = "10.1103/PhysRevD.109.055042",
    journal = "Phys. Rev. D",
    volume = "109",
    number = "5",
    pages = "055042",
    year = "2024"
}

@article{Balkin:2025enj,
    author = "Balkin, Reuven and Coren, Ta'el and Soreq, Yotam and Williams, Mike",
    title = "{A covariant description of the interactions of axion-like particles and hadrons}",
    eprint = "2506.15637",
    archivePrefix = "arXiv",
    primaryClass = "hep-ph",
    doi = "10.1007/JHEP03(2026)086",
    journal = "JHEP",
    volume = "03",
    pages = "086",
    year = "2026"
}

@article{Carrasco:2025bct,
    author = "Carrasco, Juliana and Kulkarni, Suchita and Liu, Wei and Lockyer, Joshua and Zurita, Jose",
    title = "{Semi-visible emerging jets}",
    eprint = "2511.02918",
    archivePrefix = "arXiv",
    primaryClass = "hep-ph",
    doi = "10.1007/JHEP07(2026)219",
    journal = "JHEP",
    volume = "07",
    pages = "219",
    year = "2026"
}

@article{Chivukula:1987py,
    author = "Chivukula, R. Sekhar and Georgi, Howard",
    title = "{Composite Technicolor Standard Model}",
    reportNumber = "BUHEP-87-2, HUTP-87/A003",
    doi = "10.1016/0370-2693(87)90713-1",
    journal = "Phys. Lett. B",
    volume = "188",
    pages = "99--104",
    year = "1987"
}

@article{Kar:2026yzj,
    author = "Kar, Deepak and Scherb, Christiane and Schwaller, Pedro and Sinha, Sukanya",
    title = "{Semi-visible Jets from Sneaky Dark Matter}",
    eprint = "2609.13438",
    archivePrefix = "arXiv",
    primaryClass = "hep-ph",
    month = "9",
    year = "2026"
}

@article{Kamada:2021cow,
    author = "Kamada, Ayuki and Kuwahara, Takumi",
    title = "{LHC lifetime frontier and visible decay searches in composite asymmetric dark matter models}",
    eprint = "2112.01202",
    archivePrefix = "arXiv",
    primaryClass = "hep-ph",
    doi = "10.1007/JHEP03(2022)176",
    journal = "JHEP",
    volume = "03",
    pages = "176",
    year = "2022"
}

@article{Demir:2002gg,
    author = "Demir, Durmus A. and Pospelov, Maxim and Ritz, Adam",
    title = "{Hadronic EDMs, the Weinberg operator, and light gluinos}",
    eprint = "hep-ph/0208257",
    archivePrefix = "arXiv",
    doi = "10.1103/PhysRevD.67.015007",
    journal = "Phys. Rev. D",
    volume = "67",
    pages = "015007",
    year = "2003"
}

@article{Weinberg:1989dx,
    author = "Weinberg, Steven",
    title = "{Larger Higgs Exchange Terms in the Neutron Electric Dipole Moment}",
    reportNumber = "UTTG-30-89",
    doi = "10.1103/PhysRevLett.63.2333",
    journal = "Phys. Rev. Lett.",
    volume = "63",
    pages = "2333",
    year = "1989"
}

@article{Ilten:2018crw,
    author = "Ilten, Philip and Soreq, Yotam and Williams, Mike and Xue, Wei",
    title = "{Serendipity in dark photon searches}",
    eprint = "1801.04847",
    archivePrefix = "arXiv",
    primaryClass = "hep-ph",
    reportNumber = "MIT-CTP/4976, CERN-TH-2017-282, MIT-CTP-4976",
    doi = "10.1007/JHEP06(2018)004",
    journal = "JHEP",
    volume = "06",
    pages = "004",
    year = "2018"
}

@article{Berlin:2018tvf,
    author = "Berlin, Asher and Blinov, Nikita and Gori, Stefania and Schuster, Philip and Toro, Natalia",
    title = "{Cosmology and Accelerator Tests of Strongly Interacting Dark Matter}",
    eprint = "1801.05805",
    archivePrefix = "arXiv",
    primaryClass = "hep-ph",
    reportNumber = "SLAC-PUB-17135",
    doi = "10.1103/PhysRevD.97.055033",
    journal = "Phys. Rev. D",
    volume = "97",
    number = "5",
    pages = "055033",
    year = "2018"
}

@article{ATLAS:2025okg,
    author = "Aad, Georges and others",
    collaboration = "ATLAS",
    title = "{Search for electroweak-scale dijet resonances using trigger-level analysis with the ATLAS detector in 132{\,}{\,}fb-1 of pp collisions at s=13{\,}{\,}TeV}",
    eprint = "2509.01219",
    archivePrefix = "arXiv",
    primaryClass = "hep-ex",
    reportNumber = "CERN-EP-2025-194",
    doi = "10.1103/15p2-bkg8",
    journal = "Phys. Rev. D",
    volume = "112",
    number = "9",
    pages = "092015",
    year = "2025"
}

@article{Cazzaniga:2024mmv,
    author = "Cazzaniga, Cesare and Russo, Alessandro and Sitti, Emre and de Cosa, Annapaola",
    title = "{Phenomenology of photons-enriched semi-visible jets}",
    eprint = "2407.08276",
    archivePrefix = "arXiv",
    primaryClass = "hep-ph",
    doi = "10.1140/epjc/s10052-024-13613-9",
    journal = "Eur. Phys. J. C",
    volume = "84",
    number = "11",
    pages = "1223",
    year = "2024"
}

@article{Han:2007ae,
    author = "Han, Tao and Si, Zongguo and Zurek, Kathryn M. and Strassler, Matthew J.",
    title = "{Phenomenology of hidden valleys at hadron colliders}",
    eprint = "0712.2041",
    archivePrefix = "arXiv",
    primaryClass = "hep-ph",
    reportNumber = "MADPH-07-1502, SDU-HEP-071201, RUNHETC-2007-31",
    doi = "10.1088/1126-6708/2008/07/008",
    journal = "JHEP",
    volume = "07",
    pages = "008",
    year = "2008"
}

@article{Batz:2023zef,
    author = "Batz, Austin and Cohen, Timothy and Curtin, David and Gemmell, Caleb and Kribs, Graham D.",
    title = "{Dark sector glueballs at the LHC}",
    eprint = "2310.13731",
    archivePrefix = "arXiv",
    primaryClass = "hep-ph",
    reportNumber = "CERN-TH-2023-194",
    doi = "10.1007/JHEP04(2024)070",
    journal = "JHEP",
    volume = "04",
    pages = "070",
    year = "2024"
}

@article{Harnik:2008ax,
    author = "Harnik, Roni and Wizansky, Tommer",
    title = "{Signals of New Physics in the Underlying Event}",
    eprint = "0810.3948",
    archivePrefix = "arXiv",
    primaryClass = "hep-ph",
    reportNumber = "SLAC-PUB-13483, SU-ITP-26-08",
    doi = "10.1103/PhysRevD.80.075015",
    journal = "Phys. Rev. D",
    volume = "80",
    pages = "075015",
    year = "2009"
}

@article{Strassler:2006ri,
    author = "Strassler, Matthew J. and Zurek, Kathryn M.",
    title = "{Discovering the Higgs through highly-displaced vertices}",
    eprint = "hep-ph/0605193",
    archivePrefix = "arXiv",
    doi = "10.1016/j.physletb.2008.02.008",
    journal = "Phys. Lett. B",
    volume = "661",
    pages = "263--267",
    year = "2008"
}

@article{Alfano:2025non,
    author = "Alfano, Anja and Evans, Nick and Kulkarni, Suchita and Porod, Werner",
    title = "{Surveying the theory space of pion dark matter}",
    eprint = "2509.04892",
    archivePrefix = "arXiv",
    primaryClass = "hep-ph",
    doi = "10.1007/JHEP05(2026)199",
    journal = "JHEP",
    volume = "05",
    pages = "199",
    year = "2026"
}

@article{Antipin:2015xia,
    author = "Antipin, Oleg and Redi, Michele and Strumia, Alessandro and Vigiani, Elena",
    title = "{Accidental Composite Dark Matter}",
    eprint = "1503.08749",
    archivePrefix = "arXiv",
    primaryClass = "hep-ph",
    reportNumber = "IFTP-TH-2015",
    doi = "10.1007/JHEP07(2015)039",
    journal = "JHEP",
    volume = "07",
    pages = "039",
    year = "2015"
}

@article{Juknevich:2009gg,
    author = "Juknevich, Jose E.",
    title = "{Pure-glue hidden valleys through the Higgs portal}",
    eprint = "0911.5616",
    archivePrefix = "arXiv",
    primaryClass = "hep-ph",
    reportNumber = "RUNHETC-2009-25",
    doi = "10.1007/JHEP08(2010)121",
    journal = "JHEP",
    volume = "08",
    pages = "121",
    year = "2010"
}

@article{Juknevich:2009ji,
    author = "Juknevich, Jose E. and Melnikov, Dmitry and Strassler, Matthew J.",
    title = "{A Pure-Glue Hidden Valley I. States and Decays}",
    eprint = "0903.0883",
    archivePrefix = "arXiv",
    primaryClass = "hep-ph",
    reportNumber = "RUNHETC-2008-18, TAUP-2890-08, ITEP-TH-45-08",
    doi = "10.1088/1126-6708/2009/07/055",
    journal = "JHEP",
    volume = "07",
    pages = "055",
    year = "2009"
}

@article{Kilic:2009mi,
    author = "Kilic, Can and Okui, Takemichi and Sundrum, Raman",
    title = "{Vectorlike Confinement at the LHC}",
    eprint = "0906.0577",
    archivePrefix = "arXiv",
    primaryClass = "hep-ph",
    reportNumber = "UMD-PP-09-037",
    doi = "10.1007/JHEP02(2010)018",
    journal = "JHEP",
    volume = "02",
    pages = "018",
    year = "2010"
}

@article{Kribs:2018ilo,
    author = "Kribs, Graham D. and Martin, Adam and Ostdiek, Bryan and Tong, Tom",
    title = "{Dark Mesons at the LHC}",
    eprint = "1809.10184",
    archivePrefix = "arXiv",
    primaryClass = "hep-ph",
    doi = "10.1007/JHEP07(2019)133",
    journal = "JHEP",
    volume = "07",
    pages = "133",
    year = "2019"
}

@article{Kribs:2018oad,
    author = "Kribs, Graham D. and Martin, Adam and Tong, Tom",
    title = "{Effective Theories of Dark Mesons with Custodial Symmetry}",
    eprint = "1809.10183",
    archivePrefix = "arXiv",
    primaryClass = "hep-ph",
    doi = "10.1007/JHEP08(2019)020",
    journal = "JHEP",
    volume = "08",
    pages = "020",
    year = "2019"
}

@article{Beauchesne:2017yhh,
    author = "Beauchesne, Hugues and Bertuzzo, Enrico and Grilli Di Cortona, Giovanni and Tabrizi, Zahra",
    title = "{Collider phenomenology of Hidden Valley mediators of spin 0 or 1/2 with semivisible jets}",
    eprint = "1712.07160",
    archivePrefix = "arXiv",
    primaryClass = "hep-ph",
    doi = "10.1007/JHEP08(2018)030",
    journal = "JHEP",
    volume = "08",
    pages = "030",
    year = "2018"
}

@article{Beauchesne:2018myj,
    author = "Beauchesne, Hugues and Bertuzzo, Enrico and Grilli Di Cortona, Giovanni",
    title = "{Dark matter in Hidden Valley models with stable and unstable light dark mesons}",
    eprint = "1809.10152",
    archivePrefix = "arXiv",
    primaryClass = "hep-ph",
    doi = "10.1007/JHEP04(2019)118",
    journal = "JHEP",
    volume = "04",
    pages = "118",
    year = "2019"
}

@article{Beauchesne:2019ato,
    author = "Beauchesne, Hugues and Grilli di Cortona, Giovanni",
    title = "{Classification of dark pion multiplets as dark matter candidates and collider phenomenology}",
    eprint = "1910.10724",
    archivePrefix = "arXiv",
    primaryClass = "hep-ph",
    doi = "10.1007/JHEP02(2020)196",
    journal = "JHEP",
    volume = "02",
    pages = "196",
    year = "2020"
}

@article{Bensalem:2021qtj,
    author = "Bensalem, Wafia and Stolarski, Daniel",
    title = "{Flavor and CP violation from a QCD-like hidden sector}",
    eprint = "2111.05515",
    archivePrefix = "arXiv",
    primaryClass = "hep-ph",
    doi = "10.1007/JHEP02(2022)011",
    journal = "JHEP",
    volume = "02",
    pages = "011",
    year = "2022"
}

@article{Cheng:2019yai,
    author = "Cheng, Hsin-Chia and Li, Lingfeng and Salvioni, Ennio and Verhaaren, Christopher B.",
    title = "{Light Hidden Mesons through the Z Portal}",
    eprint = "1906.02198",
    archivePrefix = "arXiv",
    primaryClass = "hep-ph",
    reportNumber = "TUM-HEP-1203-19",
    doi = "10.1007/JHEP11(2019)031",
    journal = "JHEP",
    volume = "11",
    pages = "031",
    year = "2019"
}

@article{Cheng:2021kjg,
    author = "Cheng, Hsin-Chia and Li, Lingfeng and Salvioni, Ennio",
    title = "{A theory of dark pions}",
    eprint = "2110.10691",
    archivePrefix = "arXiv",
    primaryClass = "hep-ph",
    reportNumber = "CERN-TH-2021-150",
    doi = "10.1007/JHEP01(2022)122",
    journal = "JHEP",
    volume = "01",
    pages = "122",
    year = "2022"
}

@article{Cheng:2024aco,
    author = "Cheng, Hsin-Chia and Jiang, Xu-Hui and Li, Lingfeng",
    title = "{Phenomenology of electroweak portal dark showers: high energy direct probes and low energy complementarity}",
    eprint = "2408.13304",
    archivePrefix = "arXiv",
    primaryClass = "hep-ph",
    doi = "10.1007/JHEP01(2025)149",
    journal = "JHEP",
    volume = "01",
    pages = "149",
    year = "2025"
}

@article{DAmbrosio:2002vsn,
    author = "D'Ambrosio, G. and Giudice, G. F. and Isidori, G. and Strumia, A.",
    title = "{Minimal flavor violation: An Effective field theory approach}",
    eprint = "hep-ph/0207036",
    archivePrefix = "arXiv",
    reportNumber = "CERN-TH-2002-147, IFUP-TH-2002-17",
    doi = "10.1016/S0550-3213(02)00836-2",
    journal = "Nucl. Phys. B",
    volume = "645",
    pages = "155--187",
    year = "2002"
}

@article{Gasser:1983yg,
    author = "Gasser, J. and Leutwyler, H.",
    title = "{Chiral Perturbation Theory to One Loop}",
    reportNumber = "CERN-TH-3689",
    doi = "10.1016/0003-4916(84)90242-2",
    journal = "Annals Phys.",
    volume = "158",
    pages = "142",
    year = "1984"
}

@article{Li:2019ulz,
    author = "Li, Lingfeng and Tsai, Yuhsin",
    title = "{Detector-size Upper Bounds on Dark Hadron Lifetime from Cosmology}",
    eprint = "1901.09936",
    archivePrefix = "arXiv",
    primaryClass = "hep-ph",
    doi = "10.1007/JHEP05(2019)072",
    journal = "JHEP",
    volume = "05",
    pages = "072",
    year = "2019"
}

@article{Bernreuther:2020vhm,
    author = {Bernreuther, Elias and Finke, Thorben and Kahlhoefer, Felix and Kr{\"a}mer, Michael and M{\"u}ck, Alexander},
    title = "{Casting a graph net to catch dark showers}",
    eprint = "2006.08639",
    archivePrefix = "arXiv",
    primaryClass = "hep-ph",
    reportNumber = "TTK-20-17, P3H-20-025",
    doi = "10.21468/SciPostPhys.10.2.046",
    journal = "SciPost Phys.",
    volume = "10",
    number = "2",
    pages = "046",
    year = "2021"
}

@article{Park:2017rfb,
    author = "Park, Myeonghun and Zhang, Mengchao",
    title = "{Tagging a jet from a dark sector with Jet-substructures at colliders}",
    eprint = "1712.09279",
    archivePrefix = "arXiv",
    primaryClass = "hep-ph",
    doi = "10.1103/PhysRevD.100.115009",
    journal = "Phys. Rev. D",
    volume = "100",
    number = "11",
    pages = "115009",
    year = "2019"
}

@article{Li:2026rfq,
    author = "Li, Yin and Wang, Jian Bin and Xie, Jia Qi and Xu, Kai Rong and Ye, Rui Han and Huang, Zi Huan and Liu, Bingxuan",
    title = "{Reconstructing the invisible fraction of semivisible jets in ISR-boosted events via neural network regression}",
    eprint = "2604.20456",
    archivePrefix = "arXiv",
    primaryClass = "hep-ph",
    doi = "10.1103/hbxx-5f3k",
    journal = "Phys. Rev. D",
    volume = "114",
    number = "5",
    pages = "056017",
    year = "2026"
}

@article{Carloni:2010tw,
    author = "Carloni, Lisa and Sjostrand, Torbjorn",
    title = "{Visible Effects of Invisible Hidden Valley Radiation}",
    eprint = "1006.2911",
    archivePrefix = "arXiv",
    primaryClass = "hep-ph",
    reportNumber = "LU-TP-10-17, MCNET-10-11",
    doi = "10.1007/JHEP09(2010)105",
    journal = "JHEP",
    volume = "09",
    pages = "105",
    year = "2010"
}

@article{Carloni:2011kk,
    author = "Carloni, Lisa and Rathsman, Johan and Sjostrand, Torbjorn",
    title = "{Discerning Secluded Sector gauge structures}",
    eprint = "1102.3795",
    archivePrefix = "arXiv",
    primaryClass = "hep-ph",
    reportNumber = "LU-TP-11-09, MCNET-11-06",
    doi = "10.1007/JHEP04(2011)091",
    journal = "JHEP",
    volume = "04",
    pages = "091",
    year = "2011"
}

@article{Patt:2006fw,
    author = "Patt, Brian and Wilczek, Frank",
    title = "{Higgs-field portal into hidden sectors}",
    eprint = "hep-ph/0605188",
    archivePrefix = "arXiv",
    reportNumber = "MIT-CTP-3745",
    month = "5",
    year = "2006"
}

@article{Chen:2025btv,
    author = "Chen, Wanyun and Lu, Chih-Ting and Shen, Hanxin",
    title = "{Probing gluons-enriched dark jets from Higgs boson exotic decays at the LHC}",
    eprint = "2512.24814",
    archivePrefix = "arXiv",
    primaryClass = "hep-ph",
    doi = "10.1007/JHEP07(2026)017",
    journal = "JHEP",
    volume = "07",
    pages = "17",
    year = "2026"
}

@article{Holdom:1985ag,
    author = "Holdom, Bob",
    title = "{Two U(1)'s and Epsilon Charge Shifts}",
    reportNumber = "UTPT-85-30",
    doi = "10.1016/0370-2693(86)91377-8",
    journal = "Phys. Lett. B",
    volume = "166",
    pages = "196--198",
    year = "1986"
}

@article{Lavoura:1992np,
    author = "Lavoura, L. and Silva, Joao P.",
    title = "{The Oblique corrections from vector - like singlet and doublet quarks}",
    reportNumber = "DOE-ER-40682-23",
    doi = "10.1103/PhysRevD.47.2046",
    journal = "Phys. Rev. D",
    volume = "47",
    pages = "2046--2057",
    year = "1993"
}

@article{Aguilar-Saavedra:2013qpa,
    author = "Aguilar-Saavedra, J. A. and Benbrik, R. and Heinemeyer, S. and P{\'e}rez-Victoria, M.",
    title = "{Handbook of vectorlike quarks: Mixing and single production}",
    eprint = "1306.0572",
    archivePrefix = "arXiv",
    primaryClass = "hep-ph",
    doi = "10.1103/PhysRevD.88.094010",
    journal = "Phys. Rev. D",
    volume = "88",
    number = "9",
    pages = "094010",
    year = "2013"
}

@article{Ellis:2017tkh,
    author = "Ellis, John and Fairbairn, Malcolm and Tunney, Patrick",
    title = "{Anomaly-Free Dark Matter Models are not so Simple}",
    eprint = "1704.03850",
    archivePrefix = "arXiv",
    primaryClass = "hep-ph",
    reportNumber = "KCL-PH-TH-2017-21, CERN-TH-2017-084",
    doi = "10.1007/JHEP08(2017)053",
    journal = "JHEP",
    volume = "08",
    pages = "053",
    year = "2017"
}

@article{Ismail:2017ulg,
    author = "Ismail, Ahmed and Katz, Andrey and Racco, Davide",
    title = "{On dark matter interactions with the Standard Model through an anomalous $Z′$}",
    eprint = "1707.00709",
    archivePrefix = "arXiv",
    primaryClass = "hep-ph",
    reportNumber = "CERN-TH-2017-142, PITT-PACC-1705",
    doi = "10.1007/JHEP10(2017)165",
    journal = "JHEP",
    volume = "10",
    pages = "165",
    year = "2017"
}

@article{Pierce:2017taw,
    author = "Pierce, Aaron and Shakya, Bibhushan and Tsai, Yuhsin and Zhao, Yue",
    title = "{Searching for confining hidden valleys at LHCb, ATLAS, and CMS}",
    eprint = "1708.05389",
    archivePrefix = "arXiv",
    primaryClass = "hep-ph",
    reportNumber = "MCTP-17-13, PP-017-28",
    doi = "10.1103/PhysRevD.97.095033",
    journal = "Phys. Rev. D",
    volume = "97",
    number = "9",
    pages = "095033",
    year = "2018"
}

@article{Arkani-Hamed:2008kxc,
    author = "Arkani-Hamed, Nima and Weiner, Neal",
    title = "{LHC Signals for a SuperUnified Theory of Dark Matter}",
    eprint = "0810.0714",
    archivePrefix = "arXiv",
    primaryClass = "hep-ph",
    doi = "10.1088/1126-6708/2008/12/104",
    journal = "JHEP",
    volume = "12",
    pages = "104",
    year = "2008"
}

@article{Baumgart:2009tn,
    author = "Baumgart, Matthew and Cheung, Clifford and Ruderman, Joshua T. and Wang, Lian-Tao and Yavin, Itay",
    title = "{Non-Abelian Dark Sectors and Their Collider Signatures}",
    eprint = "0901.0283",
    archivePrefix = "arXiv",
    primaryClass = "hep-ph",
    doi = "10.1088/1126-6708/2009/04/014",
    journal = "JHEP",
    volume = "04",
    pages = "014",
    year = "2009"
}

@article{Falkowski:2010cm,
    author = "Falkowski, Adam and Ruderman, Joshua T. and Volansky, Tomer and Zupan, Jure",
    title = "{Hidden Higgs Decaying to Lepton Jets}",
    eprint = "1002.2952",
    archivePrefix = "arXiv",
    primaryClass = "hep-ph",
    doi = "10.1007/JHEP05(2010)077",
    journal = "JHEP",
    volume = "05",
    pages = "077",
    year = "2010"
}

@article{Cheung:2009su,
    author = "Cheung, Clifford and Ruderman, Joshua T. and Wang, Lian-Tao and Yavin, Itay",
    title = "{Lepton Jets in (Supersymmetric) Electroweak Processes}",
    eprint = "0909.0290",
    archivePrefix = "arXiv",
    primaryClass = "hep-ph",
    doi = "10.1007/JHEP04(2010)116",
    journal = "JHEP",
    volume = "04",
    pages = "116",
    year = "2010"
}

@article{Falkowski:2010gv,
    author = "Falkowski, Adam and Ruderman, Joshua T. and Volansky, Tomer and Zupan, Jure",
    title = "{Discovering Higgs Decays to Lepton Jets at Hadron Colliders}",
    eprint = "1007.3496",
    archivePrefix = "arXiv",
    primaryClass = "hep-ph",
    doi = "10.1103/PhysRevLett.105.241801",
    journal = "Phys. Rev. Lett.",
    volume = "105",
    pages = "241801",
    year = "2010"
}

@article{ATLAS:2024zxk,
    author = "Aad, Georges and others",
    collaboration = "ATLAS",
    title = "{Search for light neutral particles decaying promptly into collimated pairs of electrons or muons in pp collisions at $\sqrt{s}$ = 13 $\text {T}\text {e}\hspace{-1.00006pt}\text {V}$ with the ATLAS detector}",
    eprint = "2407.09168",
    archivePrefix = "arXiv",
    primaryClass = "hep-ex",
    reportNumber = "CERN-EP-2024-183",
    doi = "10.1140/epjc/s10052-025-13916-5",
    journal = "Eur. Phys. J. C",
    volume = "85",
    number = "3",
    pages = "335",
    year = "2025"
}

@article{ATLAS:2026fso,
    author = "Aad, Georges and others",
    collaboration = "ATLAS",
    title = "{Search for soft unclustered energy patterns containing muons in the final state in pp collisions at $ \sqrt{s}=13 $ TeV with the ATLAS detector}",
    eprint = "2605.20015",
    archivePrefix = "arXiv",
    primaryClass = "hep-ex",
    reportNumber = "CERN-EP-2026-148",
    doi = "10.1007/JHEP10(2026)206",
    journal = "JHEP",
    volume = "10",
    pages = "206",
    year = "2026"
}

@article{CMS:2026jur,
    author = "Gevorgyan, Arzunik and others",
    collaboration = "CMS",
    title = "{Search for nonresonant production of strongly coupled dark matter in proton-proton collisions at $\sqrt{s}$ = 13 TeV}",
    eprint = "2610.33140",
    archivePrefix = "arXiv",
    primaryClass = "hep-ex",
    reportNumber = "CMS-EXO-24-010, CERN-EP-2026-260",
    month = "10",
    year = "2026"
}

@article{ATLAS:2022izj,
    author = "Aad, Georges and others",
    collaboration = "ATLAS",
    title = "{Search for light long-lived neutral particles that decay to collimated pairs of leptons or light hadrons in pp collisions at $ \sqrt{s} $ = 13 TeV with the ATLAS detector}",
    eprint = "2206.12181",
    archivePrefix = "arXiv",
    primaryClass = "hep-ex",
    reportNumber = "CERN-EP-2022-054",
    doi = "10.1007/JHEP06(2023)153",
    journal = "JHEP",
    volume = "06",
    pages = "153",
    year = "2023"
}

@article{ATLAS:2025bsz,
    author = "Aad, Georges and others",
    collaboration = "ATLAS",
    title = "{Search for emerging jets in pp collisions at $\sqrt{s} = 13.6$ TeV with the ATLAS experiment}",
    eprint = "2505.02429",
    archivePrefix = "arXiv",
    primaryClass = "hep-ex",
    reportNumber = "CERN-EP-2025-099",
    doi = "10.1088/1361-6633/adfe17",
    journal = "Rept. Prog. Phys.",
    volume = "88",
    number = "9",
    pages = "097801",
    year = "2025"
}

@article{ATLAS:2025lfx,
    author = "Aad, Georges and others",
    collaboration = "ATLAS",
    title = "{Search for emerging jets in pp collisions at $\sqrt{s} = 13~\textrm{TeV}$ with the ATLAS experiment}",
    eprint = "2510.12347",
    archivePrefix = "arXiv",
    primaryClass = "hep-ex",
    reportNumber = "CERN-EP-2025-225",
    doi = "10.1140/epjc/s10052-026-15693-1",
    journal = "Eur. Phys. J. C",
    volume = "86",
    number = "7",
    pages = "808",
    year = "2026"
}

@article{CMS:2024gxp,
    author = "Hayrapetyan, Aram and others",
    collaboration = "CMS",
    title = "{Search for dark QCD with emerging jets in proton-proton collisions at $ \sqrt{s} $ = 13 TeV}",
    eprint = "2403.01556",
    archivePrefix = "arXiv",
    primaryClass = "hep-ex",
    reportNumber = "CMS-EXO-22-015, CERN-EP-2024-049",
    doi = "10.1007/JHEP07(2024)142",
    journal = "JHEP",
    volume = "07",
    pages = "142",
    year = "2024"
}

@article{CMS:2024nca,
    author = "Hayrapetyan, Aram and others",
    collaboration = "CMS",
    title = "{Search for Soft Unclustered Energy Patterns in Proton-Proton Collisions at 13~TeV}",
    eprint = "2403.05311",
    archivePrefix = "arXiv",
    primaryClass = "hep-ex",
    reportNumber = "CMS-EXO-23-002, CERN-EP-2024-054",
    doi = "10.1103/PhysRevLett.133.191902",
    journal = "Phys. Rev. Lett.",
    volume = "133",
    number = "19",
    pages = "191902",
    year = "2024"
}

@article{CMS:2026jia,
    author = "Hayrapetyan, Aram and others",
    collaboration = "CMS",
    title = "{Search for soft unclustered energy patterns produced in association with a W or Z boson in proton-proton collisions at s=13TeV}",
    eprint = "2604.05996",
    archivePrefix = "arXiv",
    primaryClass = "hep-ex",
    reportNumber = "CMS-EXO-25-007, CERN-EP-2026-025",
    doi = "10.1016/j.physletb.2026.140671",
    journal = "Phys. Lett. B",
    volume = "879",
    pages = "140671",
    year = "2026"
}

@article{CMS:2026vok,
    author = "Gevorgyan, Arzunik and others",
    collaboration = "CMS",
    title = "{Search for soft unclustered energy patterns in proton-proton collisions at $\sqrt{s}$ = 13 TeV using data scouting}",
    eprint = "2607.09621",
    archivePrefix = "arXiv",
    primaryClass = "hep-ex",
    reportNumber = "CMS-EXO-23-001, CERN-EP-2026-124, CMS-EXO-23-001, CERN-EP-2026-124",
    month = "7",
    year = "2026"
}

@article{CMS:2018bvr,
    author = "Sirunyan, Albert M and others",
    collaboration = "CMS",
    title = "{Search for new particles decaying to a jet and an emerging jet}",
    eprint = "1810.10069",
    archivePrefix = "arXiv",
    primaryClass = "hep-ex",
    reportNumber = "CMS-EXO-18-001, CERN-EP-2018-255",
    doi = "10.1007/JHEP02(2019)179",
    journal = "JHEP",
    volume = "02",
    pages = "179",
    year = "2019"
}

@article{ATLAS:2024xdc,
    author = "Aad, Georges and others",
    collaboration = "ATLAS",
    title = "{Combination of searches for singly produced vectorlike top quarks in pp collisions at s=13{\,}{\,}TeV with the ATLAS detector}",
    eprint = "2408.08789",
    archivePrefix = "arXiv",
    primaryClass = "hep-ex",
    reportNumber = "CERN-EP-2024-203",
    doi = "10.1103/PhysRevD.111.012012",
    journal = "Phys. Rev. D",
    volume = "111",
    number = "1",
    pages = "012012",
    year = "2025"
}

@article{ATLAS:2024zlo,
    author = "Aad, Georges and others",
    collaboration = "ATLAS",
    title = "{Search for pair-produced vectorlike quarks coupling to light quarks in the lepton plus jets final state using 13~TeV pp collisions with the ATLAS detector}",
    eprint = "2405.19862",
    archivePrefix = "arXiv",
    primaryClass = "hep-ex",
    reportNumber = "CERN-EP-2024-130",
    doi = "10.1103/PhysRevD.110.052009",
    journal = "Phys. Rev. D",
    volume = "110",
    number = "5",
    pages = "052009",
    year = "2024"
}

@article{ATLAS:2025fdm,
    author = "Aad, Georges and others",
    collaboration = "ATLAS",
    title = "{Search for long-lived charged particles using large specific ionisation loss and time of flight in 140 fb$^{−1}$ of pp collisions at $ \sqrt{s} $ = 13 TeV with the ATLAS detector}",
    eprint = "2502.06694",
    archivePrefix = "arXiv",
    primaryClass = "hep-ex",
    reportNumber = "CERN-EP-2025-008",
    doi = "10.1007/JHEP07(2025)140",
    journal = "JHEP",
    volume = "07",
    pages = "140",
    year = "2025"
}

@article{CMS:2024nhn,
    author = "Hayrapetyan, Aram and others",
    collaboration = "CMS",
    title = "{Search for heavy long-lived charged particles with large ionization energy loss in proton-proton collisions at $ \sqrt{s} $ = 13 TeV}",
    eprint = "2410.09164",
    archivePrefix = "arXiv",
    primaryClass = "hep-ex",
    reportNumber = "CMS-EXO-18-002, CERN-EP-2024-254",
    doi = "10.1007/JHEP04(2025)109",
    journal = "JHEP",
    volume = "04",
    pages = "109",
    year = "2025"
}

@article{Asadi:2025vfr,
    author = "Asadi, Pouya and Batz, Austin and Bernreuther, Elias and Costa, Marco and Homiller, Samuel and Kribs, Graham D.",
    title = "{Stopping dark mesons in their tracks with long-lived particle and resonant signatures}",
    eprint = "2507.13430",
    archivePrefix = "arXiv",
    primaryClass = "hep-ph",
    doi = "10.1007/JHEP03(2026)234",
    journal = "JHEP",
    volume = "03",
    pages = "234",
    year = "2026"
}

@article{Bierlich:2022pfr,
    author = "Bierlich, Christian and others",
    title = "{A comprehensive guide to the physics and usage of PYTHIA 8.3}",
    eprint = "2203.11601",
    archivePrefix = "arXiv",
    primaryClass = "hep-ph",
    reportNumber = "LU-TP 22-16, MCNET-22-04, FERMILAB-PUB-22-227-SCD",
    doi = "10.21468/SciPostPhysCodeb.8",
    journal = "SciPost Phys. Codeb.",
    volume = "2022",
    pages = "8",
    year = "2022"
}

@article{Bahr:2008pv,
    author = "Bahr, M. and others",
    title = "{Herwig++ Physics and Manual}",
    eprint = "0803.0883",
    archivePrefix = "arXiv",
    primaryClass = "hep-ph",
    reportNumber = "CERN-PH-TH-2008-038, CAVENDISH-HEP-08-03, KA-TP-05-2008, DCPT-08-22, IPPP-08-11, CP3-08-05",
    doi = "10.1140/epjc/s10052-008-0798-9",
    journal = "Eur. Phys. J. C",
    volume = "58",
    pages = "639--707",
    year = "2008"
}

\end{document}